\documentclass[11pt,a4paper]{article}
\usepackage[margin=2.4cm]{geometry}
\usepackage[T1]{fontenc}
\usepackage[utf8]{inputenc}
\usepackage{mathptmx}
\usepackage{amsmath,amssymb,amsthm,bm}
\usepackage{graphicx}
\usepackage{booktabs}
\usepackage{xcolor}
\usepackage{tikz}
\usetikzlibrary{arrows.meta,positioning,calc,decorations.pathreplacing,decorations.pathmorphing,matrix,fit,backgrounds}
\definecolor{secA}{HTML}{0072B2}\definecolor{secB}{HTML}{E69F00}\definecolor{secC}{HTML}{009E73}\definecolor{secD}{HTML}{CC79A7}
\newcommand{\cA}[1]{\colorbox{secA!22}{$#1$}}\newcommand{\cB}[1]{\colorbox{secB!30}{$#1$}}
\newcommand{\cC}[1]{\colorbox{secC!25}{$#1$}}\newcommand{\cD}[1]{\colorbox{secD!30}{$#1$}}
\newcommand{\seclegend}[1]{{\footnotesize\colorbox{secA!22}{section $0$}\ \colorbox{secB!30}{section $1$}\ \colorbox{secC!25}{section $2$}#1}}
\usepackage{enumitem}
\usepackage[section]{placeins}
\usepackage{algorithm}
\usepackage{algpseudocode}
\usepackage[colorlinks=true,linkcolor=blue!55!black,citecolor=blue!55!black,urlcolor=blue!55!black]{hyperref}
\usepackage{cite}
\graphicspath{{figures/}}

\theoremstyle{plain}
\newtheorem{theorem}{Theorem}[section]
\newtheorem{proposition}[theorem]{Proposition}
\newtheorem{lemma}[theorem]{Lemma}
\newtheorem{corollary}[theorem]{Corollary}
\theoremstyle{definition}
\newtheorem{definition}[theorem]{Definition}
\newtheorem{assumption}[theorem]{Assumption}
\newtheorem{example}[theorem]{Example}
\theoremstyle{remark}
\newtheorem{remark}[theorem]{Remark}

\newcommand{\R}{\mathbb{R}}
\newcommand{\C}{\mathbb{C}}
\newcommand{\Z}{\mathbb{Z}}
\newcommand{\I}{\mathcal{I}}
\newcommand{\Sig}{\Sigma}
\newcommand{\dd}{\,\mathrm{d}}
\newcommand{\e}{\mathrm{e}}
\newcommand{\im}{\mathrm{i}}
\newcommand{\spec}{\operatorname{spec}}
\newcommand{\rank}{\operatorname{rank}}
\newcommand{\diag}{\operatorname{diag}}
\newcommand{\lift}[1]{\bar{#1}}

\title{\Large\bfseries Input--Output Identification of Rhythmic Hybrid Dynamical Systems\\
via Discrete-Time Harmonic Transfer Functions and Lifting}
\author{M. Mert Ankarali\\[0.4em]
\small Department of Electrical and Electronics Engineering, Middle East Technical University, Ankara, T\"urkiye\\
\small Center for Robotics and Artificial Intelligence (METU-ROMER), Middle East Technical University, Ankara, T\"urkiye}
\date{\today}

\begin{document}
\maketitle

\begin{abstract}\noindent
Legged locomotion and other rhythmic behaviours are well described as hybrid dynamical
systems with stable limit cycles. Near such a cycle, the response to small inputs is governed by a
linear time-periodic system whose state dimension may change along the cycle, for example between
flight and stance. This report shows how to identify that system from input--output data in the
frequency domain. Sampling the motion on a set of Poincar\'e sections gives a discrete-time periodic
system, which is described in two equivalent ways: by its harmonic transfer functions, which can be
measured directly with multisine experiments, and by its lifted cycle-to-cycle model, whose
eigenvalues are the Floquet multipliers. The report derives the exact link between the two and uses
it to build a complete procedure: excitation design, nonparametric estimation of the harmonic
transfer functions and of the limit cycle itself, and identification of a state-space model whose
eigenvalues are the multipliers. It also examines how errors in the phase used to place the sections
affect the result. The report is written to be self-contained and to serve as teaching material: the
background is developed from first principles, and a small example is worked out by hand through
every step. Two simulated legged systems, a hopper and a rimless wheel with compliant legs, show
the method at work.
\end{abstract}

\clearpage
\setcounter{tocdepth}{1}
\tableofcontents
\clearpage

\section{Introduction}
\label{sec:intro}

\subsection{Scope}

Rhythmic behaviours such as walking, running, hopping, swimming and juggling organise
around an attracting periodic orbit, a \emph{limit cycle}. Many of them are \emph{hybrid}:
smooth flows are interrupted by discrete events (touchdown, liftoff, impact) at which the
equations of motion, and possibly the number of state variables, change. When a trustworthy
first-principles model is not available, which is the rule for animals and the norm for robots
in contact with an unmodelled environment, the dynamics near the orbit must be learned from
experiments in which small perturbations are applied and the response is measured. Classical
system identification assumes an equilibrium and smooth dynamics. This report develops the
theory needed to remove both assumptions and the procedure that results from it.

\paragraph{Where this sits among existing approaches.}
Rhythmic behaviours are observed in a wide range of biological and robotic systems, from
terrestrial locomotion \cite{blickhansimilarity1993,saranlirhex2001} to juggling
\cite{buehlerplanning1994,ankaralihaptic2014}, and are commonly modelled as hybrid dynamical
systems \cite{holmesdynamics2006}. Powerful tools exist to analyse and control such models
\cite{holmesdynamics2006,amesgeometric2007}, but they presuppose a full mathematical model.
Such a model requires many decisions about what to neglect, and for animals it cannot capture
the influence of the nervous system on the mechanics from first principles
\cite{cowanfeedback2014,tytellspikes2011}. System identification near an equilibrium is a
mature field \cite{soderstromsystem1989}; near a limit cycle it is not. Four lines of work
precede the present one.
\begin{itemize}
\item \emph{Steady-state templates.} Simple models fitted to steady-state behaviour
  \cite{koditschekmechanical2004} describe the orbit but say little about how the system
  recovers from a perturbation.
\item \emph{Poincar\'e return maps.} Linearising the return map gives a discrete-time LTI system
  and connects rhythmic systems to LTI theory \cite{revzenneuromechanical2009,ankaralihaptic2014}.
  The price is one sample per cycle: all effects within a cycle are lumped together, temporal
  resolution is lost, and the approach presumes access to all state variables.
\item \emph{Multiple sections, output only.} Revzen and co-workers \cite{revzenneuromechanical2009}
  use several sections per cycle and identify the maps between them from output data alone.
  Input--output methods are, as a rule, more accurate and can address hidden states.
\item \emph{Linear time-periodic approximation.} Kiemel and co-workers \cite{kiemelusing2013}
  approximate the dynamics near the cycle by a smooth LTP system and estimate it
  nonparametrically in the frequency domain through harmonic transfer functions
  \cite{wereleyanalysis1990,mollerstedtdynamic2000}. Smoothness excludes the hybrid behaviours
  of interest here.
\end{itemize}
The framework of this report keeps the frequency-domain, input--output viewpoint of the last
item and removes the smoothness assumption. It samples the hybrid orbit on several sections per
cycle, so that the dynamics between the sections is a linear discrete-time periodic system
whose state dimension may change along the cycle, and it identifies that system through its
discrete-time harmonic transfer functions.

\subsection{Organisation}

Section~\ref{sec:background} reviews the background: periodic orbits and Floquet theory,
hybrid dynamical systems with the saltation-matrix construction, linear time-periodic systems,
and the discrete-time frequency-domain facts used later. Section~\ref{sec:htf} derives the
discrete-time harmonic transfer function and its properties. Section~\ref{sec:sections}
constructs the variational linear discrete-time periodic (LDTP) system of a hybrid periodic
orbit sampled on Poincar\'e sections and proves the section invariance of the multipliers.
Section~\ref{sec:lift} develops lifting for dimension-varying LDTP systems and proves the
HTF--lifting correspondence and its consequences. Section~\ref{sec:ident} derives the
identification procedure, Section~\ref{sec:realization} explains what is and is not
identifiable and how the per-section matrices are recovered up to coordinates,
and Section~\ref{sec:phase} analyses imperfect phase. Two case studies follow: Section~\ref{sec:hopper}
works through a clock-driven hopper and Section~\ref{sec:wheel} a rimless wheel with compliant legs.
Appendix~\ref{app:linalg} proves the linear-algebra facts used, Appendix~\ref{app:statespace}
derives the state-space HTF formula, Appendix~\ref{app:cdccode} compares the computations with the
original conference code, Appendix~\ref{app:glossary} is a glossary, and
Appendix~\ref{app:notation} a table of notation.

A single running example threads through the report: an LDTP system with four sections and two
modes, two states in one mode and one in the other (Example~\ref{ex:run}). It is small enough to
be worked by hand and is revisited after each main result, so that every object defined here, from
the impulse response to the identified dimension profile, is also written out as numbers once.

\subsection{Notation}

Scalars and vectors are lower case, matrices upper case. The symbols below are used
throughout.
\begin{itemize}[nosep]
\item $x[n]$, $n\in\Z$: a discrete-time signal.
\item $N$: the number of samples (sections) per cycle.
\item $\Z_N$: any set of $N$ consecutive integers. For even $N$ we take
  \[
    \Z_N=\{-N/2,\dots,N/2-1\}.
  \]
\item $\omega_p$: the pumping frequency, in rad/sample,
  \[
    \omega_p=\frac{2\pi}{N}.
  \]
\item $f$: the frequency in cycles per period,
  \[
    f=\frac{\omega}{\omega_p}.
  \]
\item $\bar\omega_k$: the input frequencies.
\item $\e^{\im\omega}$: the point of the unit circle at frequency $\omega$. When no confusion
  arises we abbreviate
  \[
    H(\omega):=H(\e^{\im\omega}).
  \]
\end{itemize}

\section{Background}
\label{sec:background}

\subsection{Periodic orbits, Poincar\'e maps and Floquet multipliers}
\label{sec:floquet}

Consider a $C^r$ vector field ($r\ge1$) with flow $\varphi^t$,
\[
  \dot q=f(q),\qquad q\in\R^{n},
\]
and an isolated periodic orbit $\gamma$ of minimal period $T>0$.

\paragraph{Poincar\'e section.} A \emph{Poincar\'e section} $\Sig$ is a $C^r$ embedded
submanifold of codimension one with two properties.
\begin{itemize}[nosep]
\item It intersects $\gamma$ in exactly one point $\epsilon$.
\item It is transverse to the flow at that point:
  \[
    f(\epsilon)\notin T_\epsilon\Sig .
  \]
\end{itemize}
By the implicit function theorem, every point $q\in\Sig$ close to $\epsilon$ returns to
$\Sig$ after a time $\tau(q)$ close to $T$. The function $\tau$ is $C^r$.

\paragraph{Poincar\'e return map.} The \emph{Poincar\'e return map} is
\[
  P:\Sig\supset W\to\Sig,\qquad P(q)=\varphi^{\tau(q)}(q).
\]
It is a $C^r$ map with fixed point $\epsilon$. Choose local coordinates $x\in\R^{n-1}$ on
$\Sig$ with $x=0$ at $\epsilon$. Then:
\begin{itemize}[nosep]
\item the linearisation $DP(0)$ is the \emph{monodromy matrix} of the orbit with respect to
  $\Sig$;
\item its eigenvalues are the \emph{(nontrivial) Floquet multipliers}
  \[
    \lambda_1,\dots,\lambda_{n-1};
  \]
\item the orbit is exponentially stable if and only if
  \[
    |\lambda_i|<1\quad\text{for all } i .
  \]
\end{itemize}
A multiplier $\lambda$ is the factor by which a perturbation in the corresponding
eigendirection is multiplied per cycle. The multipliers therefore quantify how a rhythmic
system recovers from a push.

\paragraph{Section independence.} Let $\Sig'$ be a second section with fixed point
$\epsilon'$. The flow induces maps between the two sections (follow the flow from one section
until the other is hit),
\[
  P_{\Sig\to\Sig'}\quad\text{and}\quad P_{\Sig'\to\Sig}.
\]
The two return maps are their compositions:
\[
  P_{\Sig\to\Sig}=P_{\Sig'\to\Sig}\circ P_{\Sig\to\Sig'},\qquad
  P_{\Sig'\to\Sig'}=P_{\Sig\to\Sig'}\circ P_{\Sig'\to\Sig}.
\]
Write
\[
  X=DP_{\Sig\to\Sig'},\qquad Y=DP_{\Sig'\to\Sig}.
\]
The two monodromy matrices are then $YX$ and $XY$. For square invertible factors these are
similar. In general they share their nonzero eigenvalues with multiplicities
(Appendix~\ref{app:linalg}, Lemma~\ref{lem:abba}). The nontrivial multipliers are therefore
intrinsic to the orbit.

\paragraph{The variational equation and the trivial multiplier.} Along $\gamma$ the
variational equation is
\[
  \dot\xi=Df(\gamma(t))\,\xi ,
\]
a linear system with $T$-periodic coefficients. Let $\Xi(t)$ be its fundamental matrix with
$\Xi(0)=I$. The fundamental matrix over one period,
\[
  M=\Xi(T),
\]
has eigenvalues
\[
  \{1,\lambda_1,\dots,\lambda_{n-1}\}.
\]
The eigenvalue $1$ belongs to the direction $f(\gamma(0))$ along the orbit: a shift along the
orbit is neither amplified nor attenuated. The remaining $n-1$ eigenvalues are the
multipliers of any Poincar\'e map. Taking a section removes the trivial multiplier.

\paragraph{Floquet's theorem.} Consider a linear time-periodic system
\[
  \dot\xi=A(t)\xi,\qquad A(t+T)=A(t).
\]
Floquet's theorem \cite{floquet1883} gives a $T$-periodic (in general complex) change of
coordinates $\xi=Q(t)\eta$ such that
\[
  \dot\eta=R\,\eta,\qquad R\ \text{constant},\qquad \e^{RT}=M .
\]
The discrete-time analogue concerns
\[
  x[n+1]=A[n]x[n],\qquad A[n+N]=A[n].
\]
It asks for an $N$-periodic $Q[n]$ such that
\[
  Q[n+1]^{-1}A[n]Q[n]=\bar A\quad\text{is constant},
\]
that is, such that $\bar A^{N}$ is similar to the monodromy
\[
  A[N-1]\cdots A[0].
\]
This requires an $N$th root of the monodromy matrix. Two obstructions arise
\cite{vandooren1994}:
\begin{itemize}[nosep]
\item the root fails to exist, in general, when the monodromy is singular with nontrivial
  Jordan structure;
\item the construction is not even defined when the $A[n]$ are rectangular.
\end{itemize}
Both situations are typical for hybrid systems. This is why Section~\ref{sec:lift} uses
lifting instead.

\paragraph{When does a discrete-time Floquet form exist?}
Three statements from the periodic-systems literature make the obstruction precise. They are
formulated for square $A[n]\in\R^{d\times d}$; the rectangular case of \eqref{eq:ldtp} fails them
already at the level of dimensions, which is the point.
\begin{itemize}
\item \emph{A sufficient condition.} If every $A[n]$ is invertible,
  \[
    \det A[n]\neq0\quad\forall n,
  \]
  a Floquet form exists \cite{vandooren1994}. For a hybrid system this holds when all charts have
  the same dimension and the return map has full rank \cite{wendel2012,burden2015}, which is the
  case for many legged and juggling models. When the chart dimensions differ, the condition can
  still be met by placing \emph{every} section in the chart of minimum dimension; for a hopper
  or runner with a massive leg this means taking all sections in stance.
\item \emph{A necessary condition.} A Floquet form implies that the monodromy
  $\Phi=A[N-1]\cdots A[0]$ has an $N$th root. Such a root exists when $\Phi$ is invertible or when
  its zero eigenvalue has a full set of eigenvectors \cite{vandooren1994}. For a hybrid system the
  latter means that every perturbation in the null space of $\Phi$ dies within one cycle. When the
  rank of the return map attains the upper bound $\min_\alpha\dim D_\alpha$, this is guaranteed at
  every section \cite{burden2015}; in general it need not hold.
\item \emph{A necessary and sufficient condition.} A Floquet form exists iff the ranks of the
  partial products are independent of the starting section \cite{vandooren1994},
  \[
    \rank\bigl(A[i+j-1]\cdots A[i]\bigr)=r_j\quad\text{for all }i,\ \ j=1,\dots,d;
  \]
  an equivalent statement is given in \cite{hayakawafloquet2008,hayakawasimilarity2009}. In
  particular $\rank A[n]$ must not depend on $n$, which an arbitrary set of sections through
  charts of different dimensions violates at once.
\end{itemize}
The conclusion is the same as before: a Floquet form can be forced by a careful choice of
sections, but it is not available for an arbitrary set of sections, and the sections an
experimenter can realise are often dictated by the measurements rather than by the theory.
Lifting makes no such demand.

\subsection{Hybrid dynamical systems}
\label{sec:hybridbg}

We use the formalism of \cite{burden2015,johnson2016}, augmented with an exogenous input.

\begin{definition}[Hybrid dynamical system with input]
\label{def:hds}
A hybrid dynamical system with input is a tuple
\[
  \mathcal{H}=(\I,\{D_\alpha\},\{F_\alpha\},\{G_{\alpha}^{\beta}\},\{R_{\alpha}^{\beta}\},\mathcal{U}),
\]
whose components are as follows.
\begin{itemize}[nosep]
\item $\I$ is a finite set of discrete modes.
\item For each $\alpha\in\I$ the domain $D_\alpha$ is (the closure of) an open connected
  subset of $\R^{n_\alpha}$ with piecewise-$C^r$ boundary. The dimension $n_\alpha$ depends on
  $\alpha$ in general.
\item $\mathcal{U}=\R^{l}$ is the input space.
\item Each $F_\alpha$ is a $C^r$ time-invariant vector field,
  \[
    F_\alpha:D_\alpha\times\mathcal{U}\to\R^{n_\alpha}.
  \]
\item Each guard $G_\alpha^\beta\subset\partial D_\alpha$ is a (possibly empty) $C^r$
  embedded codimension-one submanifold,
  \[
    G_\alpha^\beta=\{q:h_\alpha^\beta(q)=0\}\cap\partial D_\alpha ,
  \]
  for a $C^r$ function $h_\alpha^\beta$ with $\dd h_\alpha^\beta\neq0$ on it. Guards of one
  mode are pairwise disjoint.
\item Each reset is a $C^r$ map
  \[
    R_\alpha^\beta:G_\alpha^\beta\times\mathcal{U}\to D_\beta .
  \]
\end{itemize}
The hybrid state space is the disjoint union $\bigsqcup_\alpha D_\alpha$.
\end{definition}

Time-periodic (clock-driven) systems are included by adding a clock state to every
domain,
\[
  \phi\in S^1,\qquad \dot\phi=\frac{2\pi}{T}.
\]
All vector fields are then time invariant.

\begin{definition}[Execution]
Let an input $u(\cdot)$, an initial mode $\alpha_0$ and an initial state $q_0\in D_{\alpha_0}$
be given. An execution on $[t_0,t_f)$ consists of
\begin{itemize}[nosep]
\item a finite sequence of modes $\alpha_0,\dots,\alpha_M$;
\item event times
  \[
    t_0<t_1<\dots<t_M<t_{M+1}=t_f ;
  \]
\item $C^1$ curves $q_j:[t_j,t_{j+1})\to D_{\alpha_j}$, $j=0,\dots,M$.
\end{itemize}
These satisfy, for each $j$,
\[
  \begin{aligned}
    \dot q_j&=F_{\alpha_j}(q_j,u) &&\text{on }[t_j,t_{j+1}),\\
    q_j(t_{j+1}^-)&\in G_{\alpha_j}^{\alpha_{j+1}},\\
    q_{j+1}(t_{j+1})&=R_{\alpha_j}^{\alpha_{j+1}}\bigl(q_j(t_{j+1}^-),u(t_{j+1})\bigr).
  \end{aligned}
\]
\end{definition}

\begin{assumption}[Periodic orbit, transversality, stability]
\label{ass:all}
For $u\equiv0$ there is an isolated periodic execution $\gamma$ of period $T$ with finitely
many events per period. Consider an event of $\gamma$ from mode $\alpha$ to mode $\beta$ at
$q^*\in G_\alpha^\beta$. The following hold at every such event.
\begin{itemize}[nosep]
\item The point $q^*$ lies in the relative interior of the guard and in no other guard of
  mode $\alpha$ (no corners).
\item The flow is transverse to the guard:
  \[
    L_{F_\alpha}h_\alpha^\beta(q^*,0)\neq0 .
  \]
\end{itemize}
The orbit is exponentially stable.
\end{assumption}

\paragraph{Smoothness across an event: the saltation matrix.} Consider a trajectory in mode
$\alpha$ that reaches the guard at time $t^*$ at the point $q^*$. It is reset to
\[
  q^+=R(q^*)
\]
(we drop indices and inputs for readability). Now perturb the initial condition. The perturbed
trajectory arrives at the guard at the point $q^*+\delta q^-$ and at the time $t^*+\delta t$.
Transversality and the implicit function theorem give a $C^r$ time-to-event function. To
first order,
\[
  \delta t=-\frac{\dd h\,\delta q^-}{\dd h\,F_\alpha(q^*)} .
\]
Compare the perturbed and unperturbed trajectories at the \emph{same} time $t^*$, so that
both have been reset. The first-order deviation after the event is
\begin{equation}
  \delta q^+=S\,\delta q^-,\qquad
  S=DR(q^*)+\frac{\bigl(F_\beta(q^+)-DR(q^*)F_\alpha(q^*)\bigr)\,\dd h(q^*)}{\dd h(q^*)\,F_\alpha(q^*)},
  \label{eq:saltation}
\end{equation}
where $S$ is the \emph{saltation matrix} \cite{aizerman1958,leine2004}. Two remarks on its
shape:
\begin{itemize}[nosep]
\item $S$ is rectangular when $n_\beta\neq n_\alpha$;
\item its rank is bounded by $\min(n_\alpha,n_\beta)$.
\end{itemize}
Composing the flows between events with the saltation matrices at events yields the
linearisation of the map from one point of the orbit to another. This linearisation is as
smooth as the data, because every factor is. Two consequences for periodic orbits are proved
in \cite{wendel2012,burden2015}.
\begin{enumerate}[nosep,label=(\alph*)]
\item The monodromy matrix of a hybrid orbit has rank at most
  \[
    \min_\alpha n_\alpha-1 .
  \]
\item Its nilpotent part collapses in finitely many cycles (``superstability''):
  perturbations in those directions are annihilated exactly, not merely attenuated.
\end{enumerate}

\subsection{Linear time-periodic systems}
\label{sec:ltpbg}

A \emph{linear discrete-time periodic} (LDTP) system of period $N$ is
\begin{equation}
  x[n+1]=A[n]x[n]+B[n]u[n],\qquad y[n]=C[n]x[n]+D[n]u[n],\qquad
  (A,B,C,D)[n+N]=(A,B,C,D)[n].
  \label{eq:ldtp}
\end{equation}
We allow the state dimension to vary along the cycle:
\[
  x[n]\in\R^{d_n},\qquad d_{n+N}=d_n,\qquad A[n]\in\R^{d_{n+1}\times d_n}.
\]
Hence $A[n]$ may be rectangular. Three properties distinguish LDTP systems from LTI ones.
\begin{enumerate}[nosep,label=(\roman*)]
\item Superposition holds. A shift of the input by one sample, however, does not shift the
  output unless the shift is a multiple of $N$.
\item The steady-state response to a sinusoid at $\bar\omega$ contains the frequencies
  \[
    \bar\omega+m\omega_p,\qquad m\in\Z_N .
  \]
  The periodic coefficients \emph{modulate} the input, exactly as a periodic gain $g[n]u[n]$
  does. Modulation by an $N$-periodic sequence shifts spectra by multiples of $\omega_p$. In
  discrete time there are only $N$ distinct such shifts, since a shift by $N\omega_p=2\pi$ is
  the identity.
\item Stability is decided by the monodromy
  \[
    \Phi=A[N-1]\cdots A[0]
  \]
  (eigenvalues inside the unit circle), not by the individual $A[n]$.
\end{enumerate}

\begin{example}[Memoryless periodic gain]
\label{ex:gain}
Consider the memoryless periodic gain
\[
  y[n]=\bigl(1+\tfrac12\cos(\omega_p n)\bigr)u[n]
\]
driven by the sinusoid $u[n]=\cos(\bar\omega n)$. The output is
\[
  y[n]=\cos(\bar\omega n)+\tfrac14\cos\bigl((\bar\omega+\omega_p)n\bigr)
       +\tfrac14\cos\bigl((\bar\omega-\omega_p)n\bigr).
\]
The input frequency passes with gain $1$. Two side lines at $\pm\omega_p$ appear with gain
$\tfrac14$. A dynamic LDTP system does the same, with frequency-dependent complex gains on
every line. The harmonic transfer function of Section~\ref{sec:htf} is the bookkeeping device
for these gains. For this example it will give
\[
  H_0\equiv1,\qquad H_{\pm1}\equiv\tfrac14,\qquad H_m\equiv0\ \text{otherwise}.
\]
\end{example}

\begin{example}[Running example: two modes, four sections]
\label{ex:run}
The following LDTP system is used throughout the report to make every object concrete
(\texttt{code/running\_example.py} prints all the numbers quoted). It has period $N=4$ and two modes.
Sections $0$ and $1$ are in mode A, which has two states; sections $2$ and $3$ are in mode B, which
has one. The map out of section $1$ is the transition A$\to$B and the map out of section $3$ is the
transition B$\to$A:
\[
  A[0]=\begin{bmatrix}\tfrac12&1\\0&1\end{bmatrix},\qquad
  A[1]=\begin{bmatrix}1&1\end{bmatrix},\qquad
  A[2]=\begin{bmatrix}\tfrac12\end{bmatrix},\qquad
  A[3]=\begin{bmatrix}1\\ \tfrac12\end{bmatrix},
\]
\begin{gather*}
  B[0]=B[3]=\begin{bmatrix}0\\1\end{bmatrix},\qquad B[1]=B[2]=\begin{bmatrix}1\end{bmatrix},\\
  C[0]=C[1]=\begin{bmatrix}1&0\end{bmatrix},\qquad C[2]=C[3]=\begin{bmatrix}1\end{bmatrix},\qquad D[n]=0 .
\end{gather*}
The dimension profile is
\[
  (d_0,d_1,d_2,d_3)=(2,2,1,1),
\]
and the shapes follow from it: $A[n]\in\R^{d_{n+1}\times d_n}$, $B[n]\in\R^{d_{n+1}\times1}$,
$C[n]\in\R^{1\times d_n}$. In mode A the input enters the second state and the output reads the first,
at both of its sections; in mode B there is only one state, which the input enters and the output
reads. One may think of mode A as a flight phase with a height and a velocity,
of mode B as a stance phase in which only one combination of them survives, of $A[1]$ as the
touchdown map and of $A[3]$ as the lift-off map that re-creates two states from one. The monodromy
matrices at the four sections are
\[
  \Phi_0=A[3]A[2]A[1]A[0]=\begin{bmatrix}\tfrac14&1\\ \tfrac18&\tfrac12\end{bmatrix},\qquad
  \Phi_1=\begin{bmatrix}\tfrac12&\tfrac12\\ \tfrac14&\tfrac14\end{bmatrix},\qquad
  \Phi_2=\Phi_3=\begin{bmatrix}\tfrac34\end{bmatrix}.
\]
The $2\times2$ monodromies have eigenvalues $\tfrac34$ and $0$, the $1\times1$ ones have the single
eigenvalue $\tfrac34$: the non-zero multiplier $\lambda=\tfrac34$ is the same at every section, and
the zero at sections $0$ and $1$ is the eigenvalue that the passage through the one-dimensional mode
adds. Stability is decided by $\lambda=\tfrac34$; the individual $A[n]$ (one of which, $A[0]$, has an
eigenvalue $1$) say nothing about it.
\end{example}

\subsection{Discrete-time frequency-domain facts}
\label{sec:fdbg}

The following standard facts are used later.
\begin{itemize}[nosep]
\item The $z$-transform of a causal sequence and its DTFT are
  \[
    X(z)=\sum_{n\ge0}x[n]z^{-n},\qquad X(\e^{\im\omega}).
  \]
\item Modulation shifts the transform:
  \[
    \mathcal Z\{x[n]\e^{\im\theta n}\}=X(z\e^{-\im\theta}).
  \]
\item Convolution multiplies the transforms:
  \[
    \mathcal Z\{(h*u)[n]\}=H(z)U(z).
  \]
\item For a real sequence,
  \[
    X(\e^{-\im\omega})=\overline{X(\e^{\im\omega})}.
  \]
\item A record of $L$ samples has the DFT bins
  \[
    \omega_b=\frac{2\pi b}{L},\qquad b=0,\dots,L-1 .
  \]
  A sinusoid whose frequency falls on a bin leaks into no other bin.
\item An $N$-periodic sequence $g[n]$ has the discrete Fourier series
  \[
    g[n]=\sum_{m\in\Z_N}g_m\,\e^{\im 2\pi mn/N},\qquad
    g_m=\frac1N\sum_{n=0}^{N-1}g[n]\,\e^{-\im2\pi mn/N}.
  \]
  The two-dimensional version for an $N\times N$ array follows by applying this in each
  index.
\item For $z$ on the unit circle, the $N$ \emph{rotations}
  \[
    z_j=z\,\e^{\im2\pi j/N},\qquad j\in\Z_N,
  \]
  all satisfy $z_j^N=z^N$. Raising to the $N$th power folds the unit circle $N$ times onto
  itself.
\end{itemize}

\section{Discrete-Time Harmonic Transfer Functions}
\label{sec:htf}

\subsection{Time-periodic impulse response}
\label{sec:impulse}

Any causal linear system has an impulse response $H[n,k]$: the output at time $n$ due to a
unit impulse at time $k$. The output is the convolution sum
\[
  y[n]=\sum_{k\le n}H[n,k]\,u[k].
\]
For \eqref{eq:ldtp},
\begin{equation}
  H[n,k]=\begin{cases}D[n],&k=n,\\ C[n]\,A[n-1]A[n-2]\cdots A[k+1]\,B[k],&k<n,\end{cases}
  \qquad H[n+N,k+N]=H[n,k].
  \label{eq:impulse}
\end{equation}
This is well defined for rectangular $A[n]$. It is an input--output object and needs no
square state-space form.

\begin{figure}[!htbp]\centering
  \includegraphics[width=\textwidth]{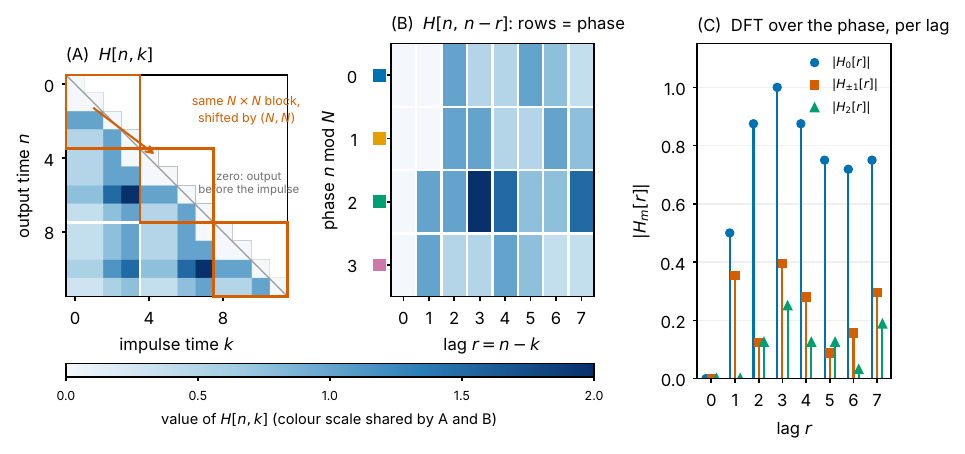}
  \caption{The time-periodic impulse response of the running example ($N=4$), as colour maps with a
  common scale. (A) $H[n,k]$, the output at time $n$ due to a unit impulse at time $k$: zero above the
  diagonal (causality), and the same $N\times N$ block repeated along the diagonal (orange), with four
  different diagonals inside each block. (B) The same numbers indexed by lag $r=n-k$ and by the
  phase $n\bmod N$ at which the output is read; a time-invariant system would have four identical
  rows. (C) The magnitudes of the DFT of each column of (B): $H_0[r]$ is the phase average,
  $H_{\pm1}[r]$ and $H_2[r]$ the modulation (for a real response $|H_{-1}[r]|=|H_{1}[r]|$).}
  \label{fig:impulse}
\end{figure}

\paragraph{What the two indices mean.}
For a time-invariant system the response to an impulse depends only on how long ago the impulse
was applied, $H[n,k]=h[n-k]$, and one sequence describes the system. For a periodic system the
response also depends on \emph{when in the cycle} the impulse was applied: a kick given to a
walker at touchdown and the same kick given at mid-stance produce different motions. Hence
$H[n,k]$ is a function of two times, and the only symmetry left is the period:
\[
  H[n+N,k+N]=H[n,k],
\]
a kick one full cycle later produces the same response one full cycle later. On the $(k,n)$ grid
(Fig.~\ref{fig:impulse}A) this means that $H$ is constant along \emph{every $N$-th} diagonal
instead of along every diagonal: the $N\times N$ block of values repeats when shifted by $(N,N)$,
and the $N$ diagonals inside one block are in general all different. There are therefore $N$
different impulse responses, one per phase at which the impulse is applied, and no more. Causality
puts zeros above the main diagonal.

\paragraph{Three ways to index the same numbers.}
The pair $(n,k)$, output time and impulse time, is the natural definition but not the most
useful bookkeeping. Two other pairs appear in what follows, and it helps to fix them once:
\begin{itemize}[nosep]
\item $(n,k)$: \emph{absolute times.} $H[n,k]$ is the output at time $n$ due to an impulse at
  time $k$. The periodicity $H[n+N,k+N]=H[n,k]$ is a statement about this pair.
\item $(k,r)$ with the \emph{lag} $r=n-k\ge0$: \emph{when the impulse was given, and how long
  ago.} The entry is $H[k+r,k]$. Fixing $k$ and letting $r$ run gives the response sequence to an
  impulse applied at section $k$; this is what one plots when one ``kicks the system at phase
  $k$ and watches''. Only $k\bmod N$ matters.
\item $(n,r)$ with the same lag: \emph{when the output is read, and how long ago the impulse
  was.} The entry is $H[n,n-r]$. Fixing $r$ and letting $n$ run gives the response at a fixed
  lag as a function of the phase at which it is read. Only $n\bmod N$ matters.
\end{itemize}
The three are the same array, $H[n,k]=H[k+r,k]=H[n,n-r]$ with $r=n-k$; they differ in which
two of the three quantities $n$, $k$, $r$ are held as coordinates. A row of the $(k,r)$ table is
a diagonal of the $(n,r)$ table and conversely, because $n=k+r$: moving one step along $r$ at
fixed $k$ moves one step along $n$ as well.

The harmonic transfer function uses the $(n,r)$ pair, Fig.~\ref{fig:impulse}B, with one row
per output phase $n\bmod N$ and one column per lag $r$. Reading a column top to bottom shows
how the response at a fixed lag changes with the phase at which it is observed; this is the
modulation. Reading a row left to right shows the response as time passes for outputs read at
a fixed phase; this is the dynamics, and it decays with the Floquet multipliers. A
time-invariant system would have identical rows. The Fourier series below takes the DFT down
each column, over the output phase (Fig.~\ref{fig:impulse}C): the coefficient $H_0[r]$ is the
phase-average of the response at lag $r$, the coefficients $H_{\pm1}[r],H_{\pm2}[r],\dots$
measure how strongly the response at that lag varies with the phase, at one, two, \dots cycles
per period. Their $z$-transforms along $r$ are the harmonic transfer functions of
Section~\ref{sec:htfderiv}. Nothing is lost in either step: $N$ values per lag go in, $N$
harmonics per lag come out, and the lag dependence is kept in full. The choice of the
\emph{output} phase as the Fourier variable is a convention; it is the one under which
$H_m(\e^{\im\omega})$ becomes ``input at $\omega$, output at $\omega+m\omega_p$''
(Section~\ref{sec:htfderiv}). Expanding over the input phase $k\bmod N$ instead would give an
equally valid but differently labelled set of harmonics.

Fix a lag $r=n-k\ge0$. The map $n\mapsto H[n,n-r]$ is then $N$-periodic. It has the discrete Fourier series
\begin{equation}
  H[n,n-r]=\sum_{m\in\Z_N}H_m[r]\,\e^{\im\frac{2\pi m}{N}n},\qquad
  H_m[r]=\frac1N\sum_{n=0}^{N-1}H[n,n-r]\,\e^{-\im\frac{2\pi m}{N}n}.
  \label{eq:fourierH}
\end{equation}

\begin{figure}[!htbp]\centering
  \includegraphics[width=\textwidth]{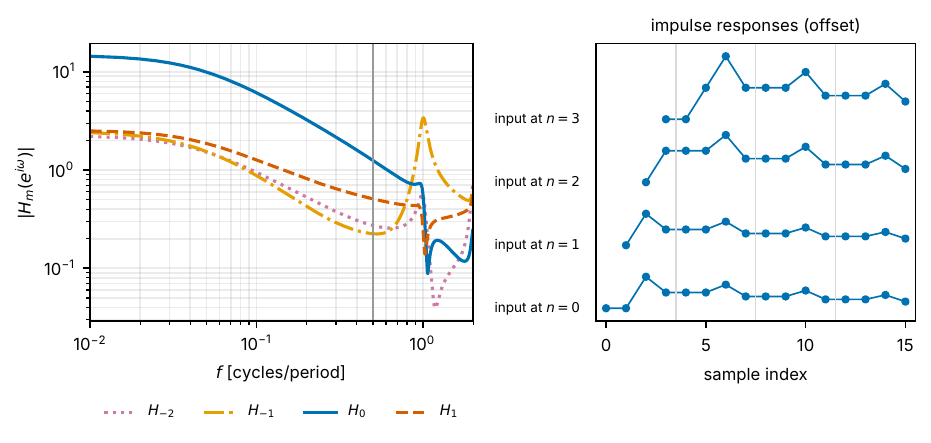}
  \caption{Running example. Left: magnitudes of the four harmonic transfer functions
  $H_m(\e^{\im\omega})$, $m\in\Z_4=\{-2,-1,0,1\}$, against the input frequency in cycles per period;
  all share the pole structure of the multiplier $\tfrac34$ (Section~\ref{sec:lift}); grey line: $f=\tfrac12$. Right: the
  responses to unit impulses applied at the four sections, offset vertically; the responses differ
  from section to section, which is what the harmonics $m\neq0$ encode.}
  \label{fig:exhtf}
\end{figure}

\begin{example}[Running example, continued: impulse responses]
For the system of Example~\ref{ex:run} a unit impulse applied at section $k$ produces, by
\eqref{eq:impulse}, the output sequence $r\mapsto H[k+r,k]$ (first six lags; rows indexed by the
\emph{impulse} section $k$):
\[
  \begin{array}{c|cccccc}
    H[k+r,k] & r=0 & r=1 & r=2 & r=3 & r=4 & r=5\\ \hline
    k=0 & 0 & 0 & 1 & \tfrac12 & \tfrac12 & \tfrac12\\
    k=1 & 0 & 1 & \tfrac12 & \tfrac12 & \tfrac12 & \tfrac34\\
    k=2 & 0 & 1 & 1 & 1 & \tfrac32 & \tfrac34\\
    k=3 & 0 & 0 & 1 & 2 & 1 & 1
  \end{array}
\]
(Fig.~\ref{fig:exhtf}, right). The four rows differ: the system is not time invariant. An
impulse at section $0$ is invisible for two samples (it enters the second state, which $C[1]$
does not read; the transition $A[1]$ mixes it into the output at section $2$), an impulse at
section $3$ is amplified to $2$ two samples later. Each row decays like $(3/4)^{r/4}$ in the
long run.

Re-indexing the same numbers by the \emph{output} section $n=k+r$ gives the table the Fourier
series \eqref{eq:fourierH} works with (this is Fig.~\ref{fig:impulse}B):
\[
  \begin{array}{c|cccccc}
    H[n,n-r] & r=0 & r=1 & r=2 & r=3 & r=4 & r=5\\ \hline
    n=0 & 0 & 0 & 1 & \tfrac12 & \tfrac12 & 1\\
    n=1 & 0 & 0 & 1 & 1 & \tfrac12 & \tfrac12\\
    n=2 & 0 & 1 & 1 & 2 & \tfrac32 & \tfrac34\\
    n=3 & 0 & 1 & \tfrac12 & \tfrac12 & 1 & \tfrac34
  \end{array}
\]
Each entry of the second table is an entry of the first moved to the row $n=(k+r)\bmod 4$: for
instance the value $2$ at $(k,r)=(3,3)$ sits at $(n,r)=(2,3)$ because $3+3=6\equiv2$, and the
row $k=0$ of the first table is the diagonal $n=r\bmod4$ of the second. The Fourier
coefficients \eqref{eq:fourierH} are the DFT of a \emph{column} of the second table: at lag
$r=2$ the column $(1,1,1,\tfrac12)$, divided by $4$, gives $H_0[2]=\tfrac78$,
$H_{1}[2]=-\tfrac{\im}8$, $H_{-1}[2]=\tfrac{\im}8$, $H_2[2]=\tfrac18$; the mean $\tfrac78$ is the
phase-averaged response two samples after an impulse, and the small $H_{\pm1},H_2$ say that this
particular lag is only weakly modulated (lag $3$, column $(\tfrac12,1,2,\tfrac12)$, is modulated
much more).
\end{example}

\subsection{Derivation of the HTF}
\label{sec:htfderiv}

Substitute $r=n-k$ in \eqref{eq:fourierH}. Insert the result into the convolution sum and
exchange the order of summation:
\begin{align*}
  y[n]&=\sum_{k\le n}\sum_{m\in\Z_N}H_m[n-k]\,\e^{\im\frac{2\pi m}{N}n}\,u[k]\\
      &=\sum_{m\in\Z_N}\sum_{k\le n}\Bigl(H_m[n-k]\,\e^{\im\frac{2\pi m}{N}(n-k)}\Bigr)\Bigl(u[k]\,\e^{\im\frac{2\pi m}{N}k}\Bigr)\\
      &=\sum_{m\in\Z_N}\Bigl(\bigl(H_m[\cdot]\,\e^{\im\frac{2\pi m}{N}\cdot}\bigr)*\bigl(u[\cdot]\,\e^{\im\frac{2\pi m}{N}\cdot}\bigr)\Bigr)[n].
\end{align*}
The last line is a sum of $N$ ordinary convolutions of modulated sequences. Take
$z$-transforms and apply the modulation and convolution rules of Section~\ref{sec:fdbg}:
\begin{equation}
  Y(z)=\sum_{m\in\Z_N}H_m\!\left(z\,\e^{-\im\frac{2\pi m}{N}}\right)U\!\left(z\,\e^{-\im\frac{2\pi m}{N}}\right),
  \qquad H_m(z)=\sum_{r\ge0}H_m[r]z^{-r}.
  \label{eq:htf}
\end{equation}
On the unit circle, with $\omega_p=2\pi/N$, this reads
\begin{equation}
  Y(\omega)=\sum_{m\in\Z_N}H_m(\omega-m\omega_p)\,U(\omega-m\omega_p).
  \label{eq:htfw}
\end{equation}
The functions $H_m$ are the \emph{harmonics} of the harmonic transfer function (HTF)
\cite{wereley1990,mollerstedt2000,sandberg2005}. Equation \eqref{eq:htfw} has the following
reading.
\begin{itemize}[nosep]
\item The output at frequency $\omega$ collects input content from the $N$ frequencies
  \[
    \omega-m\omega_p,\qquad m\in\Z_N .
  \]
\item Each contribution is weighted by its own LTI transfer function $H_m$, evaluated at the
  \emph{input} frequency.
\item Equivalently, $H_m(\bar\omega)$ is the complex gain from an input at $\bar\omega$ to the
  output at $\bar\omega+m\omega_p$.
\item $H_0$ is the ordinary (same-frequency) transfer function. The functions
  $H_{\pm1},H_{\pm2},\dots$ are the modulation harmonics.
\end{itemize}
Unlike its continuous-time counterpart, the discrete-time HTF has exactly $N$ harmonics.

\subsection{Properties}

\begin{enumerate}[label=(\roman*)]
\item \emph{Real systems.} If all data are real, then $H[n,k]$ is real. Hence
  \[
    H_{-m}[r]=\overline{H_m[r]},\qquad
    H_{-m}(\e^{-\im\omega})=\overline{H_m(\e^{\im\omega})}.
  \]
  The negative-frequency values of $H_{-m}$ are the conjugates of the positive-frequency
  values of $H_m$. This halves the measurements needed.
\item \emph{LTI case.} If the system is time invariant, $H[n,n-r]$ does not depend on $n$.
  Then $H_0(z)$ is the usual transfer function and
  \[
    H_m\equiv0\quad\text{for } m\neq0 .
  \]
\item \emph{Floquet form.} Suppose a Floquet form exists,
  \[
    x[n+1]=\bar A x[n]+\bar B[n]u[n],\qquad y[n]=\bar C[n]x[n]+\bar D[n]u[n].
  \]
  Expand the periodic matrices in Fourier series,
  \[
    \bar B[n]=\sum_{k\in\Z_N} B_k\,\e^{\im2\pi kn/N},
  \]
  and similarly for $\bar C[n]$ and $\bar D[n]$. Repeating the derivation
  (Appendix~\ref{app:statespace}) gives the familiar formula
  \begin{equation}
    H_m(z)=\sum_{k\in\Z_N}C_{m-k}\bigl(z\,\e^{\im\frac{2\pi k}{N}}I-\bar A\bigr)^{-1}B_k+D_m .
    \label{eq:htffloquet}
  \end{equation}
  Two facts follow from \eqref{eq:htffloquet}.
  \begin{itemize}[nosep]
  \item The poles lie where
    \[
      z\,\e^{\im2\pi k/N}\in\spec\bar A,
    \]
    that is, at the $N$ rotations of the eigenvalues of $\bar A$.
  \item If $\bar B,\bar C,\bar D$ have Fourier content only up to harmonic $m_0$, then
    \[
      H_m\equiv0\quad\text{for } |m|>2m_0 .
    \]
  \end{itemize}
  In the dimension-varying case \eqref{eq:htffloquet} is unavailable. Section~\ref{sec:lift}
  gives the replacement.
\item \emph{Response to a single cosine.} Let the input be
  \[
    u[n]=a\cos(\bar\omega n+\phi).
  \]
  Its DTFT has lines of weight $\frac a2\e^{\pm\im\phi}$ at $\pm\bar\omega$. By
  \eqref{eq:htfw} the output has lines at
  \[
    \pm\bar\omega+m\omega_p,\qquad m\in\Z_N .
  \]
  At the frequency $\bar\omega+l\omega_p$,
  \begin{equation}
    \begin{aligned}
    Y(\bar\omega+l\omega_p)
      &=\tfrac a2\e^{\im\phi}H_l(\bar\omega)\\
      &\quad+\tfrac a2\e^{-\im\phi}\sum_{m:\ -\bar\omega+m\omega_p=\bar\omega+l\omega_p}H_m(-\bar\omega).
    \end{aligned}
    \label{eq:singlecos}
  \end{equation}
  The second sum is empty unless $2\bar\omega\in\omega_p\Z$. This is the basis of the
  nonparametric estimator of Section~\ref{sec:ident}.
\end{enumerate}

\begin{figure}[!htbp]\centering
\begin{tikzpicture}[x=1cm,y=1cm,>=Stealth,font=\small,
  cb/.style={draw=#1,thick,->},
  pump/.style={gray!70,dashed}]
  \definecolor{cbBlue}{HTML}{0072B2}\definecolor{cbOrange}{HTML}{E69F00}
  \begin{scope}
    \draw[->] (0,0) -- (13.2,0) node[right,font=\footnotesize]{$f=\omega/\omega_p$};
    \foreach \k in {0,...,4} {
      \draw[pump] (3*\k,0) -- (3*\k,2.3);
      \node[gray,below,font=\footnotesize] at (3*\k,0) {$\k$};
    }
    \node[gray!60!black,font=\scriptsize,align=center,anchor=south] at (12,2.35) {pumping harmonics $f\in\Z$\\ (periodic orbit only)};
    \draw[cb=cbBlue,very thick] (0.9,0) -- (0.9,2.0);
    \node[cbBlue,font=\footnotesize,anchor=south] at (0.9,2.05) {input $\bar\omega$};
    \node[cbBlue,font=\scriptsize,anchor=west] at (1.0,1.85) {$H_0(\bar\omega)$};
    \foreach \m/\h in {1/1.2,2/0.8,3/0.55,4/0.4} {
      \pgfmathsetmacro{\x}{0.9+3*\m}
      \draw[cb=cbBlue] (\x,0) -- (\x,\h);
      \node[cbBlue,font=\scriptsize,anchor=west] at (\x+0.08,\h-0.05) {$H_{\m}(\bar\omega)$};
    }
    \draw[cbBlue,dashed,->] (1.1,0.9) -- (3.7,0.9) node[midway,above,font=\scriptsize]{shift by $\omega_p$};
    \node[font=\footnotesize,anchor=west] at (-0.3,3.1) {(a) one input line, $N$ output lines with gains $H_m(\bar\omega)$};
  \end{scope}
  \begin{scope}[yshift=-4.6cm]
    \draw[->] (0,0) -- (13.2,0) node[right,font=\footnotesize]{$f$};
    \foreach \k in {0,...,4} {
      \draw[pump] (3*\k,0) -- (3*\k,2.3);
      \node[gray,below,font=\footnotesize] at (3*\k,0) {$\k$};
    }
    \draw[cb=cbBlue,very thick] (0.9,0) -- (0.9,2.0);
    \node[cbBlue,font=\footnotesize,anchor=south] at (0.9,2.05) {$\bar\omega$};
    \foreach \m/\h in {1/1.2,2/0.8,3/0.55,4/0.4} {
      \pgfmathsetmacro{\x}{0.9+3*\m}
      \draw[cb=cbBlue] (\x,0) -- (\x,\h);
    }
    \draw[cb=cbOrange,very thick,dashed] (2.1,0) -- (2.1,1.7);
    \node[cbOrange,font=\footnotesize,anchor=south] at (2.1,1.75) {$\bar\omega'$};
    \foreach \m/\h in {1/1.0,2/0.65,3/0.45} {
      \pgfmathsetmacro{\x}{2.1+3*\m}
      \draw[cb=cbOrange,very thick,dashed] (\x,0) -- (\x,\h);
    }
    \draw[<->,gray!60!black] (0.9,-0.75) -- (2.1,-0.75) node[midway,below,font=\scriptsize]{$\bar\omega'-\bar\omega\notin\omega_p\Z$};
    \node[font=\footnotesize,anchor=west] at (-0.3,3.1) {(b) two input lines in one experiment: the combs (solid, dashed) never coincide and avoid the pumping lines};
  \end{scope}
\end{tikzpicture}
\caption{What a harmonic transfer function describes. (a) A single input line at $\bar\omega$ is
answered by output lines at $\bar\omega+m\omega_p$, one per harmonic $m\in\Z_N$, with complex gains
$H_m(\bar\omega)$; only $N$ distinct shifts exist in discrete time. The pumping harmonics (grey,
dashed) carry the periodic orbit itself. (b) A second input line (dashed comb) is admissible in the
same experiment when its comb avoids the first one and the pumping lines; these are the non-aliasing
conditions of Section~\ref{sec:ident}.}
\label{fig:comb}
\end{figure}
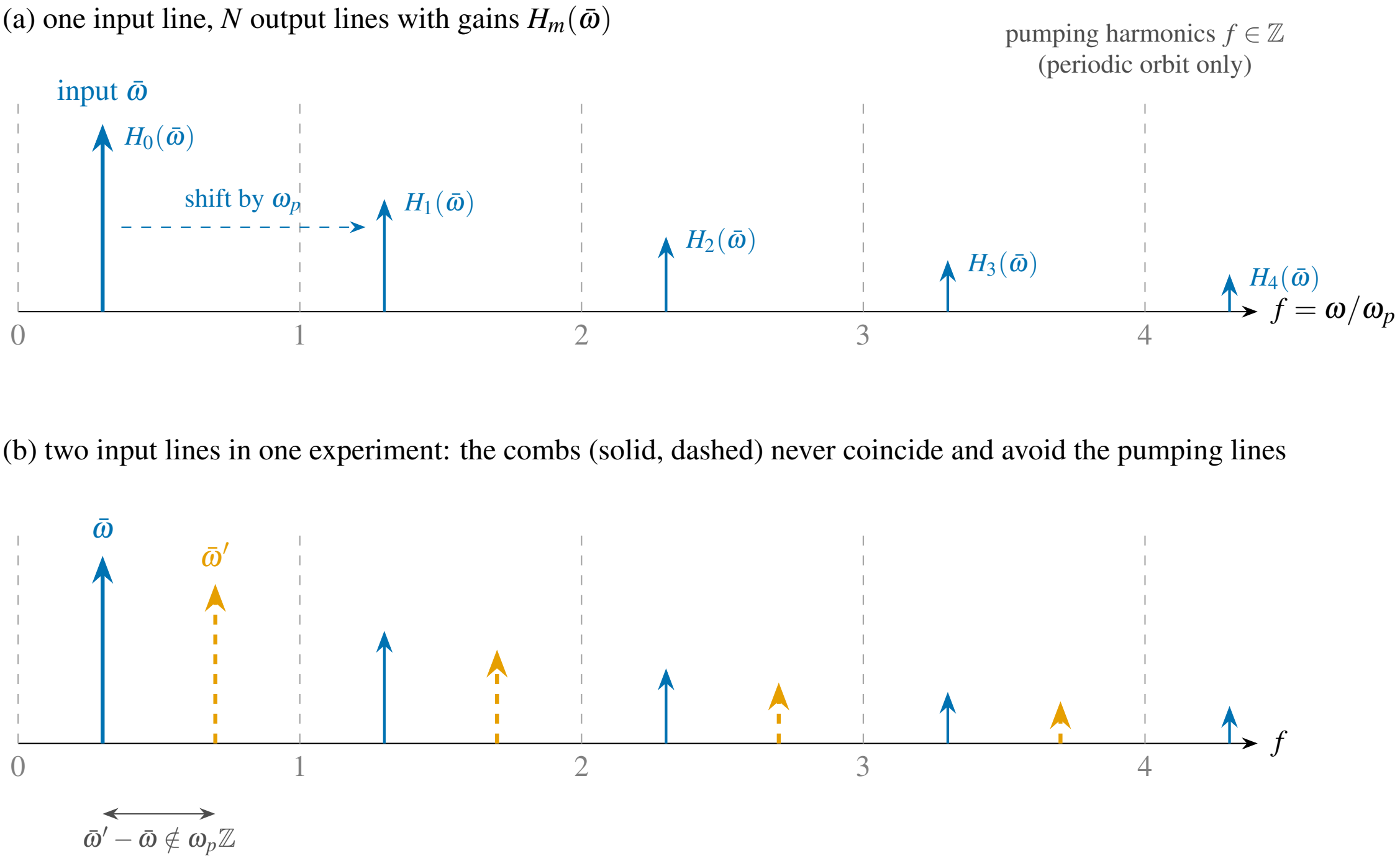

\subsection{Reading an HTF plot}

Figure~\ref{fig:comb} shows what a harmonic transfer function describes in the frequency domain. One plots the magnitude $|H_m(\bar\omega)|$ (and the phase) against the input frequency
\[
  f=\frac{\bar\omega}{\omega_p}
\]
in cycles per period, for $m=0,\pm1,\pm2,\dots$. Three features matter.
\begin{itemize}[nosep]
\item A resonance peak in $H_0$ at $f_0$ marks a Floquet multiplier of argument $2\pi f_0$.
  Section~\ref{sec:lift} explains why, and why replicas appear at $f_0+k$.
\item The same peaks appear in every harmonic, since all harmonics share their poles.
\item The size of the modulation harmonics relative to $H_0$ measures how far from time
  invariant the system is in the chosen coordinates.
\end{itemize}

\section{Section Sampling of a Hybrid Periodic Orbit}
\label{sec:sections}

\subsection{Poincar\'e sections and inter-section inputs}

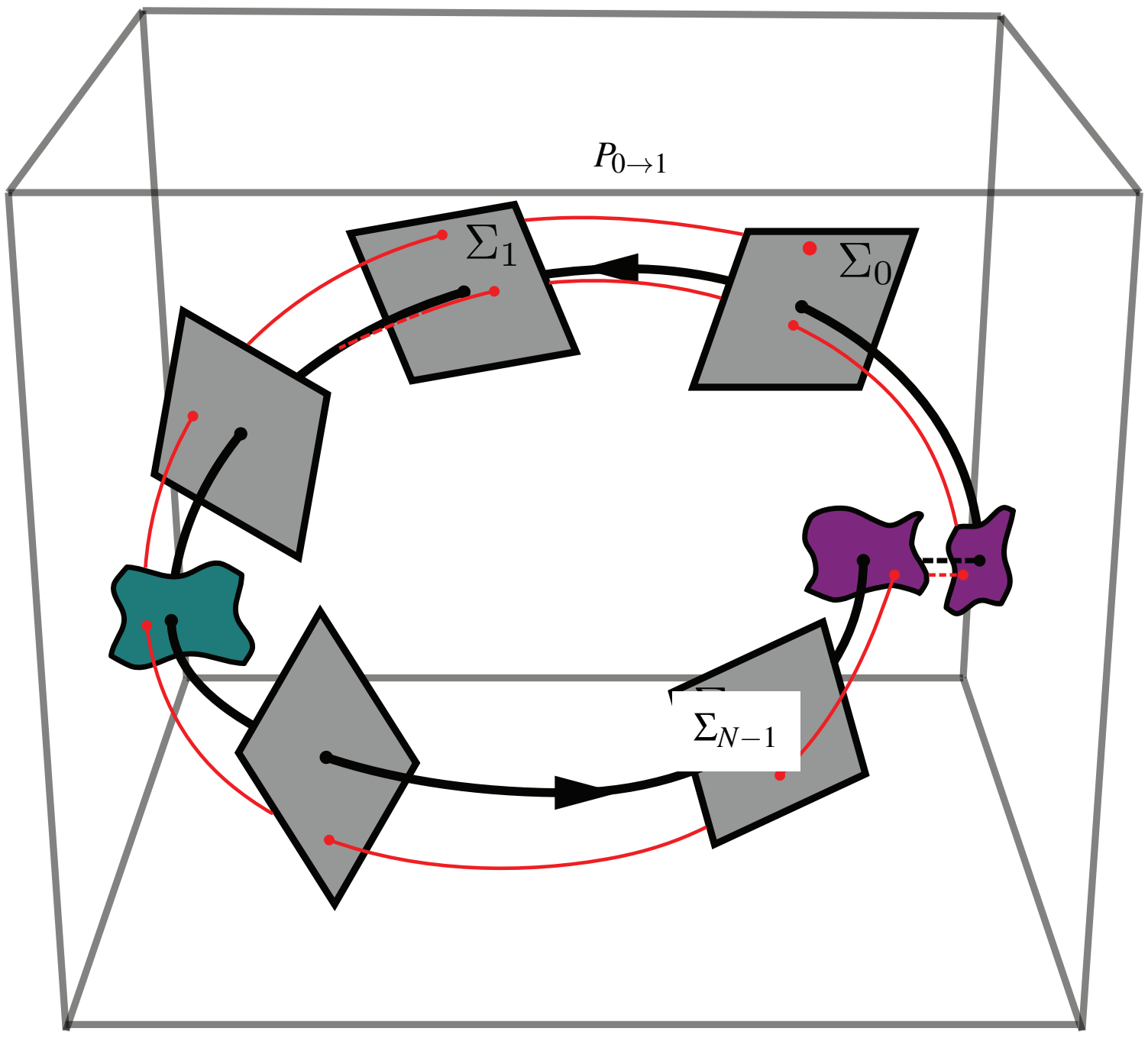
\begin{figure}[!htbp]\centering
\begin{tikzpicture}[font=\small,>=Stealth]
  \node[anchor=south west,inner sep=0] (img) at (0,0) {\includegraphics[width=0.62\textwidth]{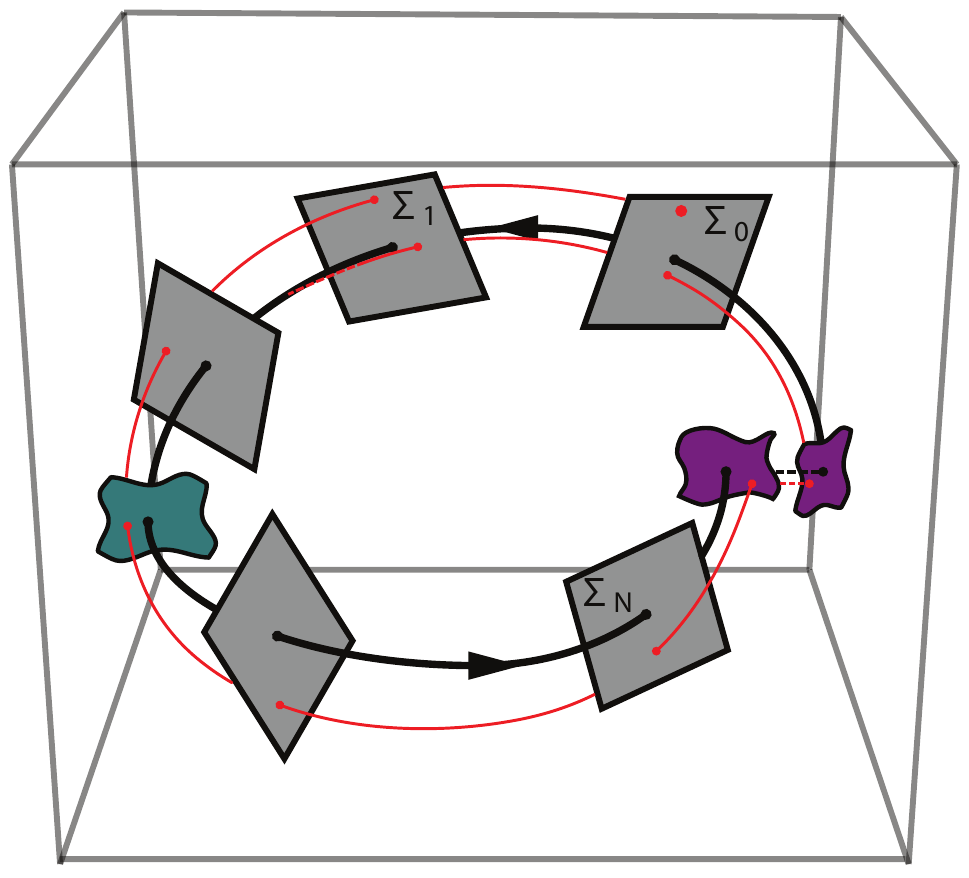}};
  \begin{scope}[x={(img.south east)},y={(img.north west)}]
    \fill[white] (0.585,0.262) rectangle (0.695,0.338);
    \node[font=\small] at (0.64,0.30) {$\Sig_{N-1}$};
    \node[font=\footnotesize,fill=white,inner sep=1pt] at (0.55,0.845) {$P_{0\to1}$};
  \end{scope}
\end{tikzpicture}
\caption{Sampling a hybrid periodic orbit on $N$ Poincar\'e sections (figure adapted from the conference
version \cite{ankaralicdc2014}). Black closed curve: the periodic orbit $\gamma$. Red curve: a
perturbed trajectory, driven by the input. Grey planes: the Poincar\'e sections
$\Sig_0,\Sig_1,\dots,\Sig_{N-1}$, in the order the orbit visits them; the state is sampled where the
trajectory crosses them. Coloured surfaces: hybrid events (guards with their resets), where the
trajectory jumps and the number of state variables may change. Arrows: direction of the flow;
between two consecutive sections the input is held constant and the flow defines the map
$P_{n\to n+1}$, whose linearisation is $A[n]$. Sections may lie in modes of different dimension, so
$A[n]$ is rectangular where the dimension changes.}
\label{fig:limitcycle}
\end{figure}

Figure~\ref{fig:limitcycle} shows the construction.

Let $\Sig_0,\dots,\Sig_{N-1}$ be $N$ Poincar\'e sections of $\gamma$, indexed in the order
$\gamma$ visits them. They have the following properties.
\begin{itemize}[nosep]
\item Each $\Sig_i\subset D_{\alpha(i)}$ is a $C^r$ embedded codimension-one submanifold.
\item Each intersects $\gamma$ transversally at exactly one point, the \emph{fixed point}
  $(\alpha(i),\epsilon_i)$.
\item The nominal transit times between consecutive sections are
  \[
    s_i>0,\qquad \sum_i s_i=T .
  \]
\item Each carries local coordinates with $x=0$ at $\epsilon_i$,
  \[
    x\in\R^{d_i},\qquad d_i=n_{\alpha(i)}-1 .
  \]
\end{itemize}
The sections may be placed at guards, at level sets of a clock (isochrons
\cite{guckenheimer1975}), at level sets of a kinematic phase \cite{revzen2008}, or anywhere
else.

The exogenous input between consecutive sections is parameterised by $u[i]\in\R^l$. For
concreteness we take a hold triggered by section crossings,
\begin{equation}
  u(t)=u[i]\quad\text{for }t\in[t_i,t_{i+1}),
  \label{eq:zoh}
\end{equation}
where $t_i$ is the crossing time of $\Sig_i$. The hold is triggered by crossings rather than
by a clock. This is what makes the discrete-time system below well defined for autonomous
systems.

\subsection{Smoothness of the section-to-section maps}

\begin{lemma}
\label{lem:smooth}
Let Assumption~\ref{ass:all} hold. Then there are neighbourhoods $W_i\ni0$ and
$\mathcal B\ni0$ with the following properties for all $x\in W_i$ and $u\in\mathcal B$.
\begin{itemize}[nosep]
\item The execution from $x\in\Sig_i$ with constant input $u$ undergoes the same events as
  $\gamma$ between $\Sig_i$ and $\Sig_{i+1}$.
\item It reaches $\Sig_{i+1}$ at a time $\tau_i(x,u)$ close to $s_i$.
\item The section-to-section map
  \begin{equation}
    P_{i\to i+1}:W_i\times\mathcal B\to\Sig_{i+1},\qquad x_{i+1}=P_{i\to i+1}(x_i,u[i]),
    \label{eq:Pi}
  \end{equation}
  and the transit time $\tau_i$ are $C^r$.
\end{itemize}
\end{lemma}
\begin{proof}
Between events the flow of the $C^r$ field $F_\alpha$ with constant input is $C^r$ in
$(t,q,u)$. Consider an event of $\gamma$. Transversality and the implicit function theorem,
applied to
\[
  h_\alpha^\beta\bigl(\varphi^t_\alpha(q,u)\bigr)=0 ,
\]
give a $C^r$ time-to-event function near $(q^*,0)$. The event point and its image under the
$C^r$ reset are therefore $C^r$; the derivative of this composite is the saltation matrix
\eqref{eq:saltation}. The absence of corners guarantees that nearby executions hit the same
guard first. Composing finitely many such maps with the $C^r$ time-to-section function of
$\Sig_{i+1}$ gives the claim.
\end{proof}

A $C^r$ output map
\[
  z_i=h_i(x_i,u[i])\in\R^p
\]
models indirect, possibly incomplete measurements at $\Sig_i$. The composition of the
$P_{i\to i+1}$ around the cycle with $u=0$ is the Poincar\'e return map $P_{i\to i}$.

\subsection{The variational LDTP system}

Linearise \eqref{eq:Pi} and the output map at $(0,0)$. This gives the \emph{variational LDTP
system} \eqref{eq:ldtp} with
\[
  \begin{aligned}
    A[n]&=D_xP_{n\to n+1}(0,0)\in\R^{d_{n+1}\times d_n}, & B[n]&=D_uP_{n\to n+1}(0,0),\\
    C[n]&=D_xh_n(0,0), & D[n]&=D_uh_n(0,0),
  \end{aligned}
\]
all $N$-periodic. Two observations on the shape of $A[n]$:
\begin{itemize}[nosep]
\item when the domains have different dimensions, the state dimension varies along the cycle
  and $A[n]$ is rectangular;
\item even with equal dimensions, $A[n]$ is singular across a dimension-reducing reset.
\end{itemize}
The monodromy at $\Sig_i$ is
\begin{equation}
  \Phi_i:=DP_{i\to i}=A[i+N-1]\cdots A[i]\in\R^{d_i\times d_i},\qquad \rank\Phi_i\le\min_nd_n,
  \label{eq:monodromy}
\end{equation}
and its nonzero eigenvalues are the nontrivial Floquet multipliers of $\gamma$.

\begin{theorem}[Section invariance]
\label{thm:invariance}
For any two sections (of the same family or not) the monodromy matrices have the same nonzero
eigenvalues with the same algebraic multiplicities and the same Jordan structure for them.
\end{theorem}
\begin{proof}
Take $i<j$ in one family and write
\[
  X=A[j-1]\cdots A[i]\in\R^{d_j\times d_i},\qquad
  Y=A[i+N-1]\cdots A[j]\in\R^{d_i\times d_j}.
\]
Then
\[
  \Phi_i=YX,\qquad \Phi_j=XY,
\]
and Lemma~\ref{lem:abba} applies. For arbitrary sections use the flow-induced maps between
them and the chain rule, as in Section~\ref{sec:floquet}.
\end{proof}

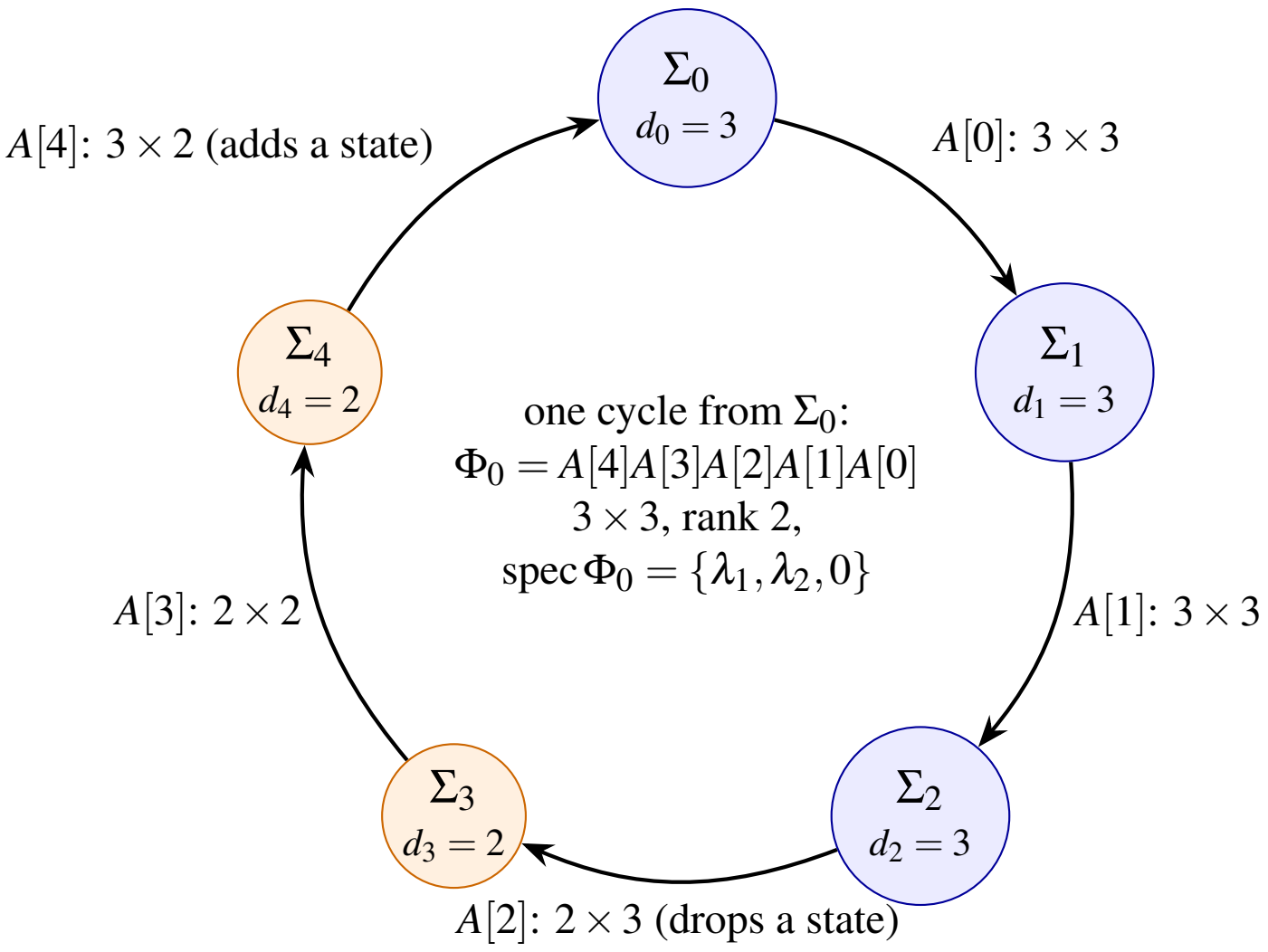
\begin{figure}[!htbp]\centering
\begin{tikzpicture}[>=Stealth,font=\small,
  sec3/.style={circle,draw=blue!60!black,fill=blue!8,minimum size=13mm,inner sep=0pt,align=center},
  sec2/.style={circle,draw=orange!80!black,fill=orange!12,minimum size=10.5mm,inner sep=0pt,align=center}]
  \foreach \n/\sty/\d in {0/sec3/3,1/sec3/3,2/sec3/3,3/sec2/2,4/sec2/2} {
    \pgfmathsetmacro{\ang}{90-72*\n}
    \node[\sty] (S\n) at (\ang:2.9) {$\Sig_{\n}$\\[-1pt]{\scriptsize $d_{\n}=\d$}};
  }
  \draw[->,thick] (S0) to[bend left=22] node[above right,font=\footnotesize] {$A[0]$: $3\times3$} (S1);
  \draw[->,thick] (S1) to[bend left=22] node[right,font=\footnotesize] {$A[1]$: $3\times3$} (S2);
  \draw[->,thick] (S2) to[bend left=22] node[below,font=\footnotesize] {$A[2]$: $2\times3$ (drops a state)} (S3);
  \draw[->,thick] (S3) to[bend left=22] node[left,font=\footnotesize] {$A[3]$: $2\times2$} (S4);
  \draw[->,thick] (S4) to[bend left=22] node[above left,font=\footnotesize] {$A[4]$: $3\times2$ (adds a state)} (S0);
  \node[font=\footnotesize,align=center] at (0,0) {one cycle from $\Sig_0$:\\ $\Phi_0=A[4]A[3]A[2]A[1]A[0]$\\ $3\times3$, rank $2$,\\ $\spec\Phi_0=\{\lambda_1,\lambda_2,0\}$};
\end{tikzpicture}
\caption{A periodic system whose state dimension changes along the cycle, drawn for $N=5$ and
$d_n=(3,3,3,2,2)$ (the toy of Section~\ref{sec:toy}). Each arrow is a section-to-section map $A[n]$
of size $d_{n+1}\times d_n$; the maps into and out of the two-dimensional sections are rectangular.
The monodromy at a three-dimensional section is $3\times3$ with a zero eigenvalue (a superstable
direction); at a two-dimensional section it is $2\times2$. The nonzero eigenvalues agree
(Theorem~\ref{thm:invariance}).}
\label{fig:dimcycle}
\end{figure}

\begin{example}[Rectangular factors]
Consider two modes whose domains differ in dimension, $n_a>n_b$. Place $\Sig_i$ in the larger
mode and $\Sig_j$ in the smaller one, so that
\[
  d_i=n_a-1,\qquad d_j=n_b-1 .
\]
The two factors are
\begin{itemize}[nosep]
\item $X\in\R^{d_j\times d_i}$, which contains the dimension-reducing saltation (it forgets
  $d_i-d_j$ coordinates);
\item $Y\in\R^{d_i\times d_j}$, which contains the dimension-increasing one.
\end{itemize}
The two monodromy matrices are
\[
  \Phi_i=YX\in\R^{d_i\times d_i},\qquad \Phi_j=XY\in\R^{d_j\times d_j}.
\]
The first has at least $d_i-d_j$ zero eigenvalues. The second may have none. Both have the
same nonzero eigenvalues. The zero eigenvalues are the superstable directions: a perturbation
of the forgotten coordinates is annihilated at the next dimension-reducing event.
\end{example}
Figure~\ref{fig:dimcycle} draws a cycle with such a dimension profile.

\begin{remark}[Autonomous versus clock-driven systems]
With the clock as a state, a clock-driven system is autonomous, its full variational monodromy
has the trivial multiplier $1$, and the sections remove it. Sampling an autonomous oscillator
uniformly in \emph{time} instead of on sections retains the neutral phase mode: the sampled
system has a multiplier $1$, hence poles on the unit circle in every harmonic, and no
steady-state response. Section-based (phase-based) sampling is therefore required for
autonomous rhythmic systems; uniform time sampling is admissible only for clock-driven
systems, for which the clock isochrons are sections.
\end{remark}

\section{Lifting and the Structure of the HTF}
\label{sec:lift}

\subsection{The lifted system}

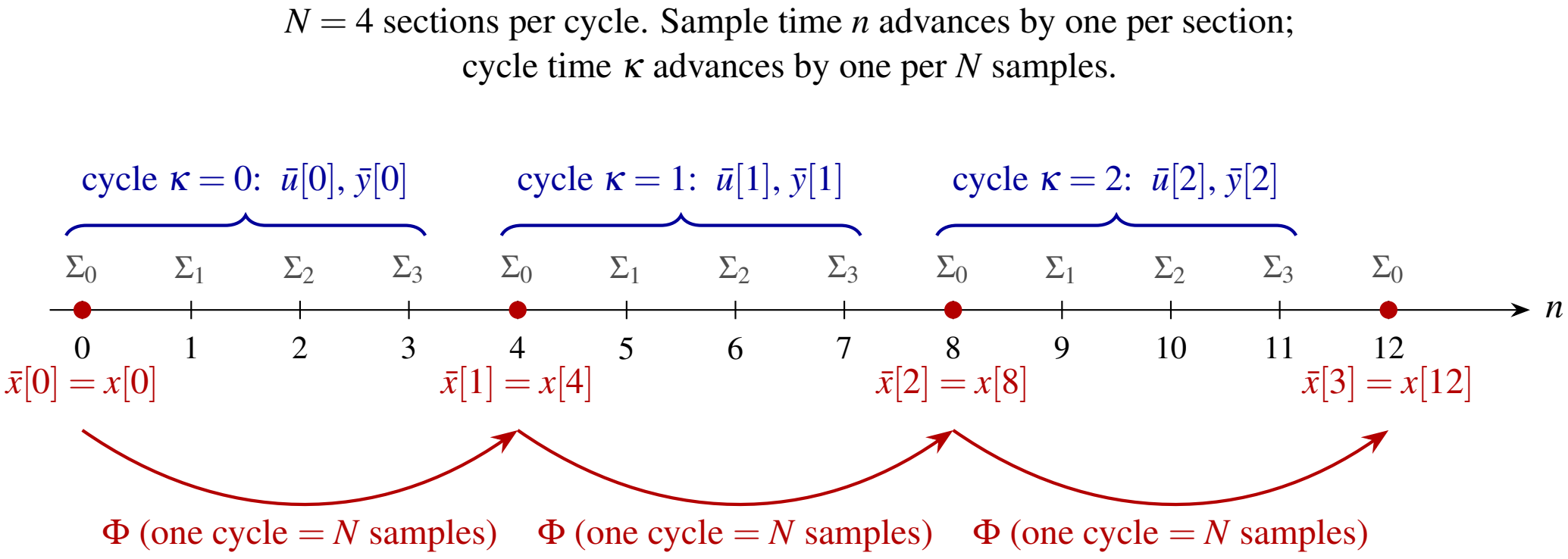
\begin{figure}[!htbp]\centering
\begin{tikzpicture}[x=0.95cm,y=1cm,>=Stealth,font=\small]
  \draw[->] (-0.3,0) -- (13.3,0) node[right,font=\footnotesize]{$n$};
  \foreach \n in {0,...,12} {
    \pgfmathtruncatemacro{\sec}{mod(\n,4)}
    \draw (\n,0.08) -- (\n,-0.08);
    \node[below,font=\scriptsize] at (\n,-0.1) {$\n$};
    \node[above,font=\scriptsize,gray!60!black] at (\n,0.1) {$\Sig_{\sec}$};
  }
  \foreach \kap in {0,1,2} {
    \pgfmathtruncatemacro{\a}{4*\kap}
    \pgfmathtruncatemacro{\b}{4*\kap+3}
    \draw[decorate,decoration={brace,amplitude=5pt},thick,blue!60!black] (\a-0.15,0.65) -- (\b+0.15,0.65)
      node[midway,above=5pt,blue!60!black,font=\footnotesize]{cycle $\kappa=\kap$:\ \ $\lift u[\kap]$, $\lift y[\kap]$};
  }
  \foreach \kap in {0,1,2,3} {
    \pgfmathtruncatemacro{\a}{4*\kap}
    \fill[red!70!black] (\a,0) circle (2.2pt);
    \node[red!70!black,font=\footnotesize,below=10pt] at (\a,0) {$\lift x[\kap]=x[\a]$};
  }
  \foreach \kap in {0,1,2} {
    \pgfmathtruncatemacro{\a}{4*\kap}
    \pgfmathtruncatemacro{\b}{4*\kap+4}
    \draw[red!70!black,thick,->] (\a,-1.05) to[out=-35,in=-145] node[midway,below,font=\footnotesize]{$\Phi$ (one cycle $=N$ samples)} (\b,-1.05);
  }
  \node[font=\footnotesize,align=center] at (6.5,2.3)
    {$N=4$ sections per cycle. Sample time $n$ advances by one per section;\\ cycle time $\kappa$ advances by one per $N$ samples.};
\end{tikzpicture}
\caption{Lifting. The samples of one cycle, $n=\kappa N,\dots,\kappa N+N-1$, are stacked into the
lifted input $\lift u[\kappa]$ and output $\lift y[\kappa]$; the lifted state $\lift x[\kappa]$ is the
state at the first section of the cycle, and $\Phi$ maps it to the start of the next cycle. The lifted
system is time invariant because every cycle visits the same sections in the same order.}
\label{fig:lifting}
\end{figure}

Fix a reference section $\Sig_0$. The lifted signals are
\[
  \lift x[\kappa]=x[\kappa N],\qquad
  \lift u[\kappa]=\begin{bmatrix}u[\kappa N]\\u[\kappa N+1]\\\vdots\\u[\kappa N+N-1]\end{bmatrix},\qquad
  \lift y[\kappa]=\begin{bmatrix}y[\kappa N]\\y[\kappa N+1]\\\vdots\\y[\kappa N+N-1]\end{bmatrix}.
\]
The lifted input and output stack the $N$ samples of one cycle into a single vector; the lifted
state is the state at the start of the cycle.
Figure~\ref{fig:lifting} shows the bookkeeping.

Iterating \eqref{eq:ldtp} over one period gives the \emph{lifted system}
\begin{equation}
  \lift x[\kappa+1]=\Phi\,\lift x[\kappa]+\Gamma\,\lift u[\kappa],\qquad
  \lift y[\kappa]=\Omega\,\lift x[\kappa]+\Lambda\,\lift u[\kappa],
  \label{eq:lifted}
\end{equation}
with $\Phi=\Phi_0$ and
\begin{align*}
  \Gamma&=\bigl[\,A[N-1]\cdots A[1]B[0]\ \ \cdots\ \ A[N-1]B[N-2]\ \ B[N-1]\,\bigr],\\
  \Omega&=\begin{bmatrix}C[0]\\ C[1]A[0]\\ \vdots\\ C[N-1]A[N-2]\cdots A[0]\end{bmatrix},\\
  [\Lambda]_{pq}&=\begin{cases}C[p]A[p-1]\cdots A[q+1]B[q],&q<p,\\ D[p],&q=p,\\ 0,&q>p.\end{cases}
\end{align*}
System \eqref{eq:lifted} is LTI of order $d_0$. It has $Nl$ inputs and $Np$ outputs, and its
time step is one cycle. The construction uses only matrix products. It is therefore valid for
rectangular $A[n]$, in contrast to the Floquet form \cite{meyer1975,khargonekar1985,bittanti2009}.
The transfer matrix of the lifted system is
\begin{equation}
  G(\zeta)=\Omega(\zeta I-\Phi)^{-1}\Gamma+\Lambda,\qquad\zeta=z^N.
  \label{eq:G}
\end{equation}
Its McMillan degree is at most $d_0$. The matrix $\Lambda$ is block lower triangular by causality.

\begin{figure}[!htbp]\centering
\begin{tikzpicture}[x=1cm,y=1cm,>=Stealth,font=\small]
  \begin{scope}
    \draw[->] (-2.4,0) -- (2.4,0) node[below right,font=\footnotesize]{Re};
    \draw[->] (0,-2.4) -- (0,2.4) node[above right,font=\footnotesize]{Im};
    \draw[gray!70] (0,0) circle (2);
    \node[font=\footnotesize] at (0,-2.75) {$z$-plane: sample time, $z=\e^{\im\omega}$};
    \foreach \j in {0,...,4} {
      \pgfmathsetmacro{\ang}{25+72*\j}
      \fill[blue!60!black] (\ang:2) circle (2.3pt);
      \node[blue!60!black,font=\scriptsize] at (\ang:2.38) {$z_{\j}$};
    }
    \draw[blue!60!black,thick,->] (0,0) -- (25:2);
    \draw[blue!60!black] (0.6,0) arc (0:25:0.6); \node[blue!60!black,font=\scriptsize] at (12:0.85) {$\omega$};
    \draw[blue!60!black,dashed] (25:1.55) arc (25:97:1.55); \node[blue!60!black,font=\scriptsize] at (62:1.25) {$\omega_p$};
    \foreach \k in {0,...,4} {
      \pgfmathsetmacro{\ang}{(110+360*\k)/5}
      \node[red!70!black] at (\ang:1.862) {$\times$};
    }
    \node[red!70!black,font=\scriptsize,align=center] at (-1.35,-1.0) {poles\\$z^N=\lambda$};
  \end{scope}
  \draw[->,very thick,gray] (3.0,0.6) -- (4.6,0.6) node[midway,above,font=\footnotesize]{$\zeta=z^{N}$};
  \node[gray!60!black,font=\scriptsize,align=center] at (3.8,-0.1) {$N$ points\\$\to$ one point};
  \begin{scope}[shift={(8.0,0)}]
    \draw[->] (-2.4,0) -- (2.4,0) node[below right,font=\footnotesize]{Re};
    \draw[->] (0,-2.4) -- (0,2.4) node[above left,font=\footnotesize]{Im};
    \draw[gray!70] (0,0) circle (2);
    \node[font=\footnotesize] at (0,-2.75) {$\zeta$-plane: cycle time, $\zeta=\e^{\im N\omega}$};
    \fill[blue!60!black] (125:2) circle (2.6pt);
    \node[blue!60!black,font=\scriptsize,anchor=south east] at (125:2.1) {$\zeta=z_j^{N}$ for every $j$};
    \draw[blue!60!black,thick,->] (0,0) -- (125:2);
    \draw[blue!60!black] (0.6,0) arc (0:125:0.6); \node[blue!60!black,font=\scriptsize] at (62:0.9) {$N\omega$};
    \node[red!70!black] at (110:1.4) {$\times$};
    \node[red!70!black,font=\scriptsize,right] at (110:1.4) {$\lambda$ (multiplier)};
  \end{scope}
\end{tikzpicture}
\caption{Why the lifted variable is $\zeta=z^{N}$ (drawn for $N=5$). Left: the unit circle of the
sample-time variable $z$. One frequency $\omega$ and its $N-1$ rotations $z_j=z\,\e^{\im2\pi j/N}$
(blue dots, spaced by the pumping frequency $\omega_p$) are $N$ different frequencies in sample time.
Right: raising to the $N$th power sends all of them to the single point $\zeta=\e^{\im N\omega}$; one
pumping period of $\omega$ is one full turn of $\zeta$. A Floquet multiplier $\lambda$ is a pole of
$G(\zeta)$ (red cross, right) and appears in sample time as the $N$ roots of $z^{N}=\lambda$ (red
crosses, left): the principal pole and its $N-1$ replicas.}
\label{fig:zN}
\end{figure}
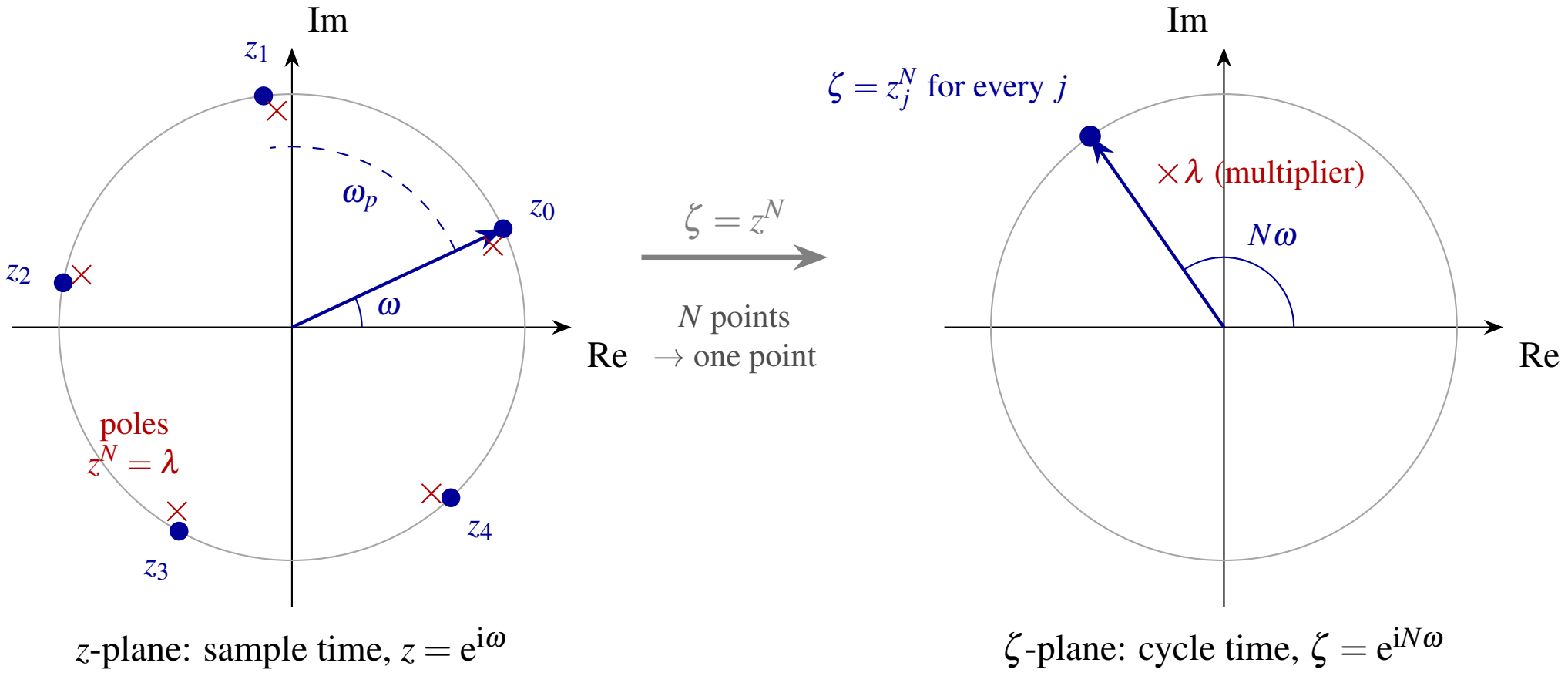

\paragraph{Why $\zeta=z^N$.}
Figure~\ref{fig:zN} shows the geometry.
The lifted system \eqref{eq:lifted} runs in \emph{cycle time}. Its index $\kappa$ advances
by one when the original index $n$ advances by $N$. Its transfer matrix is therefore written
in a transform variable $\zeta$ for which $\zeta^{-1}$ means ``one cycle later''. One cycle
later is $N$ samples later in the original time, and a delay of $N$ samples is $z^{-N}$. Hence
\[
  \zeta^{-1}=z^{-N},\qquad \zeta=z^{N}.
\]
Three consequences are worth keeping in mind.
\begin{enumerate}
\item On the unit circle,
  \[
    \zeta=\e^{\im\theta},\qquad \theta=N\omega .
  \]
  One full turn of $\theta$ corresponds to $\omega\in[0,\omega_p)$, a single pumping period.
  The lifted system sees frequencies only modulo $\omega_p$.
\item The $N$ frequencies
  \[
    \omega,\ \ \omega+\omega_p,\ \ \dots,\ \ \omega+(N-1)\omega_p,
    \qquad\text{i.e.\ the rotations } z_j=z\e^{\im2\pi j/N} \text{ of Section~\ref{sec:fdbg}},
  \]
  all give the same $\zeta$. Blocking the signals is a decimation by $N$, and decimation folds
  (aliases) these $N$ frequencies onto one. The lifted description does not lose them. They are
  distinguished by the \emph{phases} across the $N$ components of $\lift u$ and $\lift y$, not
  by $\zeta$.
\item A pole $\lambda$ of $G(\zeta)$ is a Floquet multiplier. In the original time it appears
  as the $N$ roots of
  \[
    z^N=\lambda .
  \]
  This is the origin of the replicated poles of Section~\ref{sec:poles}. It is also the origin
  of the error amplification of Section~\ref{sec:power} when a multiplier is estimated from a
  pole.
\end{enumerate}
In multirate signal processing the same construction is the polyphase decomposition. The
components of $\lift u[\kappa]$ are the $N$ polyphase components of $u$. The $(p,q)$ block of
$G(z^N)$ is the transfer function from the $q$th input phase to the $p$th output phase.

\begin{example}[Three sections, changing dimension]
\label{ex:n3}
Let $N=3$ with scalar input and output and $D\equiv0$. The state dimensions are
\[
  (d_0,d_1,d_2)=(3,3,2),
\]
so the system matrices have the sizes
\begin{align*}
  A[0]&\in\R^{3\times3}, & A[1]&\in\R^{2\times3}, & A[2]&\in\R^{3\times2},\\
  B[0]&\in\R^{3}, & B[1]&\in\R^{2}, & B[2]&\in\R^{3},\\
  C[0]&\in\R^{1\times3}, & C[1]&\in\R^{1\times3}, & C[2]&\in\R^{1\times2}.
\end{align*}
The state loses one dimension between sections $1$ and $2$ and regains it between $2$ and $0$.
One cycle from $\Sig_0$ reads
\begin{align*}
  x[1]&=A[0]x[0]+B[0]u[0],\\
  x[2]&=A[1]x[1]+B[1]u[1]\\
      &=A[1]A[0]\,x[0]+A[1]B[0]\,u[0]+B[1]\,u[1],\\
  x[3]&=A[2]x[2]+B[2]u[2]\\
      &=A[2]A[1]A[0]\,x[0]+A[2]A[1]B[0]\,u[0]+A[2]B[1]\,u[1]+B[2]\,u[2],
\end{align*}
with outputs
\begin{align*}
  y[0]&=C[0]x[0],\\
  y[1]&=C[1]A[0]x[0]+C[1]B[0]u[0],\\
  y[2]&=C[2]A[1]A[0]x[0]+C[2]A[1]B[0]u[0]+C[2]B[1]u[1].
\end{align*}
Hence, colouring every block by the section whose input it carries (columns of $\Gamma$ and
$\Lambda$) or whose output it produces (rows of $\Omega$),
\[
  \Phi=A[2]A[1]A[0]\in\R^{3\times3},\qquad
  \Gamma=\begin{bmatrix}\cA{A[2]A[1]B[0]}&\cB{A[2]B[1]}&\cC{B[2]}\end{bmatrix}\in\R^{3\times3},
\]
\[
  \Omega=\begin{bmatrix}\cA{C[0]}\\ \cB{C[1]A[0]}\\ \cC{C[2]A[1]A[0]}\end{bmatrix}\in\R^{3\times3},
  \qquad
  \Lambda=\begin{bmatrix}0&0&0\\ \cA{C[1]B[0]}&0&0\\ \cA{C[2]A[1]B[0]}&\cB{C[2]B[1]}&0\end{bmatrix},
\]
\begin{center}\seclegend{}.\end{center}
Reading the colours: the column of $\Gamma$ for the input at section $q$ is the product of all
maps \emph{after} $q$ applied to $B[q]$, the row of $\Omega$ for the output at section $j$ is $C[j]$
times all maps \emph{before} $j$, and the entry $(j,q)$ of $\Lambda$ is the path from input $q$ to
output $j$ inside the cycle, which exists only for $q<j$. Several points are visible.
\begin{itemize}
\item Every product is well defined, although no $A[n]$ is square except $A[0]$.
\item $\Phi$ is $3\times3$ of rank at most $2$, because the cycle passes through the
  two-dimensional $\Sig_2$. There are at most two nonzero multipliers and at least one zero
  eigenvalue.
\item The monodromy at $\Sig_2$ is
  \[
    A[1]A[0]A[2]\in\R^{2\times2}.
  \]
  It has the same nonzero eigenvalues (Theorem~\ref{thm:invariance}).
\item Where the zero eigenvalue goes. Since $\det(\zeta I-\Phi)=\zeta(\zeta-\lambda_1)(\zeta-\lambda_2)$,
  every entry of $(\zeta I-\Phi)^{-1}$ carries the factor $\zeta$ in its denominator. Split
  $\Phi=V\diag(S,0)V^{-1}$ with $S$ invertible (the zero eigenvalue is semisimple here) and let
  $P_0$ be the projector onto the null space of $\Phi$ along its range. Then
  \[
    G(\zeta)=\underbrace{\Omega_S(\zeta I-S)^{-1}\Gamma_S}_{\text{denominator }a(\zeta)=(\zeta-\lambda_1)(\zeta-\lambda_2)}
      \;+\;\underbrace{\zeta^{-1}\,\Omega P_0\Gamma}_{\text{one-cycle delay}}\;+\;\Lambda .
  \]
  The factor $\zeta$ does not cancel in general: $\Omega P_0\Gamma$ is the response transmitted
  through the superstable direction, nonzero whenever that direction is excited by some input
  section and seen by some output section. But its contribution is a \emph{finite impulse
  response} of one cycle, $\zeta^{-1}=z^{-N}$ times a constant matrix, not a dynamic mode. The
  Floquet multipliers are the poles of the first term alone; the zero eigenvalue only adds a
  delay term. In the rational form of Section~\ref{sec:poles} such delays sit in the numerator,
  which is what ``poles at $z=0$'' means there.
\item The strictly lower triangular $\Lambda$ records the within-cycle paths. An input at
  section $0$ reaches the outputs at sections $1$ and $2$. An input at section $1$ reaches only
  the output at section $2$. An input at section $2$ reaches none.
\end{itemize}
\end{example}

\begin{example}[Running example, continued: the lifted system]
\label{ex:runlift}
For Example~\ref{ex:run} at the reference section $\Sig_0$, the lifted matrices are, with the same
colour code (columns of $\Gamma$ and $\Lambda$: input section; rows of $\Omega$: output section;
Fig.~\ref{fig:exlift} shows the same matrices with the section bars drawn),
\[
  \Phi=\cD{A[3]}\,\cC{A[2]}\,\cB{A[1]}\,\cA{A[0]}=\begin{bmatrix}\tfrac14&1\\ \tfrac18&\tfrac12\end{bmatrix},\qquad
  \Gamma=\begin{bmatrix}\cA{\tfrac12}&\cB{\tfrac12}&\cC{1}&\cD{0}\\ \cA{\tfrac14}&\cB{\tfrac14}&\cC{\tfrac12}&\cD{1}\end{bmatrix},
\]
\[
  \Omega=\begin{bmatrix}\cA{1}&\cA{0}\\ \cB{\tfrac12}&\cB{1}\\ \cC{\tfrac12}&\cC{2}\\ \cD{\tfrac14}&\cD{1}\end{bmatrix},\qquad
  \Lambda=\begin{bmatrix}0&0&0&0\\0&0&0&0\\ \cA{1}&\cB{1}&0&0\\ \cA{\tfrac12}&\cB{\tfrac12}&\cC{1}&0\end{bmatrix},
  \qquad \seclegend{\ \colorbox{secD!30}{section $3$}}.
\]
\begin{figure}[!htbp]\centering
\begin{tikzpicture}[font=\small,
  mat/.style={matrix of math nodes,nodes={minimum width=2.0em,minimum height=1.6em,anchor=center,inner sep=1pt},
              left delimiter={[},right delimiter={]},column sep=1pt,row sep=1pt}]
  \def\colbars#1{
    \foreach \c/\col in {1/secA,2/secB,3/secC,4/secD} {
      \fill[\col!80] ($(#1-1-\c.north west)+(0.1em,0.45em)$) rectangle ($(#1-1-\c.north east)+(-0.1em,0.8em)$);
      \node[font=\scriptsize,anchor=south] at ($(#1-1-\c.north)+(0,0.85em)$) {$u[\the\numexpr\c-1]$};}}
  \def\rowbars#1{
    \foreach \r/\col in {1/secA,2/secB,3/secC,4/secD} {
      \fill[\col!80] ($(#1-\r-1.north west)+(-1.25em,-0.1em)$) rectangle ($(#1-\r-1.south west)+(-0.9em,0.1em)$);
      \node[font=\scriptsize,anchor=east] at ($(#1-\r-1.west)+(-1.35em,0)$) {$y[\the\numexpr\r-1]$};}}
  \matrix[mat] (G) at (0,0) {\tfrac12 & \tfrac12 & 1 & 0 \\ \tfrac14 & \tfrac14 & \tfrac12 & 1 \\};
  \colbars{G}
  \node[anchor=east] at ($(G.west)+(-0.6em,0)$) {$\Gamma=$};
  \node[below=0.4em of G,font=\footnotesize,align=center] {column $q$: the input $u[q]$\\ it carries into the next cycle};
  \matrix[mat] (O) at (5.1,0) {1 & 0 \\ \tfrac12 & 1 \\ \tfrac12 & 2 \\ \tfrac14 & 1 \\};
  \rowbars{O}
  \node[anchor=east] at ($(O.west)+(-3.4em,0)$) {$\Omega=$};
  \node[below=0.4em of O,font=\footnotesize,align=center] {row $j$: the output $y[j]$\\ it produces from the state at $\Sig_0$};
  \matrix[mat] (L) at (10.2,0) {0 & 0 & 0 & 0 \\ 0 & 0 & 0 & 0 \\ 1 & 1 & 0 & 0 \\ \tfrac12 & \tfrac12 & 1 & 0 \\};
  \begin{scope}[on background layer]
    \foreach \r/\c in {1/1,1/2,1/3,1/4,2/1,2/2,2/3,2/4,3/3,3/4,4/4} {
      \fill[gray!18] ($(L-\r-\c.north west)+(0.05em,-0.05em)$) rectangle ($(L-\r-\c.south east)+(-0.05em,0.05em)$);}
  \end{scope}
  \colbars{L}\rowbars{L}
  \node[anchor=east] at ($(L.west)+(-3.4em,0)$) {$\Lambda=$};
  \node[below=0.4em of L,font=\footnotesize,align=center] {entry $(j,q)$: path from $u[q]$ to $y[j]$ inside the cycle;\\ grey: structurally zero ($q\ge j$)};
\end{tikzpicture}
\caption{The lifted matrices of the running example with section bars: colours mark the input
section of a column (bars above) and the output section of a row (bars on the left). Each column of
$\Gamma$ carries the input of one section into the state at the next $\Sig_0$; each row of $\Omega$
produces the output of one section from the state at $\Sig_0$; $\Lambda$ holds the within-cycle
paths, and its upper triangle is structurally zero because an input cannot reach an output at an
earlier section of the same cycle. The lifted state has $d_0=2$ components: the two rows of $\Gamma$
and the two columns of $\Omega$.}
\label{fig:exlift}
\end{figure}
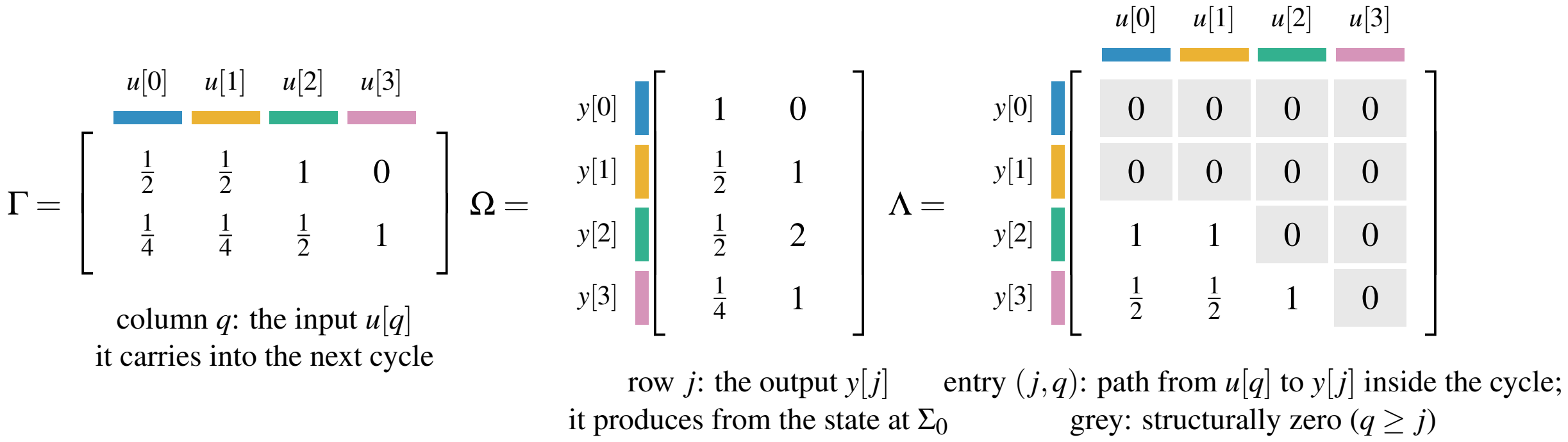
The lifted system has two states (the dimension at $\Sig_0$), four inputs and four outputs (one per
section). Its Markov parameters are $\Lambda$, then
\[
  \Omega\Gamma=\begin{bmatrix}\tfrac12&\tfrac12&1&0\\ \tfrac12&\tfrac12&1&1\\ \tfrac34&\tfrac34&\tfrac32&2\\ \tfrac38&\tfrac38&\tfrac34&1\end{bmatrix},\qquad
  \Omega\Phi\Gamma=\begin{bmatrix}1\\ 1\\ \tfrac32\\ \tfrac34\end{bmatrix}\begin{bmatrix}\tfrac38&\tfrac38&\tfrac34&1\end{bmatrix},\qquad
  \Omega\Phi^{k}\Gamma=\bigl(\tfrac34\bigr)^{k-1}\,\Omega\Phi\Gamma\quad(k\ge1).
\]
The monodromy has rank one, $\Phi=v\,r^{\!\top}$ with $v=(1,\tfrac12)^{\!\top}$ and
$r=(\tfrac14,1)^{\!\top}$, $r^{\!\top}v=\tfrac34$: the state that crosses the section boundary and
survives one more cycle lives on the line spanned by $v$, so from the second cycle on every Markov
parameter is $\tfrac34$ times the previous one. The first one, $\Omega\Gamma$, is not of this form:
the input at section $3$ enters along $B[3]=(0,1)^{\!\top}$, outside the range of $\Phi$, and is seen
at the outputs of the next cycle before $\Phi$ has acted. This is exactly the one-cycle delay term
of Example~\ref{ex:n3}: with $(\zeta I-\Phi)^{-1}=\zeta^{-1}\bigl(I+v r^{\!\top}/(\zeta-\tfrac34)\bigr)$,
\[
  G(\zeta)=\Lambda+\zeta^{-1}\,\Omega\Gamma+\zeta^{-1}\,\frac{(\Omega v)(r^{\!\top}\Gamma)}{\zeta-\tfrac34}
  =\Lambda+\zeta^{-1}\,\Omega\Gamma+\frac{\zeta^{-1}}{\zeta-\tfrac34}
  \begin{bmatrix}1\\ 1\\ \tfrac32\\ \tfrac34\end{bmatrix}\begin{bmatrix}\tfrac38&\tfrac38&\tfrac34&1\end{bmatrix}.
\]
The only pole is $\zeta=\tfrac34$; the zero eigenvalue of $\Phi$ produces the delay $\zeta^{-1}$ and
no mode. The lower
triangle of $\Lambda$ says which inputs reach which outputs within the cycle: the inputs at sections
$0$ and $1$ reach the outputs at sections $2$ and $3$, the input at section $2$ only the output at
section $3$, and nothing reaches the outputs at sections $0$ and $1$ inside the cycle, since
$C[1]B[0]=0$.
\end{example}

\subsection{The HTF--lifting correspondence}
\label{sec:corr}

\begin{figure}[!htbp]\centering
\begin{tikzpicture}[x=0.78cm,y=0.78cm,font=\small]
  \def\N{3}
  \foreach \kap/\col in {0/blue!8,1/blue!8} {
    \foreach \jin/\shade in {-1/orange!30,0/blue!15,1/violet!15} {
      \pgfmathtruncatemacro{\x}{(\jin+1)*3}
      \pgfmathtruncatemacro{\y}{\kap*3}
      \pgfmathtruncatemacro{\jj}{\kap-\jin}
      \ifnum\jj<0 \else
        \fill[\shade] (\x,-\y) rectangle (\x+3,-\y-3);
      \fi
    }}
  \foreach \n in {0,...,5} \foreach \k in {-3,...,5} {
    \pgfmathtruncatemacro{\x}{\k+3}
    \ifnum\k>\n \fill[white] (\x,-\n) rectangle (\x+1,-\n-1); \fi }
  \draw[gray!60] (0,0) grid[step=1] (9,-6);
  \draw[thick] (0,0) -- (9,0) -- (9,-6) -- (0,-6) -- cycle;
  \foreach \k in {0,3,6} \draw[thick] (\k,0) -- (\k,-6);
  \draw[thick] (0,-3) -- (9,-3);
  \foreach \k in {-3,...,5} {\pgfmathtruncatemacro{\x}{\k+3} \node[above,font=\footnotesize] at (\x+0.5,0) {$\k$};}
  \foreach \n in {0,...,5} \node[left,font=\footnotesize] at (0,-\n-0.5) {$\n$};
  \node[above=10pt,font=\footnotesize] at (1.5,0) {input cycle $-1$};
  \node[above=10pt,font=\footnotesize] at (4.5,0) {input cycle $0$};
  \node[above=10pt,font=\footnotesize] at (7.5,0) {input cycle $1$};
  \node[above=22pt,font=\footnotesize] at (4.5,0) {input time $k$};
  \node[rotate=90,font=\footnotesize,anchor=south] at (-0.75,-3) {output time $n$};
  \node[font=\footnotesize,right] at (9.1,-1.5) {output cycle $0$};
  \node[font=\footnotesize,right] at (9.1,-4.5) {output cycle $1$};
  \node[font=\footnotesize] at (4.5,-1.3) {$\lift G[0]=\Lambda$};
  \node[font=\footnotesize] at (1.5,-1.5) {$\lift G[1]$};
  \node[font=\footnotesize] at (7.5,-4.3) {$\lift G[0]$};
  \node[font=\footnotesize] at (4.5,-4.5) {$\lift G[1]$};
  \node[font=\footnotesize] at (1.5,-4.5) {$\lift G[2]$};
  \draw[red!70!black,very thick] (3.5,-1.5) -- (7.5,-5.5);
  \node[red!70!black,font=\footnotesize,below right] at (7.3,-5.6) {lag $r=n-k=1$};
  \draw[red!70!black,very thick,dashed] (0.5,-1.5) -- (4.5,-5.5);
  \node[red!70!black,font=\footnotesize,fill=white,inner sep=1pt] at (2.1,-3.9) {$r=4$};
  \node[font=\footnotesize,gray!60!black] at (4.5,-7.0) {block row $p=n\bmod N$, block column $q=k\bmod N$, block index $j=\lfloor n/N\rfloor-\lfloor k/N\rfloor$};
\end{tikzpicture}
\caption{The time-periodic impulse response $H[n,k]$ for $N=3$ (rows: output time $n$, columns:
input time $k$; white cells are zero by causality). The lifting cuts the plane into $3\times3$
blocks $\lift G[j]$ indexed by the number of cycles $j$ between input and output cycle;
$\lift G[0]=\Lambda$ is block lower triangular. The harmonics read the same plane along
diagonals of constant lag $r=n-k$ (red): the sequence of $N$ values on a diagonal is
$N$-periodic in $n$ and its Fourier coefficients are $H_m[r]$. Each cell belongs to exactly one
block $(j,p,q)$ and to exactly one diagonal $r=p-q+jN$, which is the content of the proof of
Theorem~\ref{thm:lift}.}
\label{fig:tiling}
\end{figure}
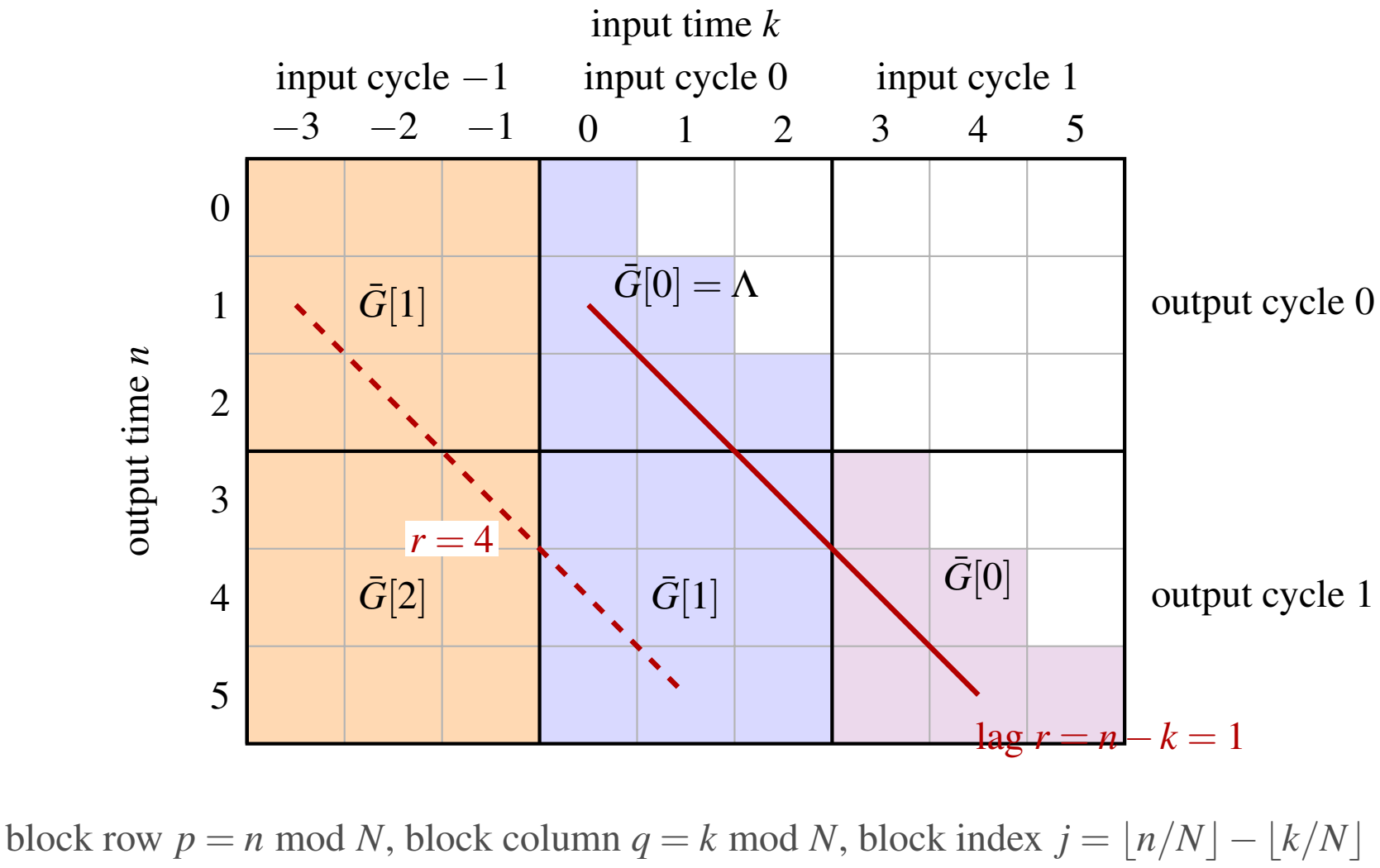

The harmonics $H_m(z)$ and the lifted transfer matrix $G(\zeta)$ are two complete descriptions
of the same system. A dictionary between them must therefore exist. Both are built from the
same object, the time-periodic impulse response $H[n,k]$ of \eqref{eq:impulse}, in two
different ways.
\begin{itemize}
\item The harmonics fix a lag $r=n-k$. They take the Fourier coefficients of the $N$-periodic
  sequence
  \[
    n\mapsto H[n,n-r]
  \]
  and then $z$-transform in $r$ (eq.~\eqref{eq:fourierH}--\eqref{eq:htf}).
\item The lifted impulse response cuts the $(n,k)$ plane into $N\times N$ blocks, one per
  pair of cycles. It then $z$-transforms in the cycle index.
\end{itemize}
Figure~\ref{fig:tiling} shows the two bookkeepings on the same picture. The derivation below
translates one into the other.

\paragraph{Step 1: the lifted impulse response is $H[n,k]$ cut into blocks.}
Since \eqref{eq:lifted} is LTI, its output is a convolution in cycle time,
\[
  \lift y[\kappa]=\sum_{j\ge0}\lift G[j]\,\lift u[\kappa-j],
  \qquad
  \lift G[0]=\Lambda,\qquad
  \lift G[j]=\Omega\Phi^{j-1}\Gamma\quad(j\ge1),
\]
and its transfer matrix is the corresponding power series,
\[
  G(\zeta)=\sum_{j\ge0}\lift G[j]\,\zeta^{-j}.
\]
Unstack $\lift y$ and $\lift u$. The $(p,q)$ block of $\lift G[j]$ is the response at time
$\kappa N+p$ to an input at time $(\kappa-j)N+q$:
\begin{equation}
  [\lift G[j]]_{pq}=H[\kappa N+p,\ (\kappa-j)N+q]=H[p,\ q-jN].
  \label{eq:blocks}
\end{equation}
Periodicity, $H[n+N,k+N]=H[n,k]$, was used to drop $\kappa$. Conversely, every pair $(n,k)$
with $n\ge k$ lies in exactly one block, namely
\[
  p=n\bmod N,\qquad q=k\bmod N,\qquad j=\lfloor n/N\rfloor-\lfloor k/N\rfloor
\]
(Fig.~\ref{fig:tiling}).

\paragraph{Step 2: the harmonics read the same plane along diagonals.}
By \eqref{eq:fourierH}--\eqref{eq:htf},
\[
  H_m(z)=\sum_{r\ge0}H_m[r]\,z^{-r},\qquad
  H_m[r]=\frac1N\sum_{p=0}^{N-1}H[p,p-r]\,\e^{-\im\frac{2\pi m}{N}p}.
\]
In words: for each lag $r$ take the $N$ cells on the diagonal $n-k=r$, one per output phase
$p$, and form their $m$th Fourier coefficient.

\paragraph{Step 3: change the summation variables.}
Consider a cell on the diagonal $r$ in block row $p$. Its input time is $k=p-r$. This cell
lies in block column $q$ of block $j$, where
\[
  q=(p-r)\bmod N,\qquad j=\frac{p-q-r}{-N},\qquad\text{i.e.}\qquad r=p-q+jN .
\]
Fix $p$ and let $r$ run over $0,1,2,\dots$. Then the pair $(j,q)$ runs over all
$q\in\{0,\dots,N-1\}$ and all $j\ge0$, with a single exception: $j=0$ requires $q\le p$. The
cells with $q>p$ in the diagonal block lie above the diagonal and would have $r<0$.
Substituting,
\[
  H_m(z)=\frac1N\sum_{p=0}^{N-1}\e^{-\im\frac{2\pi m}{N}p}\sum_{q=0}^{N-1}z^{-(p-q)}
         \sum_{j\ge j_0(p,q)}z^{-jN}\,[\lift G[j]]_{pq},
\]
with the starting index
\[
  j_0(p,q)=\begin{cases}0,&q\le p,\\1,&q>p.\end{cases}
\]

\paragraph{Step 4: the excluded terms are zero anyway.}
The terms excluded for $q>p$ are those with $j=0$, i.e.\ the entries $[\Lambda]_{pq}$ with
$q>p$. These vanish by causality, since $\Lambda$ is block lower triangular. The inner sum may
therefore start at $j=0$ for all $(p,q)$, and then
\[
  \sum_{j\ge0}z^{-jN}[\lift G[j]]_{pq}=[G(z^N)]_{pq}.
\]
This proves:

\begin{theorem}
\label{thm:lift}
The harmonics \eqref{eq:htf} and the lifted transfer matrix \eqref{eq:G} satisfy
\begin{equation}
  H_m(z)=\frac1N\sum_{p=0}^{N-1}\sum_{q=0}^{N-1}\e^{-\im\frac{2\pi m}{N}p}\,z^{-(p-q)}\,[G(z^N)]_{pq}.
  \label{eq:HmG}
\end{equation}
\end{theorem}

\paragraph{How to read the formula.}
Three operations are composed, from the inside out.
\begin{enumerate}
\item The block
  \[
    [G(z^N)]_{pq}
  \]
  is the transfer function from the $q$th input phase to the $p$th output phase. It is written
  in cycle time, i.e.\ it is a function of $z^N$ only.
\item The factor
  \[
    z^{-(p-q)}
  \]
  converts cycle time to absolute time. The input at phase $q$ and the output at phase $p$ of
  the same cycle are $p-q$ samples apart. This delay is invisible in the lifted description.
\item The operation
  \[
    \frac1N\sum_{p}\e^{-\im2\pi mp/N}\,(\cdot)
  \]
  takes the $m$th Fourier coefficient over the output phase $p$. The sum over $q$ carries no
  weight, because the input phase does not enter the definition of $H_m$. The harmonic index
  refers to how the response varies with the output time.
\end{enumerate}
Positive powers of $z$ occur for $q>p$, but they are only apparent. Those blocks have no
$\zeta^0$ term, so
\[
  z^{q-p}\,[G]_{pq}(z^N)\quad\text{starts at}\quad z^{q-p-N},
\]
a proper delay. Every $H_m$ is a power series in $z^{-1}$, as a causal transfer function must be.

\begin{example}[Sanity check: a time-invariant system]
\label{ex:lti}
Let all sections be alike. The system is then LTI, with impulse response $h[r]$ and transfer
function
\[
  H(z)=\sum_{r}h[r]\,z^{-r}.
\]
The HTF must reduce to $H_0=H$ and $H_m=0$ for $m\ne0$. Indeed, $H[n,k]=h[n-k]$, so by
\eqref{eq:blocks}
\[
  [\lift G[j]]_{pq}=h[p-q+jN],
  \qquad
  [G(z^N)]_{pq}=\sum_{j\ge0}h[p-q+jN]\,z^{-jN}.
\]
The second expression is the $(p-q)$th polyphase component of $H$. Summing over $q$ with the
delay factor gives, for every $p$,
\[
  \sum_{q}z^{-(p-q)}[G(z^N)]_{pq}
  =\sum_{q}\sum_{j}h[p-q+jN]\,z^{-(p-q+jN)}
  =H(z),
\]
because the double sum runs exactly once over every lag $r\ge0$. Then \eqref{eq:HmG} gives
\[
  H_m(z)=H(z)\cdot\frac1N\sum_{p}\e^{-\im2\pi mp/N}=H(z)\,\delta_{m0}.
\]
\end{example}

\begin{example}[Theorem~\ref{thm:lift} for $N=3$]
\label{ex:thmn3}
Continue Example~\ref{ex:n3} with
\[
  \Z_3=\{-1,0,1\},\qquad \varpi=\e^{-\im2\pi/3},\qquad \e^{-\im2\pi mp/3}=\varpi^{mp}.
\]
Write $G_{pq}$ for $G_{pq}(z^3)$. Formula \eqref{eq:HmG} gives
\begin{align*}
  H_0(z)&=\tfrac13\bigl(G_{00}+G_{11}+G_{22}+z^{-1}(G_{10}+G_{21})+z^{-2}G_{20}+z(G_{01}+G_{12})+z^{2}G_{02}\bigr),\\
  H_{1}(z)&=\tfrac13\bigl(G_{00}+\varpi G_{11}+\varpi^{2}G_{22}+z^{-1}(\varpi G_{10}+\varpi^{2}G_{21})+z^{-2}\varpi^{2}G_{20}\\
  &\qquad\quad+z(G_{01}+\varpi G_{12})+z^{2}G_{02}\bigr),
\end{align*}
and $H_{-1}$ is $H_1$ with $\varpi$ replaced by $\bar\varpi$. Three features are visible.
\begin{enumerate}
\item The positive powers
  \[
    z\,G_{01},\qquad z\,G_{12},\qquad z^2G_{02}
  \]
  are harmless. The corresponding blocks have no constant term, since the upper triangle of
  $\Lambda$ is zero. These terms therefore start at $z^{-2}$, $z^{-2}$ and $z^{-1}$
  respectively. Every harmonic is a series in $z^{-1}$.
\item The diagonal blocks enter $H_0$ with equal weights and the modulation harmonics with the
  cube roots of unity. A system whose three sections respond identically, i.e.\
  \[
    G_{00}=G_{11}=G_{22}\quad\text{and corresponding off-diagonal blocks equal},
  \]
  has $H_{\pm1}\equiv0$.
\item Every block of $G(z^3)$ is a polynomial in $z^{-3}$ over the denominator $a(z^3)$; the
  zero eigenvalue of $\Phi$ adds only the one-cycle delay $z^{-3}\Omega P_0\Gamma$
  (Example~\ref{ex:n3}). Every pole $z\neq0$ of every harmonic therefore satisfies
  \[
    z^3\in\{\lambda_1,\lambda_2\}.
  \]
  Each multiplier produces three poles, its three cube roots.
\end{enumerate}
\end{example}

\begin{example}[Running example, continued: the correspondence checked numerically]
\label{ex:runcheck}
Take the input frequency $f=\tfrac18$ cycle per period, i.e.\ $\bar\omega=2\pi f/N=\pi/16$ and
$z=\e^{\im\pi/16}$, so that $\zeta=z^4=\e^{\im\pi/4}$. From the lifted matrices of
Example~\ref{ex:runlift}, $G(\e^{\im\pi/4})=\Omega(\e^{\im\pi/4}I-\Phi)^{-1}\Gamma+\Lambda$, and
Theorem~\ref{thm:lift} turns its sixteen entries into the four harmonics at this frequency:
\[
  H_0=0.702-5.000\im,\qquad H_1=-0.429+1.010\im,\qquad H_{-1}=-0.207+0.671\im,\qquad H_{-2}=0.088-0.784\im .
\]
The same four numbers come out of the impulse-response definition \eqref{eq:fourierH} summed as
a $z$-transform (the two routes agree to $10^{-12}$). The fundamental is the largest because the
multiplier $\tfrac34$ makes $|\zeta-\tfrac34|$ small near $f=0$; the modulation harmonics are of
order one, as the impulse responses of Fig.~\ref{fig:exhtf} suggest. Nothing in this computation
used square matrices.
\end{example}

\subsection{Matrix form: the HTF matrix}
\label{sec:htfmatrix}

Theorem~\ref{thm:lift} gives the harmonics one at a time. The same content can be stated as a
single matrix identity. This form is often easier to work with. It also makes the relation to
the classical harmonic-balance formulation of LTP systems explicit.

\paragraph{Exponentially modulated periodic signals.}
In LTI theory the natural test signals are the geometric sequences $z^n$, because an LTI system
maps $z^n$ to $H(z)z^n$. For an $N$-periodic system the natural test signals are geometric
sequences with an $N$-periodic modulation,
\begin{equation}
  u[n]=\sum_{k\in\Z_N}u_k\,\bigl(z\,\e^{\im\omega_p k}\bigr)^{n},\qquad u_k\in\C^{l},
  \label{eq:emp}
\end{equation}
called \emph{exponentially modulated periodic} (EMP) signals \cite{wereley1990}. The
coefficient vector
\[
  \mathbf u=\begin{bmatrix}u_0\\u_1\\\vdots\\u_{N-1}\end{bmatrix}\in\C^{Nl}
\]
collects the $N$ harmonics of the modulation. The plain geometric sequence $u[n]=z^n$ is the
special case $\mathbf u=[1\ \ 0\ \ \cdots\ \ 0]^{\!\top}$.

Consider one component of \eqref{eq:emp}, the line $u_k(z\e^{\im\omega_p k})^n$. By
\eqref{eq:htfw} it produces output lines at $z\e^{\im\omega_p(k+m)}$ with gains
$H_m(z\e^{\im\omega_p k})$. The steady-state output is therefore again EMP with the same
ratio $z$,
\[
  y[n]=\sum_{j\in\Z_N}y_j\,\bigl(z\,\e^{\im\omega_p j}\bigr)^{n}.
\]
Collecting the contributions to line $j$ (indices modulo $N$) gives
\begin{equation}
  y_j=\sum_{k\in\Z_N}H_{j-k}\bigl(z\,\e^{\im\omega_p k}\bigr)u_k
  \qquad\Longleftrightarrow\qquad
  \mathbf y=\mathcal H(z)\,\mathbf u,\qquad
  [\mathcal H(z)]_{jk}=H_{j-k}\bigl(z\,\e^{\im\frac{2\pi}{N}k}\bigr).
  \label{eq:htfmatrix}
\end{equation}
The matrix $\mathcal H(z)\in\C^{Np\times Nl}$ is the \emph{HTF matrix}. EMP signals are its
``eigen-signals'', in the same sense in which $z^n$ is an eigen-signal of an LTI system. The
matrix $\mathcal H(z)$ takes the place of the scalar gain $H(z)$. Its structure is simple.
\begin{itemize}
\item The main block diagonal holds $H_0$ at the $N$ rotations of $z$.
\item The $m$th cyclic sub-diagonal holds $H_m$ at the same rotations.
\end{itemize}
For $N=3$, with $\epsilon=\e^{\im2\pi/3}$ and $H_{\pm2}=H_{\mp1}$,
\begin{equation}
  \mathcal H(z)=
  \begin{bmatrix}
    H_0(z)   & H_{-1}(z\epsilon) & H_{1}(z\epsilon^2)\\
    H_1(z)   & H_0(z\epsilon)    & H_{-1}(z\epsilon^2)\\
    H_{-1}(z)& H_1(z\epsilon)    & H_0(z\epsilon^2)
  \end{bmatrix}.
  \label{eq:htfmatrix3}
\end{equation}
In continuous time the analogous matrix is doubly infinite. There are infinitely many
harmonics, and the matrix must be truncated for any computation. In discrete time with $N$
sections per period there are exactly $N$ harmonics and exactly $N$ rotations. Hence
$\mathcal H(z)$ is a finite matrix and \eqref{eq:htfmatrix} is exact.

\paragraph{The lifted system is the same matrix in another basis.}
Lifting also turns the periodic system into a finite matrix function, namely $G(\zeta)$ with
$\zeta=z^N$. The two are related by a change of basis.

\begin{theorem}[Matrix form of the correspondence]
\label{thm:liftmatrix}
Let $F$ be the unitary DFT matrix and define the block matrices
\[
  F=\Bigl[\tfrac{1}{\sqrt N}\,\e^{-\im2\pi mp/N}\Bigr]_{m,p\in\Z_N},
  \qquad
  F_p=F\otimes I_p,\qquad F_l=F\otimes I_l,
\]
\[
  Z_p(z)=\diag\bigl(I_p,\,zI_p,\,\dots,\,z^{N-1}I_p\bigr),
  \qquad
  Z_l(z)=\diag\bigl(I_l,\,zI_l,\,\dots,\,z^{N-1}I_l\bigr).
\]
For every $z\neq0$,
\begin{equation}
  \mathcal H(z)=F_p\,Z_p(z)^{-1}\,G(z^N)\,Z_l(z)\,F_l^{*},
  \qquad
  G(z^N)=Z_p(z)\,F_p^{*}\,\mathcal H(z)\,F_l\,Z_l(z)^{-1}.
  \label{eq:calH}
\end{equation}
On the unit circle the four outer factors are unitary. Hence $\mathcal H(\e^{\im\omega})$ and
$G(\e^{\im N\omega})$ are unitarily equivalent: same singular values, same rank, same norm.
\end{theorem}
\begin{proof}
Lift the EMP input \eqref{eq:emp} at $\Sig_0$. Within cycle $\kappa$ the $q$th sample is
\[
  u[\kappa N+q]=z^{\kappa N}\,z^{q}\sum_{k}u_k\,\e^{\im\frac{2\pi}{N}kq}
  =\zeta^{\kappa}\bigl[\sqrt N\,Z_l(z)\,F_l^{*}\,\mathbf u\bigr]_q ,
\]
because $[F^*]_{qk}=\e^{\im2\pi kq/N}/\sqrt N$. The lifted input is therefore geometric with
ratio $\zeta$,
\[
  \lift u[\kappa]=\zeta^\kappa\,\sqrt N\,Z_lF_l^*\,\mathbf u .
\]
The lifted LTI system responds with
\[
  \lift y[\kappa]=\zeta^\kappa\,\sqrt N\,G(\zeta)\,Z_lF_l^*\,\mathbf u .
\]
The output is EMP with coefficient vector $\mathbf y$. Reading its within-cycle samples in the
same way gives
\[
  \lift y[\kappa]=\zeta^\kappa\,\sqrt N\,Z_pF_p^*\,\mathbf y .
\]
Equate the two expressions for $\lift y[\kappa]$ and use $F_p^{-1}=F_p^*$. This gives the
first identity in \eqref{eq:calH}. The second follows by inverting the unitary and diagonal
factors. (Alternatively, substitute $z_k=z\e^{\im2\pi k/N}$ into \eqref{eq:HmG} and read off
the $(j,k)$ block.)
\end{proof}

\begin{figure}[!htbp]\centering
\begin{tikzpicture}[>=Stealth,font=\small,node distance=28mm and 46mm]
  \node (u) {$\mathbf u\in\C^{Nl}$ \ (harmonics of the EMP input)};
  \node (y) [right=of u] {$\mathbf y\in\C^{Np}$ \ (harmonics of the output)};
  \node (ub) [below=of u] {$\lift u[\kappa]=\zeta^{\kappa}\sqrt N\,Z_l(z)F_l^{*}\mathbf u$};
  \node (yb) [below=of y] {$\lift y[\kappa]=\zeta^{\kappa}\sqrt N\,Z_p(z)F_p^{*}\mathbf y$};
  \draw[->,thick] (u) -- node[above]{$\mathcal H(z)$ \ (HTF matrix, frequency basis)} (y);
  \draw[->,thick] (ub) -- node[below]{$G(\zeta)$ \ (lifted transfer matrix, time basis)} node[above]{\footnotesize samples of one cycle} (yb);
  \draw[->] (u) -- node[left,align=right]{within-cycle\\ inverse DFT $F^{*}$\\ and phases $Z(z)$} (ub);
  \draw[->] (y) -- node[right,align=left]{within-cycle\\ inverse DFT $F^{*}$\\ and phases $Z(z)$} (yb);
\end{tikzpicture}
\caption{The HTF matrix and the lifted transfer matrix are the same operator in two bases of the
$N$-dimensional space of within-cycle signals. Going down converts the $N$ harmonics of an
exponentially modulated periodic signal into the $N$ samples of one cycle (a DFT and the phase
$z^{q}$ accumulated up to sample $q$); the square commutes, which is
$\mathcal H(z)=F_pZ_p(z)^{-1}G(z^N)Z_l(z)F_l^{*}$.}
\label{fig:square}
\end{figure}
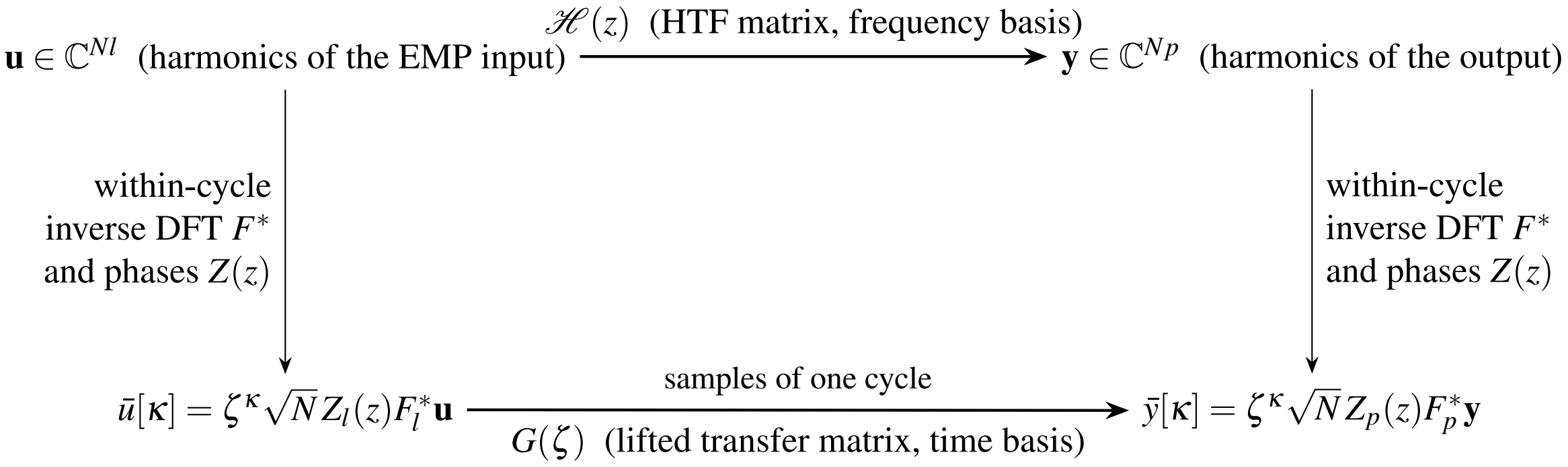

The proof shows what the factors are (Fig.~\ref{fig:square}).
\begin{itemize}
\item The $N$-dimensional space of within-cycle signals can be described in the \emph{time
  basis} (which sample $q$ of the cycle) or in the \emph{frequency basis} (which harmonic $k$
  of the modulation).
\item Lifting uses the time basis. The HTF matrix uses the frequency basis. The DFT matrix $F$
  maps between them.
\item The diagonal factor $Z(z)$ accounts for the phase $z^{q}$ that a signal of ratio $z$
  accumulates between the start of the cycle and its $q$th sample. On the unit circle it is a
  pure phase.
\item Both descriptions are finite because the period is finite. Neither needs square or
  invertible $A[n]$.
\end{itemize}

\begin{example}[The matrices for $N=3$]
Take scalar input and output and $\varpi=\e^{-\im2\pi/3}$. Then
\[
  F=\frac1{\sqrt3}\begin{bmatrix}1&1&1\\1&\varpi&\varpi^2\\1&\varpi^2&\varpi\end{bmatrix},\qquad
  Z(z)=\begin{bmatrix}1&&\\&z&\\&&z^2\end{bmatrix},
\]
and the inner product of the three middle factors is
\[
  Z(z)^{-1}G(z^3)Z(z)=\bigl[z^{-(p-q)}G_{pq}(z^3)\bigr]_{p,q}.
\]
Three entries of $F\,[z^{-(p-q)}G_{pq}]\,F^*$ check against \eqref{eq:htfmatrix3}:
\begin{align*}
  (0,0):&\quad \tfrac13\textstyle\sum_{p,q}z^{-(p-q)}G_{pq}=H_0(z)
         &&\text{(the formula of Example~\ref{ex:thmn3}),}\\
  (1,0):&\quad \tfrac13\textstyle\sum_{p,q}\varpi^{p}z^{-(p-q)}G_{pq}=H_1(z),\\
  (1,1):&\quad \tfrac13\textstyle\sum_{p,q}\varpi^{p-q}z^{-(p-q)}G_{pq}=H_0(z\bar\varpi)=H_0(z\epsilon)
         &&\text{(the fundamental at the rotated point).}
\end{align*}
\end{example}

\paragraph{Consequences.}
\begin{enumerate}
\item \emph{Gains.} The singular values of $\mathcal H(\e^{\im\omega})$ are the principal gains
  of the periodic system on EMP inputs at frequency $\omega$. By \eqref{eq:calH} they equal the
  singular values of $G(\e^{\im N\omega})$. Taking the supremum over $\omega$,
  \[
    \text{$\ell^2$-induced norm of the periodic system}
    \;=\;
    \text{$\mathcal H_\infty$ norm of its lifted system}.
  \]
  This now holds for dimension-varying systems as well.
\item \emph{One pumping period suffices.} The substitution $z\mapsto z\e^{\im\omega_p}$
  permutes the rotations cyclically. Hence $\mathcal H(z\e^{\im\omega_p})$ equals
  $\mathcal H(z)$ after a cyclic shift of its block rows and block columns. The HTF matrix on $\omega\in[0,\omega_p)$
  therefore contains the entire frequency response. This is the matrix way of saying that
  $G$ depends on $z$ only through $\zeta=z^N$.
\item \emph{Poles.} Insert $G(\zeta)=\Omega(\zeta I-\Phi)^{-1}\Gamma+\Lambda$ into
  \eqref{eq:calH}. Every entry of $\mathcal H(z)$ is then rational with denominator
  \[
    \prod_i\bigl(z^N-\lambda_i\bigr)
  \]
  over the nonzero multipliers. This is the pole structure of Section~\ref{sec:poles} in one
  line.
\item \emph{Inversion.} The second identity in \eqref{eq:calH} recovers the lifted transfer
  matrix from the harmonics. This is the inverse correspondence of Section~\ref{sec:inverse}.
  It is also the starting point of the identification scheme of Section~\ref{sec:hl}.
\end{enumerate}

\subsection{Pole structure}
\label{sec:poles}

\begin{corollary}
\label{cor:poles}
Let $\lambda_1,\dots,\lambda_{n_*}$ be the nonzero eigenvalues of $\Phi$ (with multiplicity),
and let $\nu$ be the nilpotency index of $\Phi$ on its generalised null space. Put
\[
  a(\zeta)=\prod_{i=1}^{n_*}(\zeta-\lambda_i).
\]
Then for every $m$
\begin{equation}
  H_m(z)=\frac{\mathcal N_m(z)}{a(z^N)},\qquad
  \mathcal N_m(z)=\sum_{j=0}^{n_*+\nu}\sum_{\rho=0}^{N-1}c_{m,j,\rho}\,z^{-\rho-jN}.
  \label{eq:structured}
\end{equation}
Consequently:
\begin{enumerate}[label=(\roman*)]
\item Every pole $z\neq0$ of every harmonic satisfies
  \[
    z^N\in\spec\Phi\setminus\{0\}.
  \]
  The nilpotent part contributes only a finite impulse response, i.e.\ poles at $z=0$.
\item The poles are section independent (Theorem~\ref{thm:invariance}). The numerators, and
  hence the zeros, are not.
\item Each $\lambda_i=|\lambda_i|\e^{\im\theta_i}$ contributes the $N$ poles
  \[
    p_{i,k}=|\lambda_i|^{1/N}\,\e^{\im(\theta_i+2\pi k)/N},\qquad k\in\Z_N .
  \]
  These form a principal resonance at $f=\theta_i/2\pi$ cycles per period and replicas at
  $f+k$.
\end{enumerate}
\end{corollary}
\begin{proof}
Write
\[
  \Phi=V\diag(S,\mathrm N)V^{-1},
\]
with $S$ invertible and $\mathrm N$ nilpotent of index $\nu$. For the invertible part,
\[
  (\zeta I-S)^{-1}=\zeta^{-1}\,\frac{\operatorname{adj}(I-\zeta^{-1}S)}{\tilde a(\zeta^{-1})},
  \qquad
  \tilde a(\zeta^{-1})=\prod_{i=1}^{n_*}(1-\lambda_i\zeta^{-1}).
\]
Its entries are polynomials of degree $\le n_*$ in $\zeta^{-1}$ over $\tilde a$. For the
nilpotent part,
\[
  (\zeta I-\mathrm N)^{-1}=\sum_{j=1}^{\nu}\mathrm N^{j-1}\zeta^{-j}.
\]
Over the common denominator, every entry of $G$ is a polynomial of degree $\le n_*+\nu$ in
$\zeta^{-1}$ divided by $\tilde a$. Insert this into \eqref{eq:HmG}. The positive powers of
$z$ are removed as in the proof of Theorem~\ref{thm:lift}. Finally multiply numerator and
denominator by $z^{Nn_*}$.
\end{proof}

The replicas explain the ``bumps'' seen near integer multiples of the pumping frequency when
only two poles are fitted to $H_0$. The fit captures the principal pair $p_{i,0}$ and misses
the other $N-1$ rotations. The residues of these rotations are set by the harmonic content of
$B[n]$ and $C[n]$ along the cycle.

\subsection{The inverse correspondence}
\label{sec:inverse}

\begin{theorem}
\label{thm:inverse}
Fix $z$ on the unit circle and its rotations
\[
  z_j=z\,\e^{\im2\pi j/N},\qquad j\in\Z_N,\qquad z_j^N=\zeta .
\]
For $p,s\in\Z_N$,
\begin{equation}
  \frac1N\sum_{m,j\in\Z_N}H_m(z_j)\,\e^{\im\frac{2\pi}{N}(mp+js)}=z^{-r(p,s)}\,[G(\zeta)]_{p,q(p,s)},
  \label{eq:inverse}
\end{equation}
where
\[
  q(p,s)=(p-s)\bmod N,\qquad r(p,s)=p-q(p,s)\in\{s,\,s-N\}.
\]
The $N\times N$ array $\{H_m(z_j)\}_{m,j}$ thus determines $G(\zeta)$ completely, and conversely.
\end{theorem}
\begin{proof}
Put $z_j$ in \eqref{eq:HmG}. With $r=p-q$,
\[
  z_j^{-(p-q)}=z^{-r}\,\e^{-\im2\pi jr/N}.
\]
For fixed $p$, the map $q\mapsto s=(p-q)\bmod N$ is a bijection of $\Z_N$, and
\[
  \e^{-\im2\pi jr/N}=\e^{-\im2\pi js/N}.
\]
Hence
\[
  H_m(z_j)=\frac1N\sum_{p,s}\e^{-\im\frac{2\pi}{N}(mp+js)}\,K_{p,s}(z),
  \qquad
  K_{p,s}(z)=z^{-r(p,s)}\,[G(z^N)]_{p,q(p,s)} .
\]
This is a two-dimensional DFT, whose inverse is \eqref{eq:inverse}.
\end{proof}

In the matrix language of Section~\ref{sec:htfmatrix}, Theorem~\ref{thm:inverse} is the second
identity of \eqref{eq:calH}, namely
\[
  G(\zeta)=Z_p(z)\,F_p^{*}\,\mathcal H(z)\,F_l\,Z_l(z)^{-1},
\]
written entry by entry.
\begin{itemize}
\item The array $\{H_m(z_j)\}_{m,j}$ is the HTF matrix $\mathcal H(z)$ with its blocks
  relabelled by
  \[
    (m,j)=(\text{row}-\text{column},\ \text{column}).
  \]
\item The sum over $m$ is the multiplication by $F_p^{*}$.
\item The sum over $j$ is the multiplication by $F_l$.
\item The factor $z^{-r(p,s)}$ is the diagonal phase correction $Z_p(z)\,(\cdot)\,Z_l(z)^{-1}$.
\end{itemize}
Numerically it is convenient to implement the inversion exactly in this form. Form
$\mathcal H(z)$ from the measured harmonics, multiply by the two DFT matrices and undo the
phases.

\begin{figure}[!htbp]\centering
\resizebox{\textwidth}{!}{%
\begin{tikzpicture}[x=1cm,y=1cm,>=Stealth,font=\small]
  \draw[->] (0,0) -- (8.4,0);
  \node[font=\footnotesize] at (4.2,-0.95) {input frequency $f$ [cycles/period]};
  \foreach \j in {0,...,4} {\draw[gray!60,dashed] (2*\j,0) -- (2*\j,2.6); \node[gray,below,font=\footnotesize] at (2*\j,0) {$\j$};}
  \foreach \j in {0,...,3} {\fill[blue!60!black] (2*\j+0.7,0) circle (2pt); \node[blue!60!black,below=5pt,font=\footnotesize] at (2*\j+0.7,0) {$f_0\!+\!\j$};}
  \foreach \j in {0,...,3} \draw[blue!60!black,thick,->] (2*\j+0.7,0) -- (2*\j+0.7,0.9);
  \node[blue!60!black,font=\footnotesize] at (8.0,0.55) {$\cdots$};
  \draw[red!70!black,thick,->] (0.7,0.9) -- (0.7,1.7); \node[red!70!black,font=\footnotesize,above] at (0.7,1.7) {$H_0(f_0)$};
  \draw[orange!90!black,thick,->] (0.7,0.9) to[out=70,in=180] (2.7,2.0); \node[orange!90!black,font=\footnotesize,right] at (2.75,2.0) {$H_1(f_0)$};
  \draw[orange!90!black,thick,->] (0.7,0.9) to[out=60,in=180] (4.7,2.4); \node[orange!90!black,font=\footnotesize,right] at (4.75,2.4) {$H_2(f_0)$};
  \node[align=left,anchor=west,font=\footnotesize] at (0,3.6) {excite the $N$ rotations $f_0+j$ of a base frequency $f_0\in(0,1)$;\\ read all $N$ harmonics $H_m$ at each: an $N\times N$ array $\{H_m(z_j)\}$};
  \draw[->,very thick,gray] (8.7,1.4) -- (9.7,1.4) node[midway,above,font=\footnotesize]{2-D DFT};
  \begin{scope}[shift={(10.6,-0.3)}]
    \foreach \p in {0,...,3} \foreach \q in {0,...,3} {\pgfmathparse{\q>\p ? 1 : 0}\ifnum\pgfmathresult=1 \fill[gray!15] (0.8*\q,3.2-0.8*\p-0.8) rectangle (0.8*\q+0.8,3.2-0.8*\p); \fi}
    \draw[thick] (0,0) rectangle (3.2,3.2);
    \foreach \k in {1,2,3} {\draw[gray!50] (0.8*\k,0) -- (0.8*\k,3.2); \draw[gray!50] (0,0.8*\k) -- (3.2,0.8*\k);}
    \foreach \p in {0,...,3} \foreach \q in {0,...,3} {\pgfmathparse{\q>\p ? 1 : 0}\ifnum\pgfmathresult=0 \fill[blue!60!black] (0.8*\q+0.4,3.2-0.8*\p-0.4) circle (2.5pt); \else \fill[blue!30] (0.8*\q+0.4,3.2-0.8*\p-0.4) circle (2.5pt); \fi}
    \node[above,font=\footnotesize] at (1.6,3.3) {$G(\e^{\im2\pi f_0})$, blocks $[G]_{pq}$};
    \node[font=\footnotesize,rotate=90,anchor=south] at (-0.25,1.6) {output section $p$};
    \node[below,font=\footnotesize] at (1.6,-0.05) {input section $q$};
    \node[font=\footnotesize,gray!70!black,align=left,anchor=west] at (3.35,0.6) {shaded: $q>p$,\\ no same-cycle\\ feed-through};
  \end{scope}
\end{tikzpicture}}
\caption{Theorem~\ref{thm:inverse}. One lifted frequency $\zeta=\e^{\im2\pi f_0}$ corresponds to
the $N$ within-cycle input frequencies $f_0+j$; all $N$ harmonics measured at all of them form
an $N\times N$ array whose 2-D inverse DFT is the block matrix $G(\zeta)$ of the lifted system.}
\label{fig:thm3}
\end{figure}
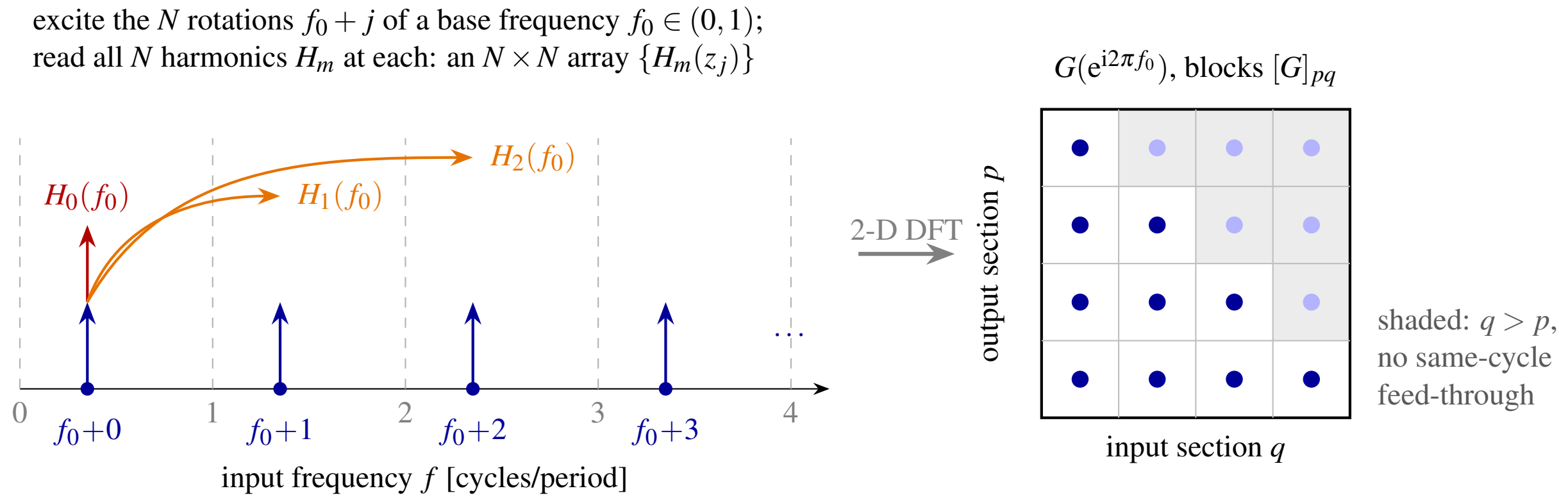

Theorem~\ref{thm:inverse} is the basis of the parametric identification scheme of
Section~\ref{sec:hl}. The lifted frequency variable $\zeta=z^N$ folds the $N$ within-cycle
frequencies
\[
  f_0+j,\qquad j\in\Z_N,
\]
onto one lifted frequency. The $N^2$ harmonic values measured there are exactly the $N^2$
blocks of $G(\zeta)$ (Fig.~\ref{fig:thm3}). For a real system, property (i) of
Section~\ref{sec:htf} supplies the negative-frequency rotations from the positive ones. Input
frequencies in $(0,\pi)$, i.e.\ $f\in(0,N/2)$, therefore suffice.

\section{Identification}
\label{sec:ident}

\subsection{Excitation design: non-aliasing conditions}
\label{sec:nonaliasing}

\paragraph{A single cosine first.}
Let the input be one real cosine,
\[
  u[n]=a\cos(\bar\omega_k n+\phi),\qquad
  U(\omega)=\tfrac a2\e^{\im\phi}\,\delta(\omega-\bar\omega_k)+\tfrac a2\e^{-\im\phi}\,\delta(\omega+\bar\omega_k)
  \quad\text{on }(-\pi,\pi].
\]
By \eqref{eq:htfw} the steady-state output spectrum is
\[
  Y(\omega)=\sum_{m\in\Z_N}H_m(\omega-m\omega_p)\Bigl[\tfrac a2\e^{\im\phi}\,\delta(\omega-m\omega_p-\bar\omega_k)
          +\tfrac a2\e^{-\im\phi}\,\delta(\omega-m\omega_p+\bar\omega_k)\Bigr].
\]
Read it at the input frequency. The positive line contributes $H_0(\bar\omega_k)\tfrac a2\e^{\im\phi}$.
The negative line contributes as well whenever some harmonic shifts $-\bar\omega_k$ onto
$+\bar\omega_k$, i.e.\ whenever
\[
  2\bar\omega_k=m^*\omega_p\quad\text{for some integer }m^*,
\]
in which case
\[
  Y(\bar\omega_k)=H_0(\bar\omega_k)\tfrac a2\e^{\im\phi}+H_{m^*}(-\bar\omega_k)\tfrac a2\e^{-\im\phi}.
\]
Two unknowns and one measurement: neither $H_0(\bar\omega_k)$ nor $H_{m^*}(-\bar\omega_k)$ can
be recovered from this experiment. The same happens at every shifted frequency
$\bar\omega_k+l\omega_p$, where the negative line contributes $H_{l-m^*}$. If instead
\[
  2\bar\omega_k\notin\omega_p\Z,
\]
the two lines never meet and
\[
  H_l(\bar\omega_k)=\frac{Y(\bar\omega_k+l\omega_p)}{\tfrac a2\e^{\im\phi}}\qquad\text{for every }l\in\Z_N .
\]
Hence a single cosine identifies all harmonics at its frequency provided the frequency is not an
integer multiple of \emph{half} the pumping frequency. At the excluded frequencies two cosines
of the same frequency and different phases resolve the ambiguity \cite{hwangfrequency1997};
alternatively, when the harmonics are smooth and the frequency grid is fine, the missing values
are interpolated. This is the first of the two non-aliasing conditions below; the second arises
when several cosines are applied at once.

\paragraph{Sums of cosines.}

Let the excitation be a sum of cosines applied through the hold \eqref{eq:zoh},
\begin{equation}
  u[n]=\sum_{k=1}^Ka_k\cos(\bar\omega_kn+\phi_k),\qquad\bar\omega_k\in(0,\pi),
  \label{eq:multisine}
\end{equation}
in steady state. Consider one input line at $\pm\bar\omega_k$. By equation \eqref{eq:singlecos}
and superposition it produces output lines at the frequencies
\[
  \pm\bar\omega_k+m\omega_p,\qquad m\in\Z_N .
\]
The nonparametric estimator is
\begin{equation}
  \hat H_l(\bar\omega_k)=\frac{Y(\bar\omega_k+l\omega_p)}{\frac{a_k}2\e^{\im\phi_k}} .
  \label{eq:nonparam}
\end{equation}
Without noise it is exact iff no other line lands on the same frequency.

\begin{proposition}[Non-aliasing]
\label{prop:alias}
The output line at $\bar\omega_k+l\omega_p$ is produced by the input line $+\bar\omega_k$ alone,
for all $k,l$, iff
\begin{equation}
  2\bar\omega_k\notin\omega_p\Z\ \ \forall k,\qquad\qquad \bar\omega_j\pm\bar\omega_k\notin\omega_p\Z\ \ \forall j\neq k.
  \label{eq:alias}
\end{equation}
\end{proposition}
\begin{proof}
Two lines coincide iff
\[
  \pm\bar\omega_j+m\omega_p=\bar\omega_k+l\omega_p
  \quad\Longleftrightarrow\quad
  \pm\bar\omega_j-\bar\omega_k\in\omega_p\Z .
\]
Excluding this for all pairs is \eqref{eq:alias}.
\end{proof}

\begin{example}[Running example, continued: admissible frequencies]
\label{ex:rundesign}
With $N=4$ and $P=8$ cycles the DFT grid has $L=32$ points and $\omega_p$ corresponds to $P=8$ bins.
The pumping bins are $8,16$; the half-pumping bins $4,12$ are excluded by the first condition in
\eqref{eq:alias}. The remaining bins $1,\dots,15$ (frequencies $f=\text{bin}/8<2$) are grouped so
that no sum or difference within a group is a multiple of $8$; one admissible design with three
lines per experiment is
\[
  \{7,10,13\},\quad\{3,6,15\},\quad\{1,5,14\},\quad\{2,9,11\} .
\]
In the first group, $7+10=17$, $13-7=6$, $13-10=3$, $7+13=20$, $10+13=23$, $10-7=3$: none is a
multiple of $8$, so the twelve output lines $\text{bin}+8m$ of the three inputs are all distinct and
none lands on a pumping bin. (With the group $\{1,7,9\}$ instead, $1+7=8$ would put the harmonic
$m=1$ of the first line on top of the $m=0$ line of the second.)
Simulating the system with the three-cosine input of the first group, discarding $60$ transient
periods ($(\tfrac34)^{60}\approx3\times10^{-8}$) and taking the DFT of $P=8$ periods, the
estimator of Section~\ref{sec:nonparam} returns the twelve harmonic values with a maximum error of
$3\times10^{-8}$, the transient residue: with no noise and admissible frequencies it is exact, as
Proposition~\ref{prop:alias} says. (With $3$ transient periods the error would be $0.3$: the
transient of a multiplier $\tfrac34$ is not negligible after three cycles.)
\end{example}

In words, the two conditions say the following.
\begin{itemize}
\item No input frequency may be an integer multiple of \emph{half} the pumping frequency.
\item No sum or difference of two input frequencies may be an integer multiple of the pumping
  frequency.
\end{itemize}
On the DFT grid the conditions take an integer form. Let the record contain $P$ cycles, so
that
\[
  L=NP\ \text{samples},\qquad \text{bin }b\ \leftrightarrow\ \text{frequency }\tfrac{2\pi b}{L},
  \qquad \omega_p\ \leftrightarrow\ P\ \text{bins}.
\]
With the excited bins $b_k$ the conditions read
\[
  2b_k\notin P\Z\quad\forall k,\qquad\qquad b_j\pm b_k\notin P\Z\quad\forall j\neq k,
\]
and the $l$th harmonic of bin $b_k$ sits in bin
\[
  b_k+lP .
\]
Algorithm~\ref{alg:design} partitions a dense bin set into admissible groups, one experiment per
group.

\begin{algorithm}[t]
\caption{Multi-experiment design}
\label{alg:design}
\begin{algorithmic}[1]
\Require $N$, $P$, band $(0,f_{\max}]$ cycles/period, group size $K$
\State $\mathcal B\gets\{b:1\le b<f_{\max}P,\ 2b\notin P\Z\}$, randomly permuted
\While{$\mathcal B\ne\emptyset$}
  \State start a group $\mathcal G$ with the first element of $\mathcal B$
  \For{each remaining $b\in\mathcal B$} \If{$|\mathcal G|<K$ and $b\pm b'\notin P\Z$ for all $b'\in\mathcal G$} move $b$ to $\mathcal G$ \EndIf \EndFor
  \State output $\mathcal G$ (one experiment, random phases)
\EndWhile
\end{algorithmic}
\end{algorithm}

\subsection{Nonparametric estimator and noise model}
\label{sec:nonparam}

Assume additive white measurement noise of variance $\sigma^2$ per output. Two facts follow.
\begin{itemize}
\item The DFT of the noise at any bin has variance
  \[
    \operatorname{var}\{\text{noise DFT}\}=\sigma^2L .
  \]
\item The input DFT at an excited bin has magnitude
  \[
    |U(\bar\omega_k)|=\frac{a_k}{2}\,L .
  \]
\end{itemize}
Hence the estimator \eqref{eq:nonparam} is unbiased, with variance
\[
  \operatorname{var}\{\hat H_l(\bar\omega_k)\}=\frac{4\sigma^2}{a_k^2L},
\]
independent of $l$. The excited bins and their harmonics occupy a small fraction of the grid.
The remaining bins estimate the noise floor (plus nonlinear distortion). This gives confidence
bands for $|\hat H_l|$ and weights for the parametric step \cite{pintelon2012}.

\subsection{Joint estimation of the periodic orbit}
\label{sec:orbit}

The HTF describes deviations from the orbit. The orbit sampled at the sections is the
$N$-periodic sequence
\[
  y_\gamma[n]=h_n(\epsilon_n,0).
\]
It must be known in order to form $y[n]$ from the raw measurement,
\[
  y^{\mathrm{raw}}[n]=y_\gamma[n]+y[n]+\text{noise}.
\]
Its spectrum is a line spectrum at the pumping harmonics $m\omega_p$, that is, at the bins $mP$.

\begin{proposition}[Orbit from forced data]
\label{prop:orbit}
Assume the first condition in \eqref{eq:alias}. Then no line of the linear response falls on a
pumping harmonic. The orbit is therefore recovered from the pumping-harmonic bins of the forced
record, exactly to first order in the excitation and without noise. Equivalently, it is
recovered by cycle averaging,
\begin{equation}
  \hat y_\gamma[n]=\frac1P\sum_{\kappa=0}^{P-1}y^{\mathrm{raw}}[\kappa N+n].
  \label{eq:orbit}
\end{equation}
The noise variance of \eqref{eq:orbit} is
\[
  \operatorname{var}\{\hat y_\gamma[n]\}=\frac{\sigma^2}{P}.
\]
Assume both conditions in \eqref{eq:alias}. Then the quadratic response also avoids the pumping
harmonics, except for its rectified part. The bias is $O(a^2)$, and it is the only contamination
up to third order.
\end{proposition}
\begin{proof}
A line of the linear response falls on a pumping harmonic iff
\[
  \pm\bar\omega_k+l\omega_p\in\omega_p\Z
  \quad\Longleftrightarrow\quad
  \bar\omega_k\in\omega_p\Z,
\]
which the first condition excludes. Cycle averaging projects onto the pumping-harmonic bins.
Quadratic distortion of a periodic system produces lines at
\[
  \pm\bar\omega_j\pm\bar\omega_k+l\omega_p .
\]
By \eqref{eq:alias} these avoid $\omega_p\Z$, except when $j=k$ with opposite signs. That
exception is the rectified $O(a^2)$ term.
\end{proof}

One set of forced experiments thus yields the orbit and the dynamics around it, in disjoint
sets of bins. No unforced trials are needed. The orbit estimate is the one the dynamics were
linearised about. Comparing \eqref{eq:orbit} at two amplitudes quantifies even-order
nonlinearity.

\subsection{Why not fit harmonics}
\label{sec:power}

\begin{figure}[!htbp]\centering
  \includegraphics[width=\textwidth]{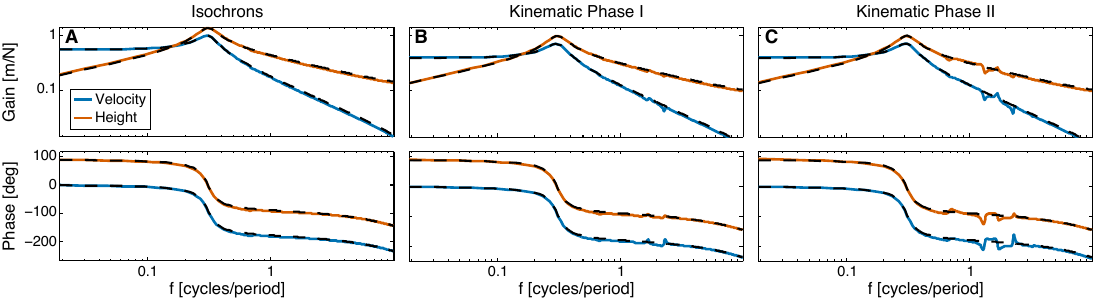}
  \caption{The fundamental harmonic $H_0$ as estimated in the conference version
  \cite{ankaralicdc2014} for the body height (vermilion) and velocity (blue), recoloured from the original, with isochron sections (A) and
  two kinematic-phase families (B, C), together with the two-pole rational fits of that paper (black
  dashed). The fit is good around the principal resonance near $f\approx0.3$ cycles per period but
  cannot follow the bumps near $f=1$ and $f=2$: they are the replicas of the resonance predicted by
  Corollary~\ref{cor:poles}, which a two-pole model has no room for, and the multiplier estimated from
  the fitted pole as $\hat\lambda=\hat p^{N}$ inherits an $N$-fold amplified error. This is the
  starting point for the harmonic-lifting scheme.}
  \label{fig:cdcbode}
\end{figure}

Figure~\ref{fig:cdcbode} shows the fits of the conference version.

A tempting shortcut is to fit a low-order rational function to $H_0$ and to estimate the
multiplier from its poles through
\[
  \lambda=p^N .
\]
This is inadequate for two reasons.
\begin{enumerate}
\item By Corollary~\ref{cor:poles}(iii) a two-pole model is valid only near the principal
  resonance.
\item To first order,
  \[
    \frac{\delta\lambda}{\lambda}=N\,\frac{\delta p}{p}.
  \]
  A relative pole error is amplified $N$-fold in the multiplier.
\end{enumerate}
A fit with the exact structure \eqref{eq:structured} avoids the power. It needs, however,
\[
  (n_*+\nu+1)N
\]
numerator coefficients per response, and it is correspondingly noise sensitive. The scheme
below fits nothing to individual harmonics.

\subsection{Parametric identification by harmonic lifting}
\label{sec:hl}

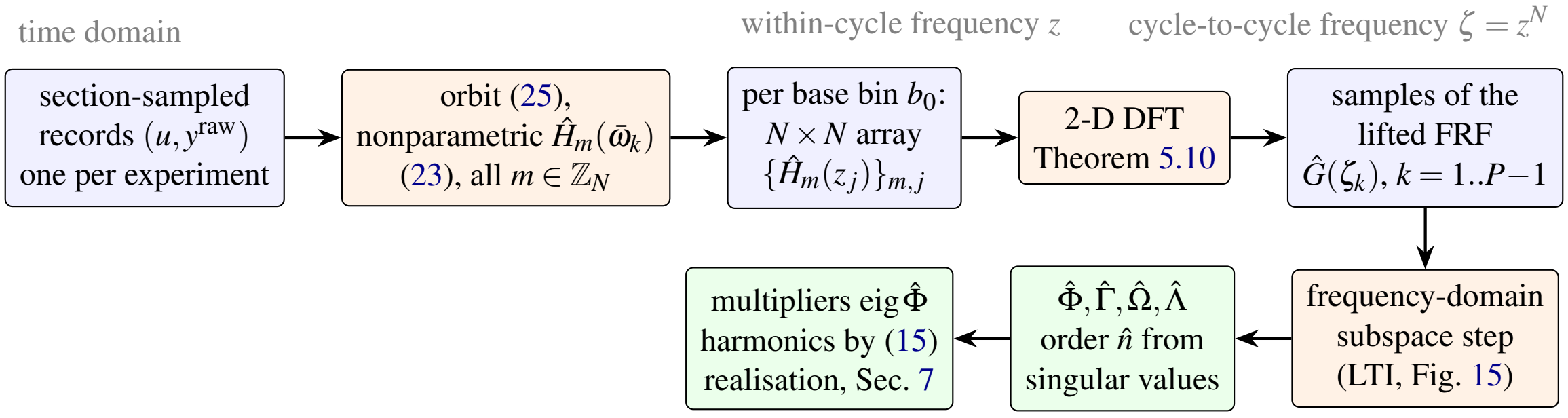
\begin{figure}[!htbp]\centering
\begin{tikzpicture}[x=1cm,y=1cm,>=Stealth,font=\footnotesize,
  box/.style={draw,rounded corners=2pt,align=center,minimum height=0.9cm,inner sep=4pt,fill=white},
  dat/.style={box,fill=blue!6},
  op/.style={box,fill=orange!10},
  res/.style={box,fill=green!8}]
  \node[dat] (rec) at (0,0) {section-sampled\\ records $(u,y^{\rm raw})$\\ one per experiment};
  \node[op,right=0.55cm of rec] (np) {orbit \eqref{eq:orbit},\\ nonparametric $\hat H_m(\bar\omega_k)$\\ \eqref{eq:nonparam}, all $m\in\Z_N$};
  \node[dat,right=0.55cm of np] (arr) {per base bin $b_0$:\\ $N\times N$ array\\ $\{\hat H_m(z_j)\}_{m,j}$};
  \node[op,right=0.55cm of arr] (dft) {2-D DFT\\ Theorem~\ref{thm:inverse}};
  \node[dat,right=0.55cm of dft] (G) {samples of the\\ lifted FRF\\ $\hat G(\zeta_k)$, $k=1..P\!-\!1$};
  \node[op,below=0.6cm of G] (ss) {frequency-domain\\ subspace step\\ (LTI, Fig.~\ref{fig:fdsub})};
  \node[res,left=0.55cm of ss] (mod) {$\hat\Phi,\hat\Gamma,\hat\Omega,\hat\Lambda$\\ order $\hat n$ from\\ singular values};
  \node[res,left=0.55cm of mod] (out) {multipliers $\operatorname{eig}\hat\Phi$\\ harmonics by \eqref{eq:HmG}\\ realisation, Sec.~\ref{sec:realization}};
  \draw[->,thick] (rec) -- (np); \draw[->,thick] (np) -- (arr); \draw[->,thick] (arr) -- (dft); \draw[->,thick] (dft) -- (G);
  \draw[->,thick] (G) -- (ss); \draw[->,thick] (ss) -- (mod); \draw[->,thick] (mod) -- (out);
  \node[gray,align=left,anchor=south west] at ([yshift=0.12cm]rec.north west) {time domain};
  \node[gray,align=left,anchor=south west] at ([yshift=0.12cm]arr.north west) {within-cycle frequency $z$};
  \node[gray,align=left,anchor=south east] at ([yshift=0.12cm]G.north east) {cycle-to-cycle frequency $\zeta=z^N$};
\end{tikzpicture}
\caption{Harmonic lifting. The nonparametric step works harmonic by harmonic in the within-cycle
frequency $z$; the 2-D DFT of Theorem~\ref{thm:inverse} moves to the cycle-to-cycle frequency
$\zeta=z^N$, where the system is LTI; a standard LTI subspace method does the rest.}
\label{fig:hlpipe}
\end{figure}

\begin{figure}[p]\centering
  \includegraphics[width=\textwidth]{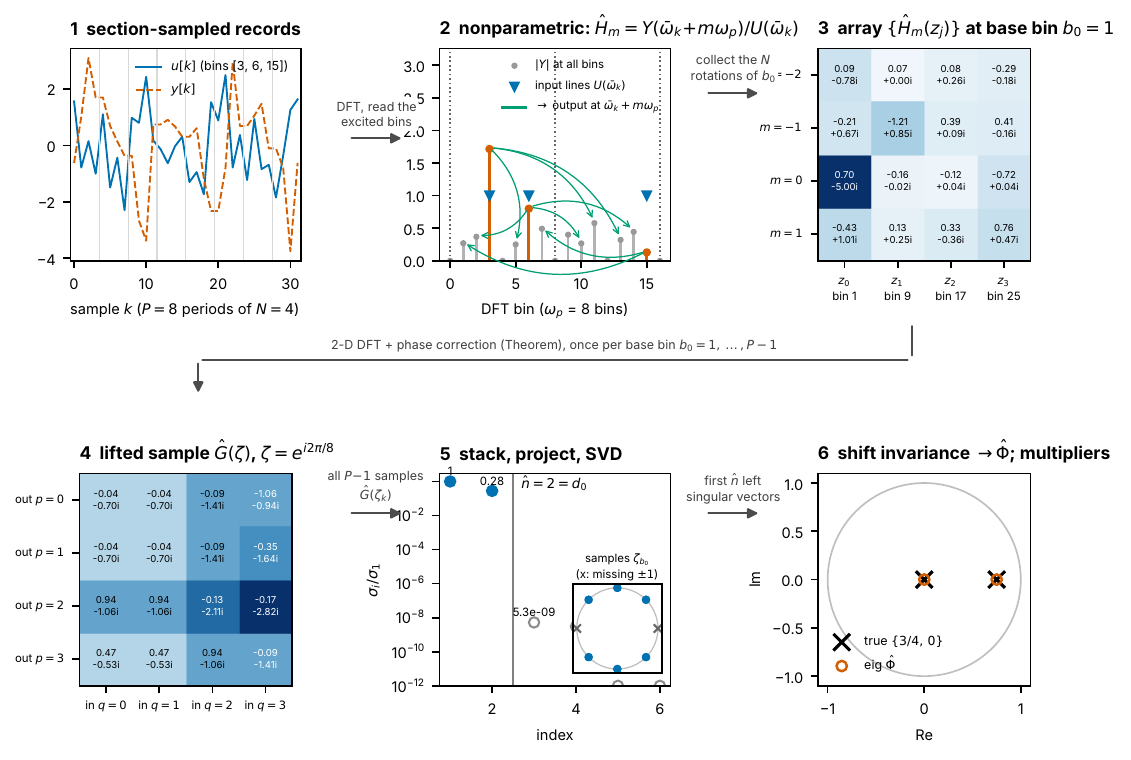}
  \caption{The blocks of Fig.~\ref{fig:hlpipe} filled with the running example ($N=4$, $P=8$,
  four experiments of three lines each). (1) One experiment: the section-sampled input (bins
  $3,6,15$) and output over $P=8$ periods (grey lines: period boundaries). (2) Its output spectrum:
  the input lines (triangles) and the output at the excited bins (orange) and at their shifts by
  multiples of the pumping frequency (arrows), from which $\hat H_m(\bar\omega_k)=Y(\bar\omega_k+m\omega_p)/U(\bar\omega_k)$
  is read; dotted lines mark the pumping harmonics. (3) The $N\times N$ array of harmonics at
  the base bin $b_0=1$, its rotations $z_j$ being the bins $1,9,17,25$, assembled from different
  experiments (the first column is the output of (2) at bin $1$ from experiment 3, the second
  from bin $9$ in experiment 4, and so on). (4) The 2-D inverse DFT of (3) is the lifted sample
  $\hat G(\zeta)$ at $\zeta=\e^{\im2\pi/8}$, rows = output section, columns = input section;
  repeating (3)--(4) for $b_0=1,\dots,7$ gives the samples on the unit circle shown in the inset of
  (5). (5) The frequency-domain subspace step: singular values of the projected matrix, two
  dominant ones ($d_0=2$) and then the residual of the transient. (6) The eigenvalues of
  $\hat\Phi$ from shift invariance: the multiplier $3/4$ and the superstable $0$.}
  \label{fig:hlblocks}
\end{figure}

\paragraph{The idea in one sentence.} The lifted system is LTI. Theorem~\ref{thm:inverse} turns
the measured harmonics into samples of its frequency response $G(\zeta)$ on the unit circle. An
LTI frequency-domain identification method then returns $(\Phi,\Gamma,\Omega,\Lambda)$, and the
multipliers are the eigenvalues of $\hat\Phi$---no power $p^N$, no fit to any single harmonic.
Figure~\ref{fig:hlpipe} shows the chain, Fig.~\ref{fig:hlblocks} shows what each block holds
for the running example and how it turns into the next, and Algorithm~\ref{alg:hl} lists the
steps.

\begin{algorithm}[t]
\caption{Harmonic lifting identification}
\label{alg:hl}
\begin{algorithmic}[1]
\Require section-sampled I/O records from Algorithm~\ref{alg:design} with $f_{\max}=N/2$
\State orbit $\hat y_\gamma$ by \eqref{eq:orbit}; $y[n]=y^{\mathrm{raw}}[n]-\hat y_\gamma[n]$
\State nonparametric $\hat H_m(\bar\omega_k)$ for all $m\in\Z_N$ and all excited bins by \eqref{eq:nonparam}; noise floor from free bins
\For{each base bin $b_0$ whose $N$ rotations $b_0+jP$ (and conjugates) are excited}
  \State $\hat G(\e^{\im2\pi b_0/P})$ from the array $\{\hat H_m(z_j)\}$ by \eqref{eq:inverse}
\EndFor
\State frequency-domain subspace step on $\{\hat G(\zeta_k)\}$: order $\hat n$ from the singular values; $\hat\Phi,\hat\Omega$ by shift invariance
\State $\hat\Gamma,\hat\Lambda$ by linear least squares on $\hat G(\zeta_k)=\hat\Omega(\zeta_kI-\hat\Phi)^{-1}\hat\Gamma+\hat\Lambda$
\State multipliers $\operatorname{eig}\hat\Phi$; reconstruct all harmonics by \eqref{eq:HmG} and compare with $\hat H_m$
\end{algorithmic}
\end{algorithm}

\subsubsection*{The frequency-domain subspace method for an LTI system}

The engine of the scheme is an LTI method, so it is explained first for a plain LTI system and
only then applied to the lifted one. Let
\[
  G(\zeta)=\Omega(\zeta I-\Phi)^{-1}\Gamma+\Lambda
\]
be the transfer matrix of a discrete-time LTI system of order $n$ with $n_u$ inputs and $n_y$
outputs, and let samples
\[
  G_k=G(\zeta_k),\qquad \zeta_k=\e^{\im\theta_k},\qquad k=1,\dots,M,
\]
be given at $M$ frequencies on the unit circle. The goal is a state-space realisation
$(\hat\Phi,\hat\Gamma,\hat\Omega,\hat\Lambda)$ without choosing a parametrisation and without
iterating, from the samples alone. The method is that of \cite{mckelvey1996}.

\paragraph{The key identity.} Multiplying a sample by its frequency shifts the state matrix
inside the resolvent. Since
\[
  \zeta(\zeta I-\Phi)^{-1}=I+\Phi(\zeta I-\Phi)^{-1},
\]
one has
\[
  \zeta\,G(\zeta)=\Omega\Phi(\zeta I-\Phi)^{-1}\Gamma+\underbrace{\Omega\Gamma+\zeta\Lambda}_{\text{Markov terms}},
\]
and by induction, for $i\ge0$,
\begin{equation}
  \zeta^{i}G(\zeta)=\Omega\Phi^{i}(\zeta I-\Phi)^{-1}\Gamma
  +\sum_{l=0}^{i-1}\zeta^{\,i-1-l}\,\Omega\Phi^{l}\Gamma+\zeta^{i}\Lambda .
  \label{eq:shiftid}
\end{equation}
Read this as: $\zeta^iG(\zeta)$ is the output of the system with the state advanced $i$ steps,
plus the first $i$ Markov parameters $\Lambda,\Omega\Gamma,\dots,\Omega\Phi^{i-1}\Gamma$ weighted
by powers of $\zeta$. The first term has the factor $\Omega\Phi^{i}$ on the left: it lies in
the column space of the extended observability matrix. The second term is a polynomial in
$\zeta$ with coefficients that do not depend on $k$.

\paragraph{Stacking.} Choose $q>n$ and stack \eqref{eq:shiftid} for $i=0,\dots,q-1$ and
$k=1,\dots,M$:
\[
\scalebox{0.92}{$\displaystyle
  \underbrace{\begin{bmatrix}G_1&\cdots&G_M\\ \zeta_1G_1&\cdots&\zeta_MG_M\\ \vdots&&\vdots\\ \zeta_1^{q-1}G_1&\cdots&\zeta_M^{q-1}G_M\end{bmatrix}}_{\mathcal G\ (qn_y\times Mn_u)}
  =\underbrace{\begin{bmatrix}\Omega\\ \Omega\Phi\\ \vdots\\ \Omega\Phi^{q-1}\end{bmatrix}}_{\mathcal O_q\ (qn_y\times n)}
  \underbrace{\begin{bmatrix}X_1&\cdots&X_M\end{bmatrix}}_{\mathcal X}
  +\underbrace{\begin{bmatrix}\Lambda&&&\\ \Omega\Gamma&\Lambda&&\\ \vdots&\ddots&\ddots&\\ \Omega\Phi^{q-2}\Gamma&\cdots&\Omega\Gamma&\Lambda\end{bmatrix}}_{\mathcal T}
  \underbrace{\begin{bmatrix}I&\cdots&I\\ \zeta_1I&\cdots&\zeta_MI\\ \vdots&&\vdots\\ \zeta_1^{q-1}I&\cdots&\zeta_M^{q-1}I\end{bmatrix}}_{\mathcal W\ (qn_u\times Mn_u)},
$}
\]
with $X_k=(\zeta_kI-\Phi)^{-1}\Gamma$. This is the frequency-domain counterpart of the
time-domain data equation $Y=\mathcal O_qX+\mathcal TU$ of subspace identification: the
``state'' at frequency $\zeta_k$ is $X_k$, the ``input'' is the Vandermonde-type block $\mathcal W$,
and $\mathcal T$ is the same block lower triangular Toeplitz matrix of Markov parameters as in the
time domain.

\paragraph{The three steps.}
\begin{enumerate}[nosep]
\item \emph{Remove the Markov term.} $\mathcal W$ is known (it contains only the frequencies),
  so project $\mathcal G$ onto the orthogonal complement of the row space of $\mathcal W$:
  $\mathcal G\,\Pi^\perp_{\mathcal W}=\mathcal O_q\,\mathcal X\,\Pi^\perp_{\mathcal W}$. The term
  $\mathcal T\mathcal W$ is annihilated whatever $\mathcal T$ is, which is why the Markov
  parameters need not be known. For a real system the samples at $\bar\zeta_k$ are the
  conjugates of those at $\zeta_k$; stacking real and imaginary parts side by side,
  $[\operatorname{Re}\mathcal G\ \ \operatorname{Im}\mathcal G]$ and likewise for $\mathcal W$,
  keeps everything real and uses both halves of the circle.
\item \emph{Observability subspace.} The projected matrix has rank $n$ and its column space is
  that of $\mathcal O_q$ (this needs $M n_u\ge q n_u+n$ and the frequencies distinct
  \cite{mckelvey1996}). Its SVD $=U\Sigma V^{\!\top}$ has $n$ nonzero singular values followed by
  zeros (noise-free) or by a floor (with noise); the first $n$ left singular vectors give
  $\hat{\mathcal O}_q=U_{:,1:n}$ in some coordinates. The gap in the singular values is the order
  test.
\item \emph{Read off the matrices.} $\hat\Omega$ is the first block row of $\hat{\mathcal O}_q$.
  Because $\mathcal O_q$ is shift invariant, $\mathcal O_q^{\uparrow}\Phi=\mathcal O_q^{\downarrow}$
  (drop the last, respectively the first, block row), $\hat\Phi$ is the least-squares solution of
  $\hat{\mathcal O}_q^{\uparrow}\hat\Phi=\hat{\mathcal O}_q^{\downarrow}$. With $\hat\Phi,\hat\Omega$
  fixed, $G_k=\hat\Omega(\zeta_kI-\hat\Phi)^{-1}\Gamma+\Lambda$ is \emph{linear} in $(\Gamma,\Lambda)$,
  so $\hat\Gamma,\hat\Lambda$ follow from one linear least-squares problem over all $k$ (column by
  column of the input).
\end{enumerate}
Two practical remarks. The frequencies need not be equispaced and need not cover the whole
circle, but the band must excite all modes, and $q$ should exceed $n$ by a few (more rows
average more noise, at the price of a larger matrix). Samples of different reliability are
weighted by multiplying the $k$-th block column of $\mathcal G$ and $\mathcal W$ by a weight
$w_k$, e.g.\ the inverse noise standard deviation at that frequency.

\begin{figure}[!htbp]\centering
  \includegraphics[width=\textwidth]{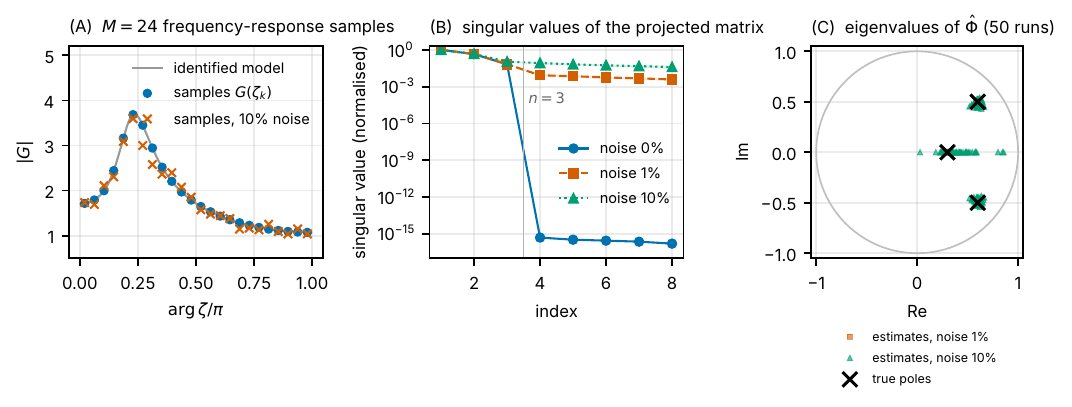}
  \caption{The frequency-domain subspace method on a toy LTI system of order $3$ (poles
  $0.6\pm0.5\im$ and $0.3$; one input, one output), $M=24$ samples, $q=8$. (A) The samples and
  the identified model. (B) Singular values of the projected matrix: without noise three nonzero
  values and a drop to machine precision, with $1\%$ and $10\%$ relative noise on the samples the
  drop becomes a floor; the gap after the third value remains visible (shaded: 10--90 percentiles
  over $50$ runs). (C) Eigenvalues of $\hat\Phi$ at order $3$ over the $50$ runs: median maximum
  pole error $1.1\times10^{-2}$ at $1\%$ noise and $9\times10^{-2}$ at $10\%$. The complex pair is
  resolved better than the real pole, whose residue is small.}
  \label{fig:fdsub}
\end{figure}

Figure~\ref{fig:fdsub} runs the method on a toy system of order $3$. The three ingredients are
visible: the projected matrix has exactly three nonzero singular values without noise, the gap
survives moderate noise, and the eigenvalues of $\hat\Phi$ scatter around the true poles by an
amount proportional to the noise.

\subsubsection*{Applying it to the lifted system}

The lifted system of Section~\ref{sec:lift} is an LTI system with $n_u=Nl$ inputs, $n_y=Np$
outputs and order $d_0$; its transfer matrix is $G(\zeta)$ of \eqref{eq:G}. Everything above applies
verbatim once samples $G(\zeta_k)$ are available, and Theorem~\ref{thm:inverse} supplies them:
one sample per base bin. Three things are specific to this use.

\begin{figure}[!htbp]\centering
  \includegraphics[width=\textwidth]{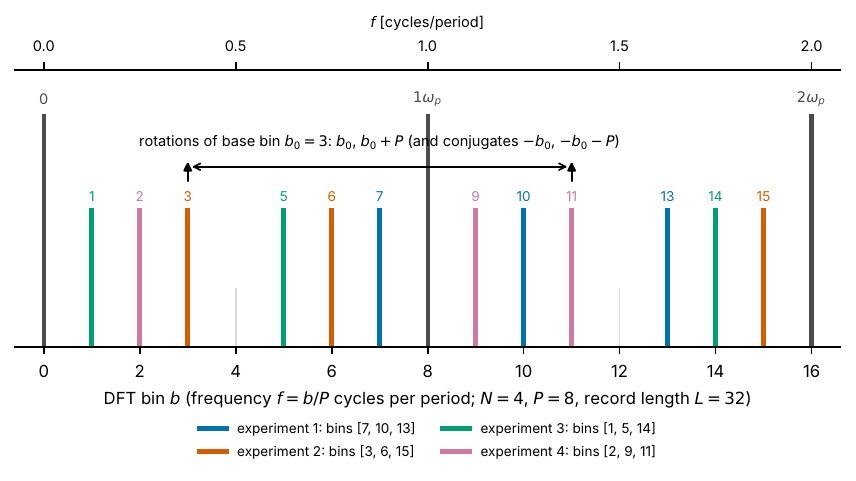}
  \caption{DFT-bin map for the running example ($N=4$ sections, $P=8$ periods, $L=32$ samples).
  Grey: the pumping harmonics (multiples of $P$), which carry the periodic orbit. Coloured: the
  excited bins, one colour per experiment, chosen by Algorithm~\ref{alg:design} so that no two bins
  of one experiment have a sum or difference that is a multiple of $P$. The two positive rotations of
  base bin $b_0=3$ are bins $3$ and $11$, excited in experiments 2 and 4; with their conjugates
  they form the $N\times N$ array of harmonics that Theorem~\ref{thm:inverse} turns into
  $G(\e^{\im2\pi\cdot3/8})$.}
  \label{fig:binmap}
\end{figure}

\paragraph{Where the samples come from.} The record has $L=NP$ samples, the DFT bins are
$b=0,\dots,L-1$, the pumping frequency is $P$ bins, and the $N$ rotations of a base bin
$b_0\in\{1,\dots,P-1\}$ are the bins $b_0+jP$, $j\in\Z_N$ (Fig.~\ref{fig:binmap}). For a real
system half of them, $j=0,\dots,N/2-1$, lie in the positive band $f\in(0,N/2)$ and the other half
are their conjugates, so an excitation that covers the band up to the Nyquist frequency of the
section sampling is what is needed: every bin $b_0+jP$, $j<N/2$, for every $b_0$. The
non-aliasing conditions forbid the sum or difference of two excited bins to be a multiple of $P$,
so the rotations of one base bin can never be in the same experiment; they are collected from
different experiments (the colours in Fig.~\ref{fig:binmap}). The result is one sample of $G$ at
each of
\[
  \zeta_{b_0}=\e^{\im2\pi b_0/P},\qquad b_0=1,\dots,P-1,
\]
i.e.\ $G$ sampled at $P-1$ equispaced points of its unit circle. Two points are missing: $\zeta=1$,
whose rotations are the pumping harmonics (they carry the orbit, Section~\ref{sec:orbit}), and
$b_0=P/2$, excluded by the first non-aliasing condition. Neither matters for the subspace step,
which needs no particular grid. If $P$ is small the number of samples is small too; the count
that matters for the rank condition is $M n_u=(P-1)Nl$ against $qNl+d_0$, which is easily met.

\paragraph{The array and its inversion.} At a base bin, the $N$ harmonics $\hat H_m$ measured at
the $N$ rotations form the array $\{\hat H_m(z_j)\}_{m,j}$ of Fig.~\ref{fig:thm3}; its 2-D inverse
DFT with the phase correction $z^{-r(p,s)}$ is $\hat G(\zeta)$ block by block \eqref{eq:inverse}, or,
all at once, $\hat G(\zeta)=Z_p(z)F_p^{*}\hat{\mathcal H}(z)F_lZ_l(z)^{-1}$ in the matrix form
\eqref{eq:calH}. The inversion is unitary up to the diagonal phases, so noise of equal variance
on the harmonics becomes noise of equal variance on the lifted samples: nothing is amplified, and
weights derived from the noise floor at the harmonics carry over to the subspace step directly.

\begin{example}[Running example, continued: one lifted sample]
\label{ex:runhl}
For Example~\ref{ex:run} with $P=8$ periods, take the base bin $b_0=1$, i.e.\ $f_0=1/8$ cycles per
period, $z=\e^{\im2\pi/32}$, $\zeta=z^4=\e^{\im2\pi/8}$. Its rotations are the bins $1,9,17,25$; bins
$17$ and $25$ are the conjugates of bins $15$ and $7$. The exact harmonics at the four rotations
(rows $m=-2,-1,0,1$, columns $j=0,\dots,3$) are
\[
  \{H_m(z_j)\}=\begin{bmatrix}
    0.09-0.78\im & 0.07 & 0.08+0.26\im & -0.29-0.18\im\\
   -0.21+0.67\im & -1.21+0.85\im & 0.39+0.09\im & 0.41-0.16\im\\
    0.70-5.00\im & -0.16-0.02\im & -0.12+0.04\im & -0.72+0.04\im\\
   -0.43+1.01\im & 0.13+0.25\im & 0.33-0.36\im & 0.76+0.47\im
  \end{bmatrix}
\]
(the first column is the set of values at $f=1/8$ found in Example~\ref{ex:runcheck}). The 2-D
inverse DFT \eqref{eq:inverse} returns, to machine precision, the lifted transfer matrix at
$\zeta=\e^{\im\pi/4}$ computed from $(\Phi,\Gamma,\Omega,\Lambda)$,
\[
  G(\e^{\im\pi/4})=\begin{bmatrix}
   -0.04-0.70\im & -0.04-0.70\im & -0.09-1.41\im & -1.06-0.94\im\\
   -0.04-0.70\im & -0.04-0.70\im & -0.09-1.41\im & -0.35-1.64\im\\
    0.94-1.06\im &  0.94-1.06\im & -0.13-2.11\im & -0.17-2.82\im\\
    0.47-0.53\im &  0.47-0.53\im &  0.94-1.06\im & -0.09-1.41\im
  \end{bmatrix},
\]
rows = output section, columns = input section. The first two columns coincide because the inputs
at sections $0$ and $1$ have the same effect in this example ($\Gamma_{:,0}=\Gamma_{:,1}$ and equal
columns of $\Lambda$); the first two rows agree except in the last column, because the inputs at
sections $0$, $1$ and $2$ reach $\Sig_0$ along the eigenvector $v$ of $\Phi$, on which the outputs at
sections $0$ and $1$ coincide, while the input at section $3$ enters along $B[3]$. The zero blocks
of $\Lambda$ above the diagonal are no longer visible because the dynamic part
$\zeta^{-1}\Omega(\cdots)\Gamma$ fills every block. Repeating this at the base bins $b_0=1,\dots,7$
gives seven samples of the $4\times4$ lifted transfer matrix. The subspace step with $q=3$ on these
exact samples has the normalised singular values
\[
  1,\quad 0.32,\quad 10^{-16},\ \dots
\]
so the order is $2=d_0$, and $\hat\Phi$ has the eigenvalues $0.75$ and $0$: the multiplier
$\tfrac34$ and the superstable direction, exactly as in Example~\ref{ex:runlift}. From the
simulated sum-of-cosines experiments of Example~\ref{ex:rundesign} (four experiments, all seven
base bins covered) the same step gives singular values $1,\,0.28,\,3\times10^{-9}$ and eigenvalues
$0.7500$ and $-9\times10^{-10}$, the residual being the transient left after $60$ periods.
\end{example}

\paragraph{Model order and what the singular values show.} The McMillan degree of the lifted
system is $d_0$, which includes the superstable directions. The singular values therefore show
three groups: $n_*$ dominant values, the modes with nonzero multipliers; up to $\nu$ small but
nonzero values, the finite-impulse-response part of the nilpotent block (Corollary~\ref{cor:poles});
and the noise floor. With $\hat n=d_0$ the eigenvalues of $\hat\Phi$ are the multipliers together
with zeros for the superstable directions. With $\hat n=n_*$ the multipliers are obtained with a
small bias, because the FIR part is absorbed into the retained modes. Over-modelling adds
eigenvalues of negligible residue. The FIR group is the first to disappear under noise, which is
why a tolerance read from the measured floor, not a fixed number, should decide the order.

\subsubsection*{How the subspace step is wired to the other blocks}

\begin{figure}[!htbp]\centering
\resizebox{\textwidth}{!}{%
\begin{tikzpicture}[x=1cm,y=1cm,>=Stealth,font=\footnotesize,
  dat/.style={draw,rounded corners=2pt,fill=gray!8,align=center,inner sep=4pt},
  op/.style={draw,rounded corners=2pt,fill=blue!6,align=center,inner sep=4pt},
  res/.style={draw,rounded corners=2pt,fill=orange!10,align=center,inner sep=4pt},
  lab/.style={font=\scriptsize,align=center,fill=white,inner sep=1pt}]
  \node[dat] (arr) at (1.6,0) {nonparametric estimates at base bin $b_0$\\[1pt]
     harmonic array $\{\hat H_m(z_j)\}_{m,j}$ ($N\times N$)\\ $\equiv$ HTF matrix $\hat{\mathcal H}(z_{b_0})$ \eqref{eq:calH}};
  \node[op] (G) at (9.0,0) {lifted samples\\ $\hat G(\zeta_{b_0})$, $\zeta_{b_0}=\e^{\im2\pi b_0/P}$\\ $b_0=1,\dots,P-1$};
  \draw[->] (arr.east) -- node[lab,above]{2-D inverse DFT \eqref{eq:inverse}} node[lab,below]{$Z_pF_p^{*}\hat{\mathcal H}F_lZ_l^{-1}$} (G.west);
  \node[op,fill=blue!12] (sub) at (9.0,-2.4) {frequency-domain subspace step\\[1pt]
     $\mathcal G=\mathcal O_q\mathcal X+\mathcal T\mathcal W$\\
     $\mathcal G\Pi^{\perp}_{\mathcal W}\to\text{SVD}\to\hat{\mathcal O}_q\to\hat\Phi,\hat\Omega\to\hat\Gamma,\hat\Lambda$};
  \draw[->] (G.south) -- node[lab,right]{stack $\zeta_{b_0}^{\,i}\hat G(\zeta_{b_0})$, $i=0,\dots,q-1$} (sub.north);
  \node[lab,font=\scriptsize,text width=5.9cm,align=left,fill=none] (mean) at (1.6,-2.4)
   {$\mathcal X$: lifted state at $\Sig_0$ per unit input, at cycle frequency $\zeta$ ($d_0$ rows, $Nl$ columns).\\[2pt]
    $\mathcal O_q$: read-out at all output sections $0,1,\dots,q{-}1$ cycles later.\\[2pt]
    $\mathcal T$: $\Lambda$ (within-cycle paths) and $\Omega\Phi^{j}\Gamma$ (paths across $j{+}1$ cycle boundaries), i.e.\ the impulse-response blocks $H[n,k]$ grouped by cycle; removed by $\Pi^{\perp}_{\mathcal W}$.};
  \draw[-,gray] (mean.east) -- (sub.west);
  \node[res] (mult) at (3.6,-4.9) {multipliers\\ $\operatorname{eig}\hat\Phi$};
  \node[res] (harm) at (9.0,-4.9) {harmonics at any $z$\\ $\hat H_m(z)$ by \eqref{eq:HmG}};
  \node[res] (real) at (14.0,-4.9) {Markov parameters $\hat\Omega\hat\Phi^{j}\hat\Gamma$\\ $\to$ periodic Hankel, Sec.~\ref{sec:realization}};
  \draw[->] (sub.south) -- ++(0,-0.45) -| (mult.north);
  \draw[->] (sub.south) -- (harm.north);
  \draw[->] (sub.south) -- ++(0,-0.45) -| (real.north);
  \draw[->,dashed] (harm.south) -- ++(0,-0.5) -| node[lab,pos=0.25,below]{consistency check: the model must reproduce the measured harmonics} ($(arr.west)+(-0.5,0)$) -- (arr.west);
\end{tikzpicture}}
\caption{What the subspace step takes from the preceding blocks and what the following blocks take
from it. Left: the same measured data in two notations, the harmonic arrays at the rotations of a
base bin and the HTF matrix $\hat{\mathcal H}(z)$; either is turned into one lifted sample. Middle:
the stacking equation and the meaning of its factors for a lifted system. Right: the three uses of
the result. The dashed arrow is the built-in check: the identified model predicts the harmonics
at the measured bins by \eqref{eq:HmG}, and the prediction must agree with the nonparametric
estimates the chain started from.}
\label{fig:hlconn}
\end{figure}
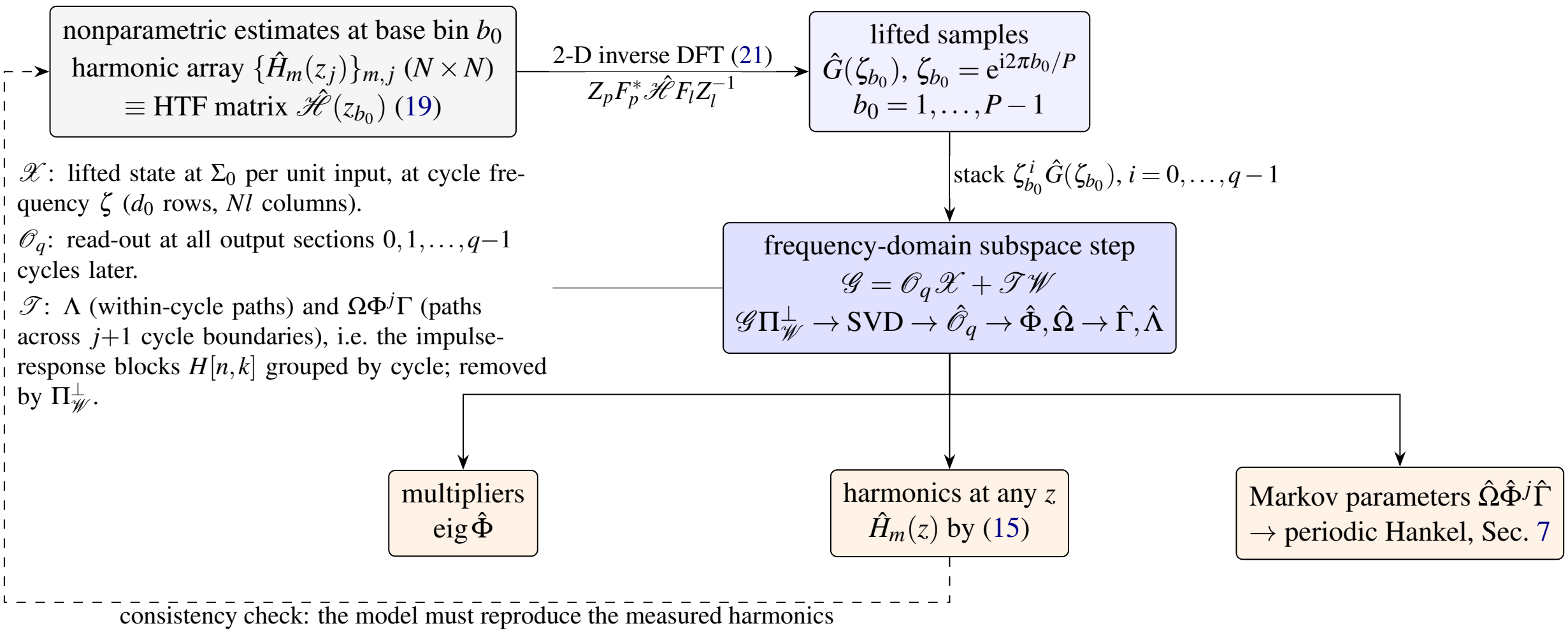

\begin{figure}[!htbp]\centering
  \includegraphics[width=\textwidth]{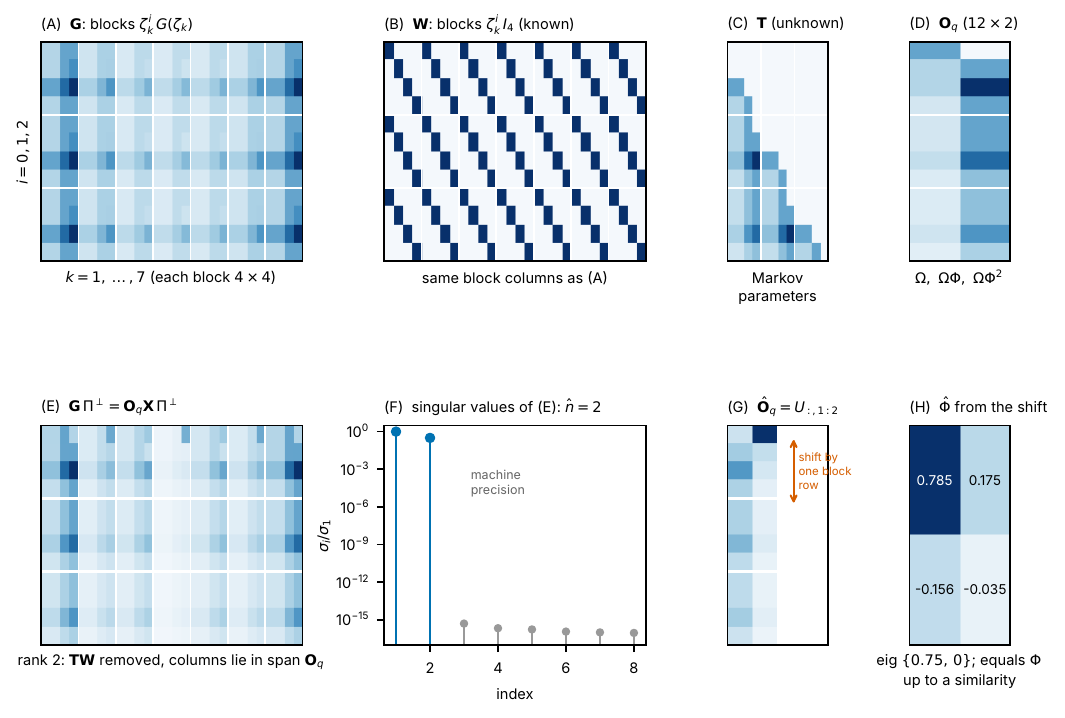}
  \caption{The matrices of the subspace step for the running example ($N=4$, $P=8$, $q=3$; moduli
  of the entries, white lines separate the $4\times4$ blocks, exact samples; the upright bold letters in
  the panels stand for the calligraphic ones of the text). (A)~The data matrix
  $\mathcal G$: block column $k$ holds $\zeta_k^{\,i}G(\zeta_k)$ for $i=0,1,2$, so the three block
  rows have the same moduli and differ by the phases $\zeta_k^{\,i}$. (B)~The known factor $\mathcal W$,
  a block Vandermonde matrix in the $\zeta_k$. (C)~The unknown Toeplitz factor $\mathcal T$ of
  Markov parameters, lower triangular, with $\Lambda$ on the diagonal. (D)~The extended
  observability matrix $\mathcal O_q$; the identity $\mathcal G=\mathcal O_q\mathcal X+\mathcal T\mathcal W$
  holds to $6\times10^{-16}$. (E)~After projection onto the complement of the row space of
  $\mathcal W$ the matrix has rank $2$. (F)~Its singular values: two, then machine precision. (G)~The
  first two left singular vectors, the estimate of $\mathcal O_q$ in some coordinates; the shift
  by one block row is the relation that yields $\hat\Phi$. (H)~$\hat\Phi$, whose eigenvalues
  $0.75$ and $0$ are the multipliers of the running example; its entries differ from $\Phi$ by the
  similarity $S$ with $\hat{\mathcal O}_q=\mathcal O_qS$.}
  \label{fig:hlmat}
\end{figure}

The subspace step is the only block of Fig.~\ref{fig:hlpipe} that is not specific to periodic
systems, and it is worth making explicit what it receives from the preceding blocks, what the
objects inside it mean for a lifted system, and what the following blocks take from it.
Figure~\ref{fig:hlconn} draws the connections; Fig.~\ref{fig:hlmat} shows the matrices of the step
for the running example.

\paragraph{What enters.} For a base bin $b_0$ the preceding blocks deliver the $N\times N$ array
of harmonics at its rotations, and Theorem~\ref{thm:inverse} turns it into the lifted sample
$\hat G(\zeta_{b_0})$. In matrix form the same statement is $\hat G(\zeta)=Z_pF_p^{*}\hat{\mathcal
H}(z)F_lZ_l^{-1}$ with $\zeta=z^N$ \eqref{eq:calH}. Substituting this into the data matrix of the
subspace step shows that the step can be written directly on the HTF matrices:
\[
  \mathcal G=\begin{bmatrix}\zeta_{b_0}^{\,i}\,Z_pF_p^{*}\hat{\mathcal H}(z_{b_0})F_lZ_l^{-1}\end{bmatrix}_{i,\,b_0}
  ,\qquad z_{b_0}=\e^{\im2\pi b_0/L},\quad \zeta_{b_0}=z_{b_0}^{N},
\]
one block column per base bin and one block row per power $i$. Nothing is estimated in between:
$\mathcal G$ is a linear, unitary-up-to-phases rearrangement of the measured harmonics. The sizes for
the running example are $n_u=Nl=4$, $n_y=Np=4$, $M=P-1=7$ and $q=3$, so $\mathcal G$ is
$12\times28$ complex, or $12\times56$ after real and imaginary parts are placed side by side
(Fig.~\ref{fig:hlmat}A). The weights $w_{b_0}$ of the practical remarks above are inherited from the
noise floor at the harmonics of bin $b_0$ and its rotations, because the inversion does not change
the noise level.

\paragraph{What the factors mean.} For an LTI system the decomposition
$\mathcal G=\mathcal O_q\mathcal X+\mathcal T\mathcal W$ is a formal identity; for the lifted system
each factor has a meaning in the terms of Section~\ref{sec:lift}. The column $X_{b_0}=(\zeta_{b_0}I-\Phi)^{-1}\Gamma$
of $\mathcal X$ is the state at the Poincar\'e section $\Sig_0$ produced by a unit input at each
section, at the cycle frequency $\zeta_{b_0}$: it has $d_0$ rows, the dimension at $\Sig_0$, and
$Nl$ columns, one per input section. The block rows $\Omega\Phi^{i}$ of $\mathcal O_q$ read that
state out at all $Np$ output sections $i$ cycles later; the shift invariance that gives $\hat\Phi$
is the statement that advancing by one cycle is multiplication by the monodromy. The Toeplitz
factor $\mathcal T$ holds $\Lambda$ and $\Omega\Gamma,\Omega\Phi\Gamma,\dots$, i.e.\ exactly the
lifted Markov parameters of Fig.~\ref{fig:exlift} and its text: $\Lambda$ collects the within-cycle
impulse-response blocks $H[n,k]$ with $n>k$ in the same cycle, and $\Omega\Phi^{j}\Gamma$ collects
the blocks whose input and output are $j+1$ cycle boundaries apart. The projection
$\Pi^{\perp}_{\mathcal W}$ removes this factor (Fig.~\ref{fig:hlmat}E), so the subspace step
discards the impulse-response part of the data and keeps the part that lives in the state at
$\Sig_0$. This is why the step sees the monodromy and nothing else: $\hat\Phi$ is estimated without
ever forming an impulse response, and the superstable directions, which are invisible in
$\Omega\Phi^{j}\Gamma$ for $j\ge\nu$, are still counted in the rank of
$\mathcal G\Pi^{\perp}_{\mathcal W}$ because they are present in $\mathcal X$.

\paragraph{What leaves.} The step returns $(\hat\Phi,\hat\Gamma,\hat\Omega,\hat\Lambda)$ in
coordinates of its own choosing: $\hat{\mathcal O}_q=\mathcal O_qS$ for some invertible $S$, so
$\hat\Phi=S^{-1}\Phi S$, $\hat\Gamma=S^{-1}\Gamma$, $\hat\Omega=\Omega S$ (for the running example
$S=\bigl[\begin{smallmatrix}-0.15&0.96\\-0.23&-0.30\end{smallmatrix}\bigr]$, Fig.~\ref{fig:hlmat}H).
Everything the later blocks use is invariant under $S$. The multipliers are the eigenvalues of
$\hat\Phi$. The harmonics at any frequency follow from $\hat G(\zeta)=\hat\Omega(\zeta I-\hat\Phi)^{-1}\hat\Gamma+\hat\Lambda$
through \eqref{eq:HmG}, which at the measured bins must reproduce the nonparametric
$\hat H_m(z_j)$ the chain started from (the dashed arrow of Fig.~\ref{fig:hlconn}) and between
them interpolates with the correct rational structure. The lifted Markov parameters
$\hat\Lambda,\hat\Omega\hat\Phi^{j}\hat\Gamma$ are the impulse-response blocks $H[n,k]$, and from
them the periodic Hankel matrices of Section~\ref{sec:realization} are assembled; their ranks are
the minimal dimensions and their factorisations are the per-section matrices. The subspace step
thus supplies, in one shot, the three things the preceding nonparametric blocks cannot: an
order, a monodromy and a model that can be evaluated off the measured grid.

\paragraph{What comes out.} A complete parametric model of the variational system in lifted
form: all $N$ harmonics follow from $(\hat\Phi,\hat\Gamma,\hat\Omega,\hat\Lambda)$ by
\eqref{eq:HmG}, which gives a built-in consistency check against the nonparametric estimates, and
the periodic realisation of Section~\ref{sec:realization} turns the lifted model into per-section
matrices with a data-driven dimension profile. The multipliers come out as eigenvalues of a
matrix estimated from all frequencies and all experiments at once, which is what makes the
scheme robust where the rational fits of Section~\ref{sec:power} are not.

\paragraph{Relation to earlier work.} The idea of turning the HTF of a periodic system into
the frequency response of a time-invariant system and then applying a frequency-domain subspace
method is that of \cite{uyaniksubspace2019}, which treats smooth LTP systems of constant dimension
and works in the Floquet form: there the harmonics are related to the frequency response of the
Floquet-transformed LTI system, and the subspace step recovers the Floquet factors. The present
scheme replaces the Floquet form by the lifted form. The lifted system exists for every LDTP
system, including those whose dimension changes from section to section, where no Floquet
transformation is available (Section~\ref{sec:lift}); the inversion of Theorem~\ref{thm:inverse}
is exact rather than truncated at a harmonic order; and the subspace step is a standard LTI one
on an $Np\times Nl$ transfer matrix. What is kept from \cite{uyaniksubspace2019} is the shape of
the procedure, the non-aliasing requirements on the excitation, and the use of the singular values
of the subspace step for order selection. The CDC paper \cite{ankaralicdc2014} and the hopping
robot study \cite{uyanikhopping2016} instead fitted rational functions to individual harmonics;
Section~\ref{sec:power} explains why that is avoided here.

\section{What Exactly Is Identified: Periodic Realization}
\label{sec:realization}

Harmonic lifting delivers a state-space model of the lifted system,
\[
  (\hat\Phi,\hat\Gamma,\hat\Omega,\hat\Lambda).
\]
This section answers two questions that the reader should ask at this point. Can the
per-section matrices $A[n],B[n],C[n],D[n]$ be recovered from it? And does the method assume
that the state dimensions $d_n$ are known?

\subsection{The short answers}

\begin{enumerate}
\item The data determine the LDTP system only up to a \emph{periodic change of coordinates}
  and only in its \emph{minimal} form. Within those limits the per-section matrices can be
  recovered by a periodic version of the Ho--Kalman realization algorithm.
\item Nothing about the dimensions is assumed. The dimension at the reference section is the
  order read from the singular values; the dimensions at the other sections are read from
  the ranks of per-section Hankel matrices. What is found is the \emph{minimal} dimension,
  which may be smaller than the physical one.
\end{enumerate}

\subsection{Why the per-section matrices are not unique}

Choose at every section an invertible matrix $T[n]$ with
\[
  T[n+N]=T[n],
\]
and change coordinates,
\[
  \tilde x[n]=T[n]x[n].
\]
The system matrices become
\begin{equation}
  \tilde A[n]=T[n+1]A[n]T[n]^{-1},\qquad\tilde B[n]=T[n+1]B[n],\qquad\tilde C[n]=C[n]T[n]^{-1}.
  \label{eq:persim}
\end{equation}
The impulse response
\[
  H[n,k]=C[n]A[n-1]\cdots A[k+1]B[k]
\]
is unchanged, because every $T$ cancels against the inverse next to it. Input--output data
cannot see $T[n]$. The entries of $A[n]$ are therefore not identifiable. What is identifiable is
everything that \eqref{eq:persim} leaves invariant:
\begin{itemize}
\item the impulse response;
\item the harmonics;
\item the monodromy eigenvalues (a similarity at section $n$ only conjugates $\Phi_n$);
\item the direct within-cycle terms;
\item the ranks.
\end{itemize}

\subsection{Minimal dimensions and the periodic Ho--Kalman algorithm}
\label{sec:hokalman}

The step from the lifted model to per-section matrices is a realization problem: given the
impulse response, find state-space matrices that produce it, with as few states as possible. For
LTI systems this is solved by the Ho--Kalman algorithm \cite{ho1966}; the periodic version
\cite{colaneri1995,bittanti2009} does the same section by section. As in Section~\ref{sec:hl}, the
LTI case is set out first, because every formula of the periodic case is the same formula with one
more index.

\subsubsection*{The Ho--Kalman algorithm for an LTI system}

Let an LTI system $x[k+1]=Ax[k]+Bu[k]$, $y[k]=Cx[k]+Du[k]$ of order $n$ have the Markov parameters
$h_0=D$ and $h_j=CA^{j-1}B$, $j\ge1$. Arrange the ones with $j\ge1$ in the block Hankel matrix with
$r$ block rows and $s$ block columns,
\[
  \mathcal H=\begin{bmatrix}h_1&h_2&\cdots&h_s\\ h_2&h_3&\cdots&h_{s+1}\\ \vdots&&&\vdots\\ h_r&h_{r+1}&\cdots&h_{r+s-1}\end{bmatrix}
  =\underbrace{\begin{bmatrix}C\\ CA\\ \vdots\\ CA^{r-1}\end{bmatrix}}_{\mathcal O\ (rp\times n)}
   \underbrace{\begin{bmatrix}B&AB&\cdots&A^{s-1}B\end{bmatrix}}_{\mathcal R\ (n\times sm)} .
\]
The factorization holds because $[\mathcal H]_{ij}=CA^{i-1}A^{j-1}B=h_{i+j-1}$. Three facts follow.
\begin{itemize}[nosep]
\item \emph{Rank.} If $r,s\ge n$ and the system is minimal, $\rank\mathcal H=n$: the rank of the
  Hankel matrix of the impulse response is the order of the smallest realization, whatever
  realization produced the data.
\item \emph{Factorization.} Any rank factorization $\mathcal H=\hat{\mathcal O}\hat{\mathcal R}$ with
  $\hat{\mathcal O}$ of $n$ columns equals $(\mathcal OT^{-1})(T\mathcal R)$ for some invertible $T$,
  because two rank factorizations of the same matrix differ by an invertible factor in the middle.
  The SVD $\mathcal H=U\Sigma V^{\!\top}$ gives the balanced choice $\hat{\mathcal O}=U_{:,1:n}\Sigma_n^{1/2}$,
  $\hat{\mathcal R}=\Sigma_n^{1/2}V_{:,1:n}^{\!\top}$.
\item \emph{Shift.} Dropping the first block row of $\mathcal O$ gives $\mathcal O^{\uparrow}=\mathcal O^{\downarrow}A$
  where $\mathcal O^{\downarrow}$ drops the last block row; so $A$ is recovered from $\mathcal O$ by
  one least-squares solve.
\end{itemize}
Reading off $\hat C$ as the first block row of $\hat{\mathcal O}$, $\hat B$ as the first block
column of $\hat{\mathcal R}$, $\hat A=(\hat{\mathcal O}^{\downarrow})^{\dagger}\hat{\mathcal O}^{\uparrow}$
and $\hat D=h_0$ yields a minimal realization in the coordinates fixed by the factorization. With
noisy Markov parameters the singular values of $\mathcal H$ do not drop to zero but to a floor, the
order is the number above a tolerance, and the truncated SVD is the best rank-$n$ approximation of
the data; this is the ``Hankel singular value'' order test that the subspace step of
Section~\ref{sec:hl} also uses.

\subsubsection*{The periodic version}

\begin{figure}[!htbp]\centering
  \includegraphics[width=\textwidth]{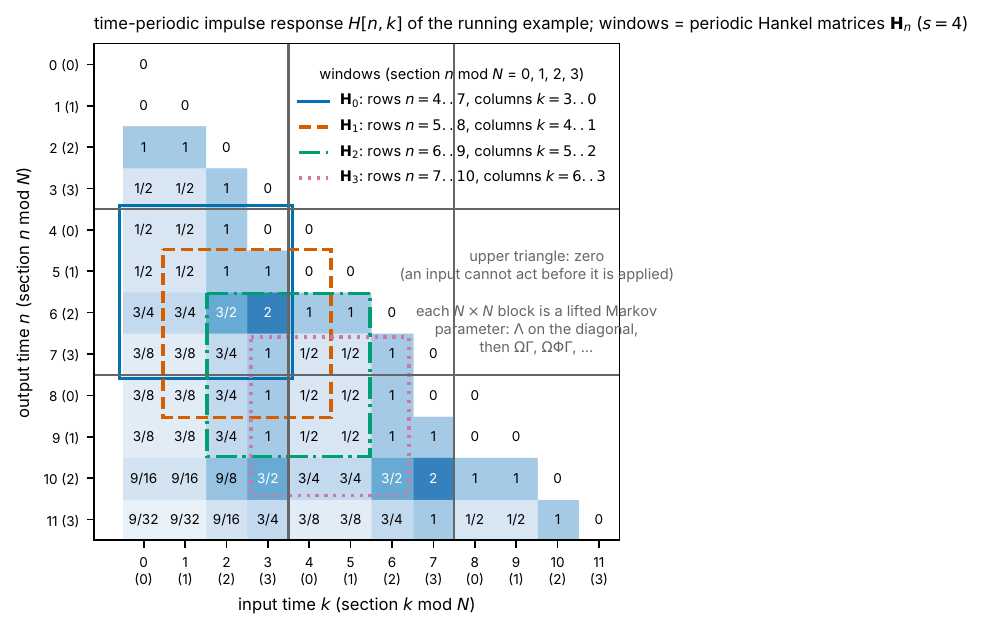}
  \caption{Where the periodic Hankel matrices come from. The table is the time-periodic impulse
  response $H[n,k]$ of the running example over three cycles ($N=4$, one input, one output; rows
  output time, columns input time); the $N\times N$ blocks are the lifted Markov parameters
  $\Lambda$ (diagonal blocks), $\Omega\Gamma$, $\Omega\Phi\Gamma$ (sub-diagonal blocks). The four
  windows are $\mathcal H_0,\dots,\mathcal H_3$ with $r=s=4$, drawn for the sections of the second
  cycle so that all indices are positive: the window of section $n$ has rows $n,\dots,n+3$ and
  columns $n-1,\dots,n-4$, i.e.\ it sits just below the diagonal and slides down it one section at a
  time. Entries are exact fractions.}
  \label{fig:hkwindow}
\end{figure}

\begin{figure}[!htbp]\centering
\begin{tikzpicture}[x=1cm,y=1cm,>=Stealth,font=\small]
  \foreach \n/\d/\col in {0/3/blue!8,1/3/blue!8,2/3/blue!8,3/2/orange!12,4/2/orange!12} {
    \begin{scope}[shift={(2.6*\n,0)}]
      \node[font=\footnotesize] at (0.8,2.0) {section $\n$};
      \draw[fill=\col] (0,0.4) rectangle (1.6,1.7);
      \node[font=\footnotesize] at (0.8,1.05) {$\mathcal H_{\n}$};
      \draw[->] (0.8,0.35) -- (0.8,-0.05) node[midway,right,font=\scriptsize]{SVD};
      \draw (0,-1.3) -- (1.6,-1.3);
      \foreach \i in {1,...,4} {
        \pgfmathsetmacro{\h}{\i<=\d ? 1.1-0.25*\i : 0.04}
        \draw[fill=gray!60] (0.4*\i-0.33,-1.3) rectangle (0.4*\i-0.07,-1.3+\h);
      }
      \draw[red!70!black,dashed] (-0.1,-1.15) -- (1.7,-1.15);
      \node[font=\footnotesize] at (0.8,-1.6) {$d_{\n}^{\min}=\d$};
    \end{scope}
  }
  \node[font=\scriptsize,red!70!black,anchor=west] at (12.2,-1.15) {tolerance};
  \foreach \n/\r/\c/\lab in {0/3/3/{3\times3},1/3/3/{3\times3},2/2/3/{2\times3},3/2/2/{2\times2}} {
    \pgfmathsetmacro{\x}{2.6*\n+2.1}
    \pgfmathsetmacro{\w}{0.3*\c}
    \pgfmathsetmacro{\hh}{0.3*\r}
    \draw[fill=blue!10,draw=blue!60!black] (\x-\w/2,-2.9-\hh/2) rectangle (\x+\w/2,-2.9+\hh/2);
    \node[font=\scriptsize] at (\x,-2.9) {$\hat A[\n]$};
    \node[font=\scriptsize,blue!60!black] at (\x,-3.65) {$\lab$};
    \draw[->,gray] (2.6*\n+0.8,-1.85) -- (\x-\w/2-0.05,-2.9);
    \draw[->,gray] (\x+\w/2+0.05,-2.9) -- (2.6*\n+3.4,-1.85);
  }
  \draw[fill=blue!10,draw=blue!60!black] (12.1-0.3,-2.9-0.45) rectangle (12.1+0.3,-2.9+0.45);
  \node[font=\scriptsize] at (12.1,-2.9) {$\hat A[4]$};
  \node[font=\scriptsize,blue!60!black] at (12.1,-3.65) {$3\times2$};
  \draw[->,gray] (11.2,-1.85) -- (11.75,-2.9);
  \node[font=\scriptsize,gray,right] at (12.45,-2.9) {$\to$ section $0$};
  \node[font=\footnotesize,align=center] at (6.5,-4.3)
    {$\hat A[n]=(\hat{\mathcal O}_{n+1}^{\downarrow})^{\dagger}\hat{\mathcal O}_n^{\uparrow}$ has $d_{n+1}^{\min}$ rows and $d_n^{\min}$ columns:\\ rectangular exactly where two consecutive ranks differ.};
\end{tikzpicture}
\caption{How the data decide the sizes of the identified matrices (toy example of
Section~\ref{sec:toy}). Top: the periodic Hankel matrices $\mathcal H_n$ are built from the identified
Markov parameters and decomposed; the number of singular values above the tolerance is $d_n^{\min}$.
Bottom: $\hat A[n]$ maps the $d_n^{\min}$ states at section $n$ to the $d_{n+1}^{\min}$ states at
section $n+1$, so its shape is read off two neighbouring ranks; no dimension is assumed.}
\label{fig:shapes}
\end{figure}
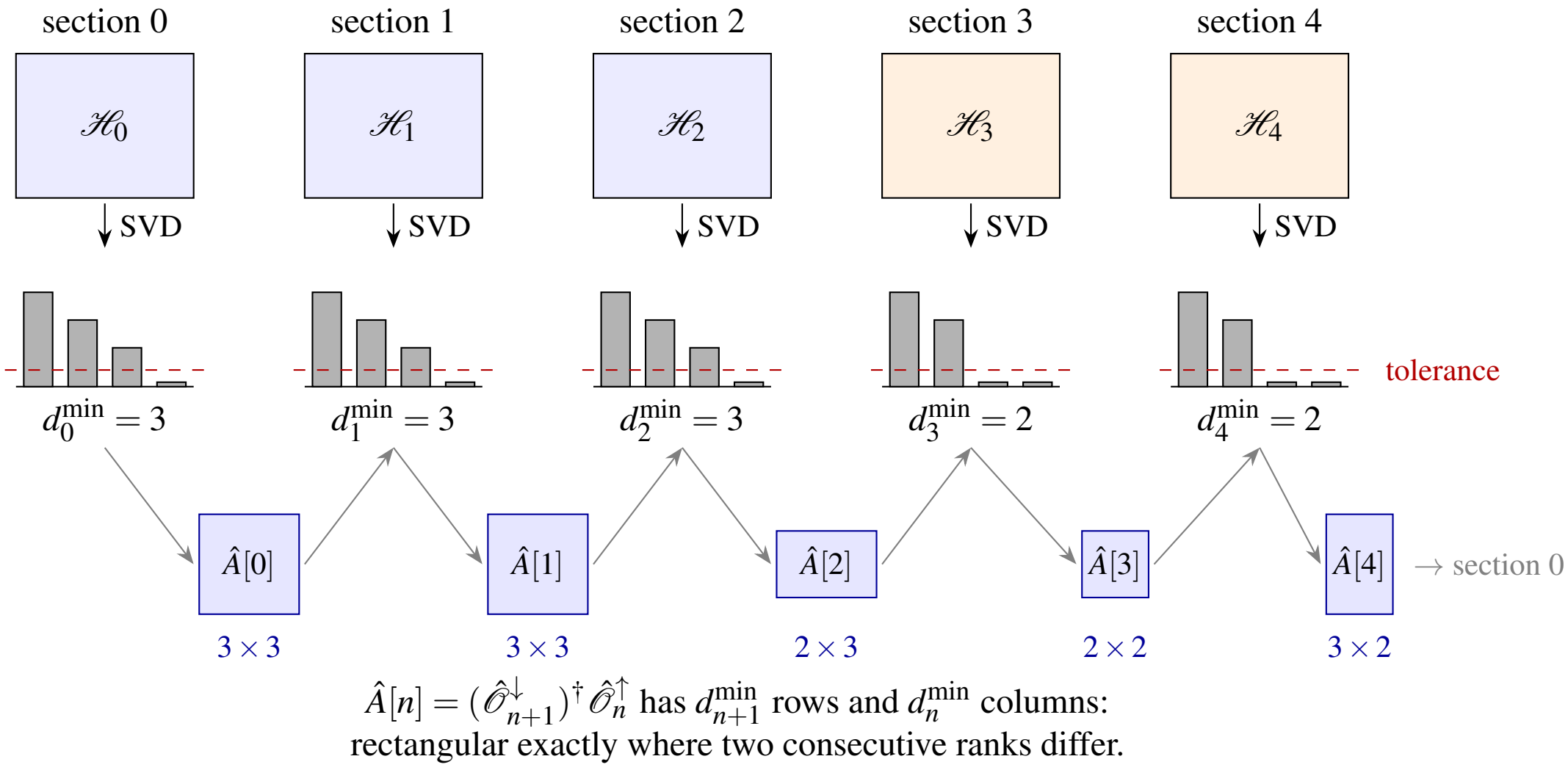

For an LDTP system the impulse response has two indices, $H[n,k]=C[n]A[n-1]\cdots A[k+1]B[k]$ for
$n>k$ (and $H[n,n]=D[n]$), and the matrices change from section to section, so the observability
and reachability matrices are attached to a section. For section $n$,
\begin{align*}
  \mathcal O_n&=\begin{bmatrix}C[n]\\ C[n+1]A[n]\\ C[n+2]A[n+1]A[n]\\ \vdots\\ C[n+r-1]A[n+r-2]\cdots A[n]\end{bmatrix},\\
  \mathcal R_n&=\begin{bmatrix}B[n-1] & A[n-1]B[n-2] & A[n-1]A[n-2]B[n-3] & \cdots & A[n-1]\cdots A[n-s+1]B[n-s]\end{bmatrix}:
\end{align*}
$\mathcal O_n$ reads the state at section $n$ out over the next $r$ sections, $\mathcal R_n$ builds it
from the inputs of the previous $s$ sections. Their product is the periodic Hankel matrix
\begin{equation}
  \mathcal H_n=\mathcal O_n\mathcal R_n,\qquad [\mathcal H_n]_{ij}=H[n+i,\,n-1-j],\quad i=0,\dots,r-1,\ j=0,\dots,s-1,
  \label{eq:phankel}
\end{equation}
the response $i$ sections after $n$ to an impulse $j+1$ sections before $n$. Figure~\ref{fig:hkwindow}
shows these windows on the impulse-response table of the running example: $\mathcal H_n$ is the
$r\times s$ block window whose upper-right corner sits just below the diagonal at $(n,n-1)$, and the
four windows of one cycle slide down the diagonal by one section at a time. The three facts carry
over with one index more.
\begin{itemize}[nosep]
\item \emph{Rank.} $\rank\mathcal H_n=d_n^{\min}$, the smallest number of states any realization
  needs at section $n$, for $r,s$ large enough ($r,s\ge\max_n d_n$ suffices, and $r,s\ge N$ guarantees that
  every section is passed at least once) \cite{colaneri1995,bittanti2009}. The minimal dimension
  may vary with $n$ and is at most the physical $d_n$.
\item \emph{Factorization.} $\mathcal H_n=\hat{\mathcal O}_n\hat{\mathcal R}_n$ from the SVD of each
  section separately, $\hat{\mathcal O}_n=\mathcal O_nT[n]^{-1}$, $\hat{\mathcal R}_n=T[n]\mathcal R_n$.
  The $N$ SVDs choose the $N$ coordinate changes $T[n]$ of \eqref{eq:persim} independently; nothing
  has to be made consistent by hand, because the shift relation below absorbs them.
\item \emph{Shift.} Dropping the first block row of $\mathcal O_n$ leaves
  $\mathcal O_n^{\uparrow}=\mathcal O_{n+1}^{\downarrow}A[n]$: the read-out from section $n+1$ on,
  of the state that $A[n]$ produces. In the identified coordinates
  $\hat{\mathcal O}_n^{\uparrow}=\hat{\mathcal O}_{n+1}^{\downarrow}\,T[n+1]A[n]T[n]^{-1}$, so
  \[
    \hat A[n]=(\hat{\mathcal O}_{n+1}^{\downarrow})^{\dagger}\hat{\mathcal O}_n^{\uparrow}=T[n+1]A[n]T[n]^{-1}
  \]
  is exactly the periodic similarity \eqref{eq:persim} of the true $A[n]$. Its size is
  $d_{n+1}^{\min}\times d_n^{\min}$, read from two neighbouring ranks, and it is rectangular exactly
  where the two differ (Fig.~\ref{fig:shapes}).
\end{itemize}
The rest is read off as in the LTI case: $\hat C[n]$ is the first block row of $\hat{\mathcal O}_n$,
$\hat B[n-1]$ the first block column of $\hat{\mathcal R}_n$, and $\hat D[n]=H[n,n]$. With $r=s$ and
the index wrapping modulo $N$ (section $n+N$ is section $n$), the $N$ Hankel matrices are built,
decomposed and read off in one pass.

\subsubsection*{How it is used here}

In the present scheme the impulse response is never measured; it is computed from the lifted model
that harmonic lifting returns, section by section:
\begin{equation}
  H[\kappa N+p,\,(\kappa-j)N+q]=
  \begin{cases}
    [\hat\Lambda]_{pq}, & j=0,\\[2pt]
    [\hat\Omega\hat\Phi^{\,j-1}\hat\Gamma]_{pq}, & j\ge1,
  \end{cases}
  \qquad p,q\in\Z_N,
  \label{eq:markovsec}
\end{equation}
the $(p,q)$ block of the $j$-th lifted Markov parameter being the response at section $p$ to an
input at section $q$, $j$ cycles earlier. This is the sole input of Algorithm~\ref{alg:hk}. Two
consequences of taking the impulse response from the model rather than from data are worth
stating. First, the entries of \eqref{eq:markovsec} are smooth in the lifted matrices, so the noise
of the subspace step enters the Hankel matrices through a few parameters rather than through
$r\times s$ independent estimates; the Hankel singular values below $d_n^{\min}$ are then at the
level of the subspace residual, not at the level of the raw measurement noise, which is what
makes the per-section rank test usable. Second, the lifted model already fixes
$d_0^{\min}=\hat n$, so $\mathcal H_0$ brings nothing new; what the other $N-1$ Hankel matrices add
is the dimension profile between the reference section and itself, which the lifted model alone
cannot show.

\begin{algorithm}[t]
\caption{Periodic Ho--Kalman realization from the lifted model}
\label{alg:hk}
\begin{algorithmic}[1]
\Require $(\hat\Phi,\hat\Gamma,\hat\Omega,\hat\Lambda)$ from Algorithm~\ref{alg:hl}; window $r=s$ (default $4N$); tolerance $\tau$ (from the subspace singular values)
\State lifted Markov parameters $\hat\Lambda,\ \hat\Omega\hat\Gamma,\ \hat\Omega\hat\Phi\hat\Gamma,\dots$ up to $\lceil 2s/N\rceil$ cycles; $H[n,k]$ by \eqref{eq:markovsec}
\For{$n=0,\dots,N-1$}
  \State $\mathcal H_n$ by \eqref{eq:phankel}, indices modulo $N$
  \State SVD $\mathcal H_n=U\Sigma V^{\!\top}$; $\hat d_n=\#\{\sigma_i>\tau\sigma_1\}$
  \State $\hat{\mathcal O}_n=U_{:,1:\hat d_n}\Sigma_{\hat d_n}^{1/2}$, $\hat{\mathcal R}_n=\Sigma_{\hat d_n}^{1/2}V_{:,1:\hat d_n}^{\!\top}$
\EndFor
\For{$n=0,\dots,N-1$}
  \State $\hat C[n]=$ first block row of $\hat{\mathcal O}_n$; $\hat B[n]=$ first block column of $\hat{\mathcal R}_{n+1}$; $\hat D[n]=H[n,n]$
  \State $\hat A[n]=(\hat{\mathcal O}_{n+1}^{\downarrow})^{\dagger}\hat{\mathcal O}_n^{\uparrow}$ \quad ($\hat d_{n+1}\times\hat d_n$)
\EndFor
\State checks: impulse response of $(\hat A,\hat B,\hat C,\hat D)$ against \eqref{eq:markovsec}; $\operatorname{eig}(\hat A[n-1]\cdots\hat A[n-N])$ against $\operatorname{eig}\hat\Phi$ at every $n$
\end{algorithmic}
\end{algorithm}

\begin{figure}[!htbp]\centering
  \includegraphics[width=\textwidth]{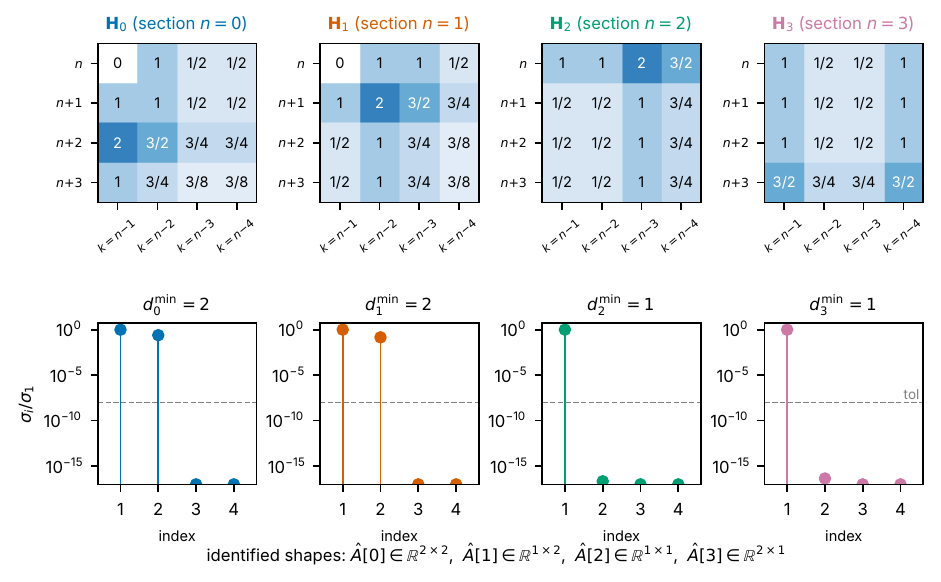}
  \caption{The periodic Ho--Kalman step on the running example with $r=s=4$ (exact lifted model).
  Top: the four Hankel matrices $\mathcal H_n$ of Fig.~\ref{fig:hkwindow}, rows $n,\dots,n+3$ and
  columns $k=n-1,\dots,n-4$. Bottom: their singular values (normalised; dashed line, the tolerance).
  Two values survive at sections $0$ and $1$ and one at sections $2$ and $3$: the dimension profile
  $(2,2,1,1)$ of Example~\ref{ex:run}, read from the data with nothing assumed. The shapes of the
  identified $\hat A[n]$ follow from neighbouring ranks.}
  \label{fig:hkhankel}
\end{figure}

\begin{example}[Running example, continued: the Hankel matrices by hand]
\label{ex:runhk}
With $r=s=4$ the four Hankel matrices of Example~\ref{ex:run} can be read from
Fig.~\ref{fig:hkwindow} and are shown in Fig.~\ref{fig:hkhankel}. Two of them can be checked by
eye. At section $2$,
\[
  \mathcal H_2=\begin{bmatrix}1&1&2&\tfrac32\\ \tfrac12&\tfrac12&1&\tfrac34\\ \tfrac12&\tfrac12&1&\tfrac34\\ \tfrac12&\tfrac12&1&\tfrac34\end{bmatrix}
  =\begin{bmatrix}1\\ \tfrac12\\ \tfrac12\\ \tfrac12\end{bmatrix}\begin{bmatrix}1&1&2&\tfrac32\end{bmatrix},
\]
has rank one: every row is a multiple of the first, because section $2$ has a single state and
every response that passes through it is proportional to that state. At section $0$,
\[
  \mathcal H_0=\begin{bmatrix}0&1&\tfrac12&\tfrac12\\ 1&1&\tfrac12&\tfrac12\\ 2&\tfrac32&\tfrac34&\tfrac34\\ 1&\tfrac34&\tfrac38&\tfrac38\end{bmatrix},
\]
the first two rows are independent while rows $3$ and $4$ are combinations of them, so the rank is two:
the two states at $\Sig_0$. The singular values confirm this ($3.53,\,0.87,\,0,\,0$ at section $0$;
$3.80,\,0,\,0,\,0$ at section $2$). The factorizations give
\[
  \hat A[0]=\begin{bmatrix}1.014&0.145\\ -0.139&0.281\end{bmatrix},\quad
  \hat A[1]=\begin{bmatrix}0.984&0.155\end{bmatrix},\quad
  \hat A[2]=\begin{bmatrix}0.887\end{bmatrix},\quad
  \hat A[3]=\begin{bmatrix}0.947\\ -0.424\end{bmatrix},
\]
the shapes $2\times2$, $1\times2$, $1\times1$, $2\times1$ of the true system, with entries that
differ from the true ones by the periodic similarity $T[n]$ chosen by the four SVDs. The
invariants agree: $\hat A[3]\hat A[2]\hat A[1]\hat A[0]$ has the eigenvalues $\tfrac34$ and $0$,
$\hat A[1]\hat A[0]\hat A[3]\hat A[2]$ (the monodromy at section $2$) the single eigenvalue
$\tfrac34$, and the impulse response of $(\hat A,\hat B,\hat C,\hat D)$ reproduces the table of
Fig.~\ref{fig:hkwindow} to machine precision. A larger window ($r=s=16$, the default of the code)
changes the entries of the $\hat A[n]$ but not the ranks, the shapes or the invariants.
\end{example}

\paragraph{Choice of the window and of the tolerance.} The window must be long enough for every
section to be passed and for the slowest mode to be represented: $r=s\ge N$ is necessary, and
$r=s$ of a few cycles is the practical choice ($4N$ in the code). Longer windows average the
Markov parameters of more cycles into each singular value, which helps with noisy lifted models
and costs nothing, since the Markov parameters come from the model and not from the data. The
tolerance is relative to the leading singular value and is taken from the same gap that fixed the
order in the subspace step; a different tolerance at each section is not needed, because all
Hankel matrices are built from the same four lifted matrices and share one residual level. When
the gap is unclear at some section, the safe choice is the larger rank: an extra state at section
$n$ only adds a column to $\hat A[n]$ and a row to $\hat A[n-1]$ that carry a negligible
response, whereas a missing state biases the whole cycle.

The dimension profile $d_n^{\min}$ may vary with $n$. This is the normal state of affairs for
minimal periodic realizations. In our setting the variation is the physical dimension change of
the hybrid system.

\begin{example}[Running example, continued: what the data return]
\label{ex:runreal}
Run the whole chain of Sections~\ref{sec:ident} and \ref{sec:realization} on Example~\ref{ex:run}
with the four frequency groups above ($P=8$, no noise). Harmonic lifting assembles the twelve
harmonics of each experiment into $G(\zeta_k)$ at the seven lifted frequencies $\zeta_k=\e^{\im2\pi k/8}$,
$k=1,\dots,7$,
and the subspace step returns the singular values
\[
  1,\quad 0.28,\quad 10^{-9},\quad 10^{-9}:
\]
the order at $\Sig_0$ is $\hat n=2$, and $\hat\Phi$ has the eigenvalues $\tfrac34$ and $0$. The
periodic Ho--Kalman step then gives
\[
  \hat d^{\min}=(2,2,1,1),\qquad
  \hat A[0]\in\R^{2\times2},\ \hat A[1]\in\R^{1\times2},\ \hat A[2]\in\R^{1\times1},\ \hat A[3]\in\R^{2\times1},
\]
the true profile and the true shapes, read from the ranks of the four Hankel matrices with nothing
assumed. The identified matrices themselves differ from the true ones: for instance
\[
  \hat A[1]=\begin{bmatrix}0.971&0.108\end{bmatrix}\quad\text{against}\quad A[1]=\begin{bmatrix}1&1\end{bmatrix},
\]
because the data fix the model only up to the periodic similarity $T[n]$ of
Section~\ref{sec:realization}. What is invariant is recovered exactly: the impulse response to
$2\times10^{-9}$, the monodromy eigenvalues $\{\tfrac34,0\}$ at sections $0,1$ and $\{\tfrac34\}$ at
sections $2,3$, and the dimension profile. This is the whole story of the report in four sections
and two states.
\end{example}

\subsection{A toy example: five sections, dimensions $(3,3,3,2,2)$}
\label{sec:toy}

Take $N=5$, one input and one output, with $D\equiv0$. There are three states at sections
$0,1,2$ and two states at sections $3,4$. The matrices are chosen sparse, with entries in
$\{0,\pm1,\pm\tfrac12\}$, so that everything can be followed by hand:
\[
  A[0]=\begin{bmatrix}1&0&0\\1&1&0\\0&0&\tfrac12\end{bmatrix},\quad
  A[1]=\begin{bmatrix}1&0&0\\-1&1&0\\0&1&-1\end{bmatrix},\quad
  A[2]=\begin{bmatrix}1&0&0\\0&1&0\end{bmatrix},
\]
\[
  A[3]=\begin{bmatrix}0&\tfrac12\\-\tfrac12&0\end{bmatrix},\quad
  A[4]=\begin{bmatrix}1&0\\0&1\\1&1\end{bmatrix},
\]
\[
  B[0]=\begin{bmatrix}1\\0\\0\end{bmatrix},\quad
  B[1]=\begin{bmatrix}0\\0\\1\end{bmatrix},\quad
  B[2]=\begin{bmatrix}0\\1\end{bmatrix},\quad
  B[3]=\begin{bmatrix}1\\0\end{bmatrix},\quad
  B[4]=\begin{bmatrix}0\\0\\1\end{bmatrix},
\]
\[
  C[0]=\begin{bmatrix}1&0&0\end{bmatrix},\quad
  C[1]=\begin{bmatrix}0&1&0\end{bmatrix},\quad
  C[2]=\begin{bmatrix}0&0&1\end{bmatrix},\quad
  C[3]=\begin{bmatrix}1&0\end{bmatrix},\quad
  C[4]=\begin{bmatrix}0&1\end{bmatrix}.
\]
In terms of unit vectors $e_i$ of the appropriate dimension,
\[
  B[0]=e_1,\quad B[1]=e_3,\quad B[2]=e_2,\quad B[3]=e_1,\quad B[4]=e_3,
\]
\[
  C[0]=e_1^{\!\top},\quad C[1]=e_2^{\!\top},\quad C[2]=e_3^{\!\top},\quad C[3]=e_1^{\!\top},\quad C[4]=e_2^{\!\top}.
\]
The shapes are
\[
  A[n]\in\R^{d_{n+1}\times d_n},\qquad B[n]\in\R^{d_{n+1}}.
\]
The roles of the maps are as follows.
\begin{itemize}
\item The $2\times3$ map $A[2]$ discards the third state between sections $2$ and $3$.
\item The $3\times2$ map $A[4]$ re-creates one state between sections $4$ and $0$,
  \[
    x_3=x_1+x_2 .
  \]
\item $A[3]$ is a quarter turn with gain $\tfrac12$ in the two-dimensional sections.
\item $A[0]$ and $A[1]$ mix the three states.
\end{itemize}
The partial product around the two-dimensional sections is the identity,
\[
  A[2]A[1]A[0]A[4]=I_2 .
\]
Hence the monodromy at section $3$ is simply
\[
  \Phi_3=A[3],\qquad \spec\Phi_3=\{\pm\tfrac{\im}{2}\}.
\]
The perturbation is rotated by a quarter turn and halved every cycle. This is a resonance at
\[
  f=\tfrac14\ \text{cycles per period},\qquad |\lambda|=\tfrac12 .
\]
At section $0$,
\[
  \Phi_0=A[4]A[3]A[2]A[1]A[0]=\begin{bmatrix}0&\tfrac12&0\\-\tfrac12&0&0\\-\tfrac12&\tfrac12&0\end{bmatrix},\qquad
  \spec\Phi_0=\{\pm\tfrac{\im}{2},\ 0\}.
\]
These are the same two multipliers and one zero eigenvalue. The eigenvector of the zero
eigenvalue is $e_3$, the superstable direction: a perturbation of $x_3$ at section $0$ is gone
after one cycle, since $A[2]$ discards what remains of it. The lifted matrices at section $0$
are also half-integer:
\[
  \Gamma=\begin{bmatrix}-\tfrac12&0&\tfrac12&1&0\\-\tfrac12&0&0&0&0\\-1&0&\tfrac12&1&1\end{bmatrix},\quad
  \Omega=\begin{bmatrix}1&0&0\\1&1&0\\1&1&-\tfrac12\\1&0&0\\-\tfrac12&0&0\end{bmatrix},\quad
  \Lambda=\begin{bmatrix}0&0&0&0&0\\0&0&0&0&0\\0&1&0&0&0\\1&0&0&0&0\\-\tfrac12&0&0&0&0\end{bmatrix}.
\]
The reader can check a few entries.
\begin{itemize}
\item The response at section $3$ to a unit input at section $0$ of the same cycle is
  \[
    [\Lambda]_{30}=C[3]A[2]A[1]A[0]B[0]=1 .
  \]
\item Likewise
  \[
    [\Lambda]_{21}=C[2]A[1]B[1]=1 .
  \]
\item The second column of $\Gamma$ is zero. An input at section $1$ enters $x_3$, which is
  discarded by $A[2]$ before the cycle ends.
\end{itemize}
We now pretend to know nothing about the matrices or the dimensions and run the method on the
exact HTF.
\begin{itemize}
\item \emph{Harmonics to lifted response.} Theorem~\ref{thm:inverse} reproduces $G(\zeta)$ from the
  five harmonics to $3\times10^{-15}$.
\item \emph{Order.} The singular values of the subspace step are
  \[
    1,\quad 0.40,\quad 0.17,\quad 0,\quad 0,\quad\dots
  \]
  Three values are nonzero, so the order is read off the data,
  \[
    \hat n=3=d_0^{\min}.
  \]
  The third value belongs to the superstable direction, whose only effect is a finite impulse
  response of one cycle.
\item \emph{Multipliers.} To machine precision,
  \[
    \spec\hat\Phi=\{\pm\tfrac{\im}{2},\ 0\},
  \]
  the zero eigenvalue found as such. Note that $\hat\Phi$ itself,
  \[
    \hat\Phi=\begin{bmatrix}-0.051&0.772&-0.209\\-0.322&0.053&0.089\\0.017&-0.010&-0.003\end{bmatrix},
  \]
  looks nothing like $\Phi_0$: it is the same operator in other coordinates.
\item \emph{Dimension profile.} The periodic Hankel matrices $\mathcal H_n$ (here $12\times12$,
  built from the Markov parameters of the identified lifted model) have the singular values
  \[
    \begin{array}{c|ccccc}
      n & \sigma_1 & \sigma_2 & \sigma_3 & \sigma_4 & \sigma_5\\\hline
      0 & 2.67 & 1.03 & 0.46 & 10^{-15} & 10^{-15}\\
      1 & 2.57 & 1.71 & 0.46 & 10^{-15} & 10^{-15}\\
      2 & 2.37 & 1.46 & 0.77 & 10^{-15} & 10^{-15}\\
      3 & 2.35 & 1.32 & 10^{-15} & 10^{-15} & 10^{-15}\\
      4 & 2.66 & 1.25 & 10^{-15} & 10^{-15} & 10^{-15}
    \end{array}
  \]
  Hence
  \[
    d_n^{\min}=\rank\mathcal H_n=(3,3,3,2,2).
  \]
  The dimension change is found from data, with a gap of fifteen orders of magnitude.
\item \emph{How the shapes of the $\hat A[n]$ are decided} (Fig.~\ref{fig:shapes}). Nothing about the sizes is assumed;
  they follow from the ranks just found. The rank factorization
  \[
    \mathcal H_n=\hat{\mathcal O}_n\hat{\mathcal R}_n
  \]
  keeps $d_n^{\min}$ singular vectors, so $\hat{\mathcal O}_n$ has $d_n^{\min}$ columns, one per
  state at section $n$. The shift relation
  \[
    \mathcal O_n^{\uparrow}=\mathcal O_{n+1}^{\downarrow}A[n]
  \]
  is then solved for
  \[
    \hat A[n]=(\hat{\mathcal O}_{n+1}^{\downarrow})^{\dagger}\hat{\mathcal O}_n^{\uparrow}.
  \]
  This matrix has as many rows as $\hat{\mathcal O}_{n+1}$ has columns and as many columns as
  $\hat{\mathcal O}_n$ has. The shape rule is therefore
  \[
    \hat A[n]\in\R^{d_{n+1}^{\min}\times d_n^{\min}},\qquad
    \hat B[n]\in\R^{d_{n+1}^{\min}},\qquad
    \hat C[n]\in\R^{1\times d_n^{\min}},
  \]
  where $\hat B[n]$ is the first block column of $\hat{\mathcal R}_{n+1}$ and $\hat C[n]$ is the
  first block row of $\hat{\mathcal O}_n$. In the example,
  \[
    \hat A[2]\ \text{is}\ 2\times3\ \text{because}\ \rank\mathcal H_3=2<3=\rank\mathcal H_2,
  \]
  \[
    \hat A[4]\ \text{is}\ 3\times2\ \text{because}\ \rank\mathcal H_0=3>2=\rank\mathcal H_4 .
  \]
  The rectangular maps appear exactly where two consecutive Hankel matrices have different
  ranks.
\item \emph{Per-section matrices.} The periodic Ho--Kalman step returns
  \[
    \hat A[0]=\begin{bmatrix}-0.852&-0.115&0.026\\0.370&-0.736&0.027\\0.012&0.059&0.995\end{bmatrix},\qquad
    \hat A[1]=\begin{bmatrix}-0.908&-0.365&-0.072\\0.144&-0.724&0.353\\-0.145&0.356&0.531\end{bmatrix},
  \]
  \[
    \hat A[2]=\begin{bmatrix}0.970&0.215&0.015\\-0.174&0.548&-0.646\end{bmatrix},\quad
    \hat A[3]=\begin{bmatrix}-0.625&-0.521\\0.554&-0.547\end{bmatrix},\quad
    \hat A[4]=\begin{bmatrix}1.003&0.045\\-0.012&0.901\\0.025&-0.081\end{bmatrix},
  \]
  \[
    \hat B[0]=\begin{bmatrix}0.830\\0.890\\0.024\end{bmatrix},\quad
    \hat B[1]=\begin{bmatrix}-0.158\\0.670\\0.610\end{bmatrix},\quad
    \hat B[2]=\begin{bmatrix}0.359\\0.702\end{bmatrix},
  \]
  \[
    \hat B[3]=\begin{bmatrix}-1.179\\-0.370\end{bmatrix},\quad
    \hat B[4]=\begin{bmatrix}0.092\\-0.137\\-0.671\end{bmatrix},
  \]
  \[
    \begin{aligned}
      \hat C[0]&=\begin{bmatrix}-0.762&-0.272&-0.049\end{bmatrix}, &
      \hat C[1]&=\begin{bmatrix}0.793&-0.734&-0.222\end{bmatrix},\\
      \hat C[2]&=\begin{bmatrix}-0.375&0.975&0.472\end{bmatrix}, &
      \hat C[3]&=\begin{bmatrix}-0.964&0.493\end{bmatrix},\\
      \hat C[4]&=\begin{bmatrix}-0.201&0.643\end{bmatrix},
    \end{aligned}
  \]
  against the sparse true matrices above. The realization is balanced, which is why the numbers
  are spread evenly rather than sparse. Yet the realization has the right invariants.
  \begin{itemize}
  \item It reproduces the impulse response to $10^{-15}$.
  \item Its monodromy has eigenvalues $\{\pm\tfrac{\im}{2},0\}$ at sections $0,1,2$ and
    $\{\pm\tfrac{\im}{2}\}$ at sections $3,4$.
  \item There exist $T[0],\dots,T[4]$, computed from the two observability matrices, with
    \[
      \hat A[n]T[n]=T[n+1]A[n]\quad\text{to }10^{-15}.
    \]
  \end{itemize}
  The identified matrices are the true ones in different coordinates, as \eqref{eq:persim} says
  they must be. In particular $\hat A[2]$ is still $2\times3$ with a one-dimensional null space,
  the image under $T[2]$ of the discarded direction $e_3$. On the other hand, $\hat A[3]$ has
  eigenvalues
  \[
    -0.59\pm0.54\im,
  \]
  not the $\pm\tfrac{\im}{2}$ of the quarter turn $A[3]$. Under \eqref{eq:persim} the two sides
  of $A[n]$ are transformed by \emph{different} matrices $T[n+1]$ and $T[n]$. So the spectrum of
  an individual $A[n]$ is not an invariant and carries no physical meaning. Only the spectrum of
  the full-cycle product is preserved,
  \[
    \hat\Phi_3=\hat A[2]\hat A[1]\hat A[0]\hat A[4]\hat A[3],\qquad
    \spec\hat\Phi_3=\{\pm\tfrac{\im}{2}\}\ \text{to }10^{-15}.
  \]
  (In the true system $\Phi_3=A[3]$ only because the other four maps happen to compose to the
  identity.)
\end{itemize}
What was identified, then, is the periodic system itself, with its dimension profile, its
multipliers and its complete input--output behaviour. What was not identified is the
coordinate system at each section, which no input--output experiment can determine. To
express the result in physical coordinates one needs extra knowledge, typically a known
output map (for example full-state measurements) or a grey-box structure.

\subsection{When the minimal dimension is smaller than the physical one}

The minimal dimension $d_n^{\min}$ can be strictly less than the number of physical states at a
section. Consider a state coordinate that is annihilated by the next reset, or that was
created by the previous reset with a known value. It has no effect on any future output and no
dependence on any past input. Input--output data cannot see it, and the minimal realization
omits it. In the hopper of Section~\ref{sec:hopper} the exact linearization has
\[
  d_n=4\ \text{in flight},\qquad d_n^{\min}=3
\]
at the last flight section before touchdown and at the first two after liftoff. Finally, the
superstable directions are the least identifiable part of any such model. Their impulse
response lasts at most $\nu$ cycles and carries little energy. With noise their singular values
are the first to disappear, so $d_n^{\min}$ may be undercounted, while the multipliers remain
accurate.

\section{Imperfect Phase}
\label{sec:phase}

In an experiment the sections are placed with an \emph{estimated} phase. The following two
results separate a harmless from a harmful effect.

\begin{proposition}[State-dependent phase is bias-free]
\label{prop:statephase}
Let $\psi$ be any $C^r$ function on a neighbourhood of $\gamma$ with
\[
  L_F\psi>0\quad\text{on }\gamma .
\]
Then the level sets
\[
  \Sig_n=\{\psi=2\pi n/N\}
\]
are Poincar\'e sections. Data sampled on them obey the variational LDTP system of \emph{those}
sections exactly to first order. Its HTFs share their poles with those of any other family and
differ in their zeros.
\end{proposition}
\begin{proof}
The condition $L_F\psi>0$ gives transversality and one crossing per period near $\gamma$. The
level sets are embedded by the regular value theorem. Apply Lemma~\ref{lem:smooth} and
Theorem~\ref{thm:invariance}.
\end{proof}

\begin{proposition}[Timing jitter is cyclostationary output noise]
\label{prop:jitter}
Let the $n$th sample be taken at the perturbed instant
\[
  t_n+\delta_n,
\]
with $\delta_n$ zero-mean, small and independent of the input. Then the measured output is, to
first order,
\[
  y[n]+\dot y_\gamma[n]\,\delta_n,
\]
with $\dot y_\gamma[n]$ the output velocity along the unperturbed orbit at section $n$. The
error term has the following properties.
\begin{enumerate}
\item It is an $N$-periodically modulated white sequence of variance
  \[
    \sigma_\delta^2\,|\dot y_\gamma[n]|^2 .
  \]
\item It is uncorrelated with the input and has a flat spectrum.
\item The relative error of $\hat H_l$ grows as
  \[
    \frac{1}{|H_l|},
  \]
  that is, where the gain is small. The multipliers remain identifiable from the low-frequency
  band or by lifted methods.
\item If the hold is also switched at the jittered instants, an input error of order
  \[
    |u[n]-u[n-1]|\,|\delta_n|
  \]
  appears. It is small for band-limited excitation.
\end{enumerate}
\end{proposition}
\begin{proof}
Taylor expansion along the execution gives
\[
  \dot y(t_n)=\dot y_\gamma[n]+O(\|x\|+\|u\|).
\]
The spectral statements follow from independence of $\delta_n$.
\end{proof}

Unlike measurement noise, the jitter floor is not reduced by increasing the excitation
amplitude, since $\dot y_\gamma$ is a property of the orbit. This distinguishes the two.

\section{Case Study: a Clock-Driven Hybrid Hopper}
\label{sec:hopper}

\subsection{Model}

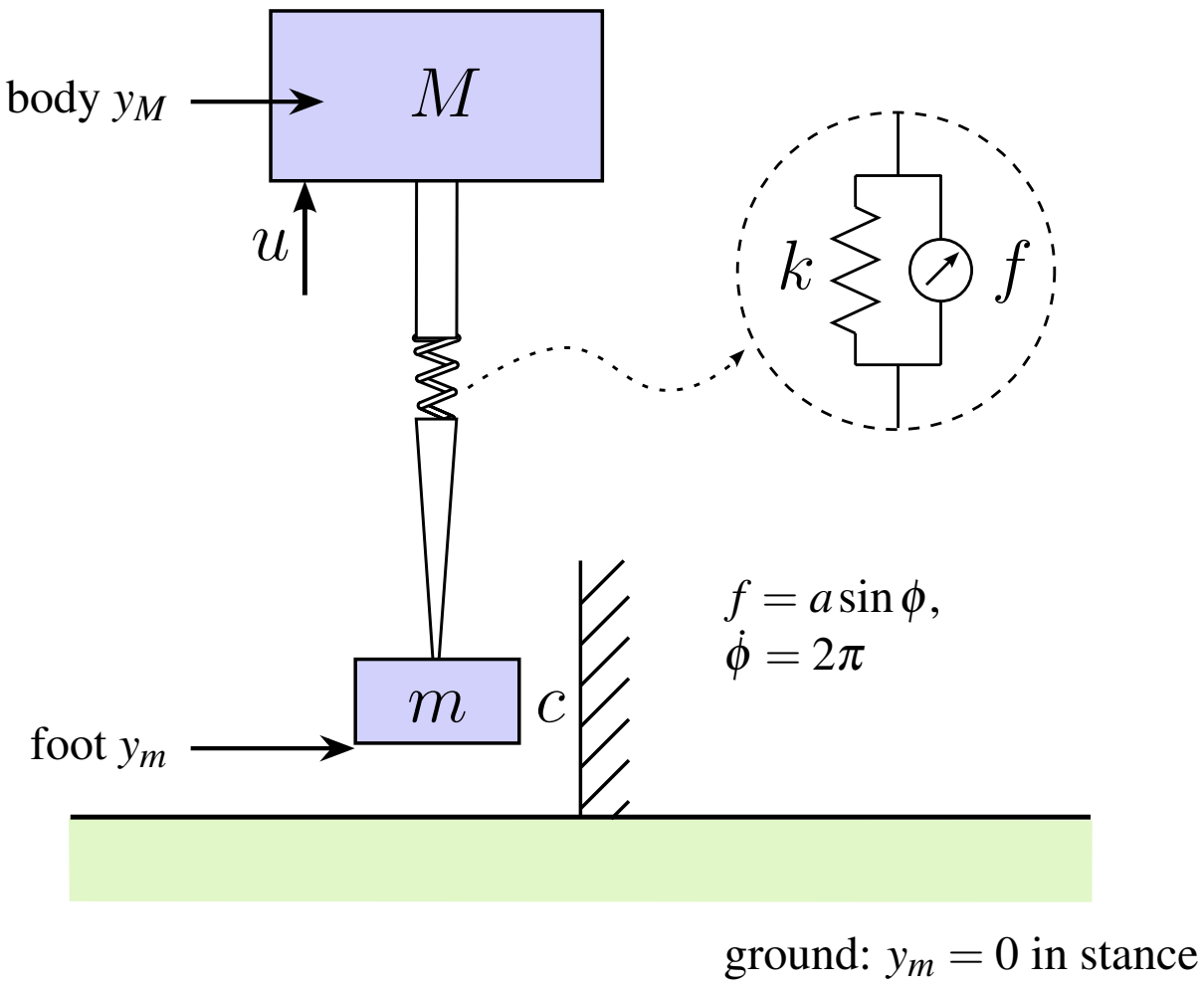
\begin{figure}[!htbp]\centering
\begin{tikzpicture}[font=\small,>=Stealth]
  \node[anchor=south west,inner sep=0] (img) at (0,0) {\includegraphics[width=0.42\textwidth]{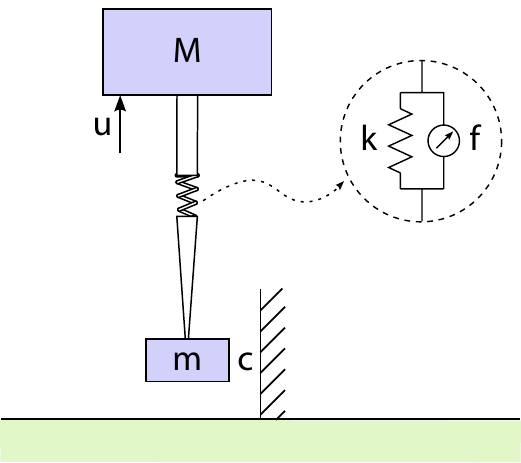}};
  \begin{scope}[x={(img.south east)},y={(img.north west)}]
    \draw[<-,thick] (0.25,0.88) -- (0.12,0.88) node[left,font=\footnotesize]{body $y_M$};
    \draw[<-,thick] (0.28,0.17) -- (0.12,0.17) node[left,font=\footnotesize]{foot $y_m$};
    \node[font=\footnotesize,anchor=west,align=left] at (0.62,0.30) {$f=a\sin\phi$,\\ $\dot\phi=2\pi$};
    \node[font=\footnotesize,anchor=west] at (0.62,-0.06) {ground: $y_m=0$ in stance};
  \end{scope}
\end{tikzpicture}
\caption{The clock-driven vertical hopper (schematic from the conference version
\cite{ankaralicdc2014}, after \cite{burdendimension2011}). Body $M$ and foot $m$ are connected by a
spring $k$ in parallel with the clock force $f=a\sin\phi$; the exogenous input $u$ acts on the body;
$c$ is a damper acting on the foot in flight. In stance the foot is pinned to the ground and the state
loses the two foot coordinates.}
\label{fig:hopper}
\end{figure}

\begin{figure}[!htbp]\centering
  \includegraphics[width=0.85\textwidth]{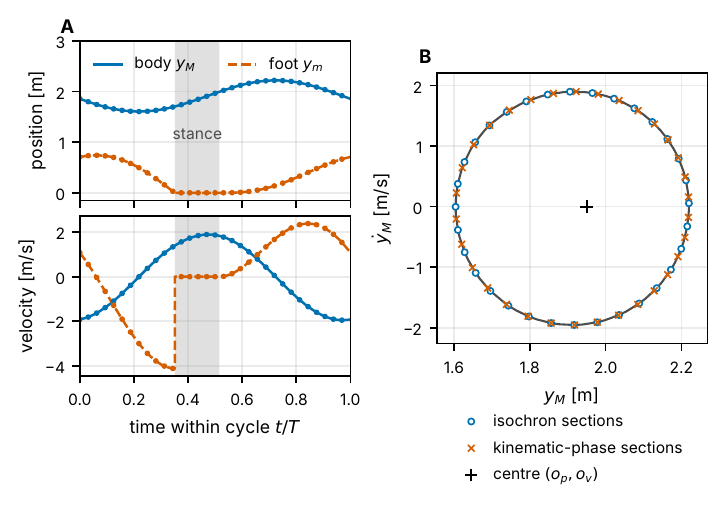}
  \caption{The periodic orbit. (A) Positions and velocities over one cycle (grey: stance; dots:
  isochron samples, $N=32$). (B) Orbit in the body phase plane with isochron (circles) and
  kinematic-phase (crosses) sections; the cross marks the centre used by the kinematic phase.}
  \label{fig:cycle}
\end{figure}

The hopper (Fig.~\ref{fig:hopper}) is the clock-driven vertical hopper of
\cite{burdendimension2011}, with an exogenous input added for identification; it is the same
model that was used in the conference version of this work \cite{ankaralicdc2014}. It has a body
$M$ and a foot $m$ connected by a spring $k$ with rest length $l_0$. A clock force acts across the spring,
\[
  a\sin\phi,\qquad \dot\phi=2\pi .
\]
The exogenous input $u$ is a force on the body. The state in flight has five components and the
state in stance, where the foot is pinned, has three:
\[
  q_0=\begin{bmatrix}\phi\\ y_M\\ \dot y_M\\ y_m\\ \dot y_m\end{bmatrix}\ \text{(flight)},\qquad
  q_1=\begin{bmatrix}\phi\\ y_M\\ \dot y_M\end{bmatrix}\ \text{(stance)}.
\]
Let the spring force be
\[
  F_s=-k(y_M-y_m-l_0)+a\sin\phi .
\]
The equations of motion are
\[
  \begin{aligned}
    \text{flight:}&\quad \ddot y_M=\frac{F_s+u}{M}-g,\qquad \ddot y_m=\frac{-F_s-c\dot y_m}{m}-g;\\[2pt]
    \text{stance:}&\quad \ddot y_M=\frac{F_s+u}{M}-g,\qquad y_m=\dot y_m=0 .
  \end{aligned}
\]
The two events are as follows.
\begin{itemize}
\item Touchdown has the guard $\{y_m=0\}$ (with $\dot y_m<0$) and the reset
  \[
    \begin{bmatrix}\phi\\ y_M\\ \dot y_M\\ y_m\\ \dot y_m\end{bmatrix}\mapsto
    \begin{bmatrix}\phi\\ y_M\\ \dot y_M\end{bmatrix}.
  \]
\item Liftoff has the guard $\{-F_s/m-g=0\}$ (the foot's free acceleration becomes positive)
  and the reset
  \[
    \begin{bmatrix}\phi\\ y_M\\ \dot y_M\end{bmatrix}\mapsto
    \begin{bmatrix}\phi\\ y_M\\ \dot y_M\\ 0\\ 0\end{bmatrix}.
  \]
\end{itemize}
In the threshold-function notation of \cite{ankaralicdc2014} the two guards read
\[
  h_0(q_0)=y_m,\qquad h_1(q_1)=k(l_0-y_M)+a\sin\phi+mg,
\]
and the resets are the projection and injection
\[
  T_0=\begin{bmatrix}I_3 & 0_{3\times2}\end{bmatrix},\qquad
  T_1=\begin{bmatrix}I_3 & 0_{3\times2}\end{bmatrix}^{\!\top},
\]
i.e.\ touchdown discards the foot states and liftoff re-creates them at zero. The parameters are
those of \cite{burdendimension2011},
\[
  M=2,\quad m=1,\quad k=10,\quad l_0=2,\quad g=2,\quad c=5,\quad a=20,\quad T=1 ,
\]
for which the unforced model has an exponentially stable limit cycle.
The orbit (Fig.~\ref{fig:cycle}) has stance for about $16\%$ of the cycle. Finite differencing
of the return map gives the multipliers
\[
  \lambda_{1,2}=-0.2490\pm0.6993\,\im,\qquad|\lambda|=0.7423,\quad\arg\lambda_1=1.913,
\]
the same at every section (Theorem~\ref{thm:invariance}). The conference version reported
$0.25\pm0.7\im$; the magnitude and the imaginary part agree, but the sign of the real part there is
wrong. At flight sections there are two
additional zero eigenvalues,
\[
  \rank\Phi=\rank\Phi^2=2,\qquad\text{so }\nu=1:
\]
superstable directions collapse in one cycle. The principal poles are
\[
  0.9907\,\e^{\pm\im0.0598},
\]
a resonance at $f=0.304$ cycles per period with replicas at $1.304,\,2.304,\,\dots$

\subsection{Sections, experiments and exact linearisation}

The identification works with any set of well-defined sections, and the structure of the
harmonics depends on the choice. The sections must be \emph{causal}: a section is detected from
the data available up to the crossing, because the input applied after the crossing depends
on it. Non-causal phase estimates such as \cite{revzen2008} are therefore not directly
usable. Two causal families of $N=32$ sections are used, aligned so that both have a section at
the same point of the orbit.
\begin{itemize}
\item Isochrons of the clock. The hopper is clock-driven and asymptotically stable, so the clock
  phase is a natural phase coordinate \cite{guckenheimer1975}, directly available to the
  experimenter. Equally spaced sections are
  \[
    \phi=\frac{2\pi n}{N}.
  \]
  The local coordinates are the mechanical states, with $d_n=4$ in flight and $d_n=2$ in stance.
\item Level sets of a kinematic phase. Most rhythmic systems are not driven by an accessible
  clock, so a phase built from measured states is needed \cite{revzenneuromechanical2009}. From
  the body position and velocity define
  \[
    \hat\phi=\angle\Bigl(\frac{y_M-o_p}{s_p}-\im\,\frac{\dot y_M-o_v}{s_v}\Bigr),\qquad
    (o_p,o_v,s_p,s_v)=(1.95,\,0,\,0.3,\,1.9).
  \]
  The local coordinates are the crossing time, the radial coordinate and, in flight, the foot
  states.
\end{itemize}
The outputs at the sections are
\[
  (\delta y_M,\ \delta\dot y_M),
\]
and the input is held between sections. The variational LDTP systems were computed by central
differences of the section maps, and the exact HTF by \eqref{eq:impulse}--\eqref{eq:htf}. This
is the ground truth for all estimates. The experiments use the following settings.
\begin{itemize}
\item $P=64$ analysis cycles after $20$ transient cycles.
\item Group size $K=10$.
\item Amplitude $0.05$~N, giving body displacements of about $7$~mm rms against a hop height
  of $0.6$~m.
\item Band $(0,10)$ for the nonparametric comparison: $620$ frequencies, $64$ experiments.
\item Full band $(0,16)$ for harmonic lifting: $992$ frequencies, $100$ experiments.
\end{itemize}

\subsection{Nonparametric HTFs}

\begin{figure}[!htbp]\centering
  \includegraphics[width=\textwidth]{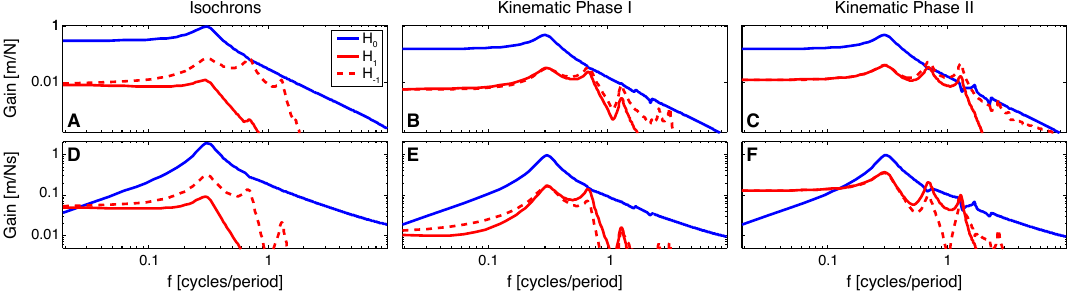}
  \caption{For reference, the nonparametric estimates of the conference version
  \cite{ankaralicdc2014}: $|H_0|$ (blue), $|H_1|$ and $|H_{-1}|$ (red, dashed red) for the body
  position (top) and velocity (bottom), with isochron sections (A, D) and two kinematic-phase
  families (B, C, E, F). The present estimates (Fig.~\ref{fig:htf}) reproduce these curves and
  add the exact linearisation as ground truth, the harmonics $H_{\pm2}$, and the replicas of the
  resonance at $f+k$, which the two-pole fit of the conference version could not explain.}
  \label{fig:cdchtf}
\end{figure}

\begin{figure}[!htbp]\centering
  \includegraphics[width=\textwidth]{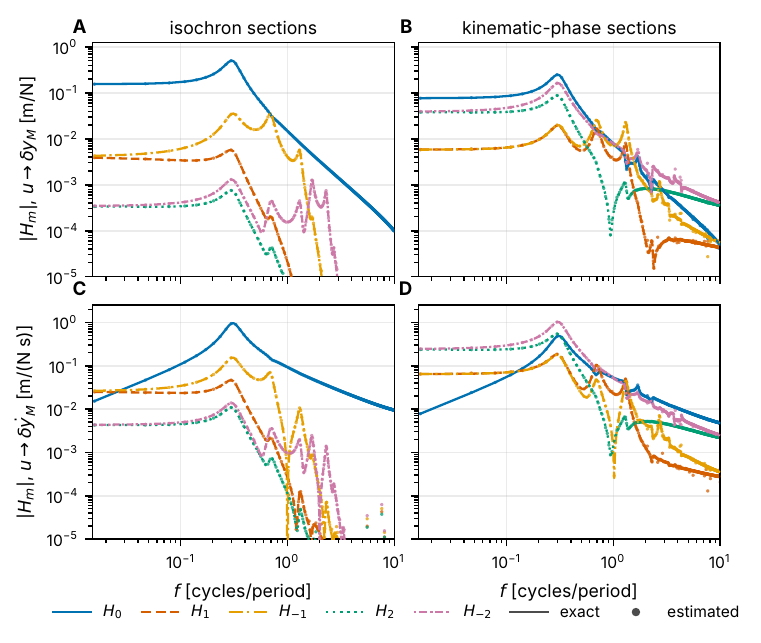}
  \caption{Harmonics $H_0$, $H_{\pm1}$, $H_{\pm2}$ for isochron (left) and kinematic-phase (right)
  sections, outputs $\delta y_M$ (top) and $\delta\dot y_M$ (bottom). Lines (one style per harmonic): exact HTF of the
  linearisation; dots: nonparametric estimates from the nonlinear simulation.}
  \label{fig:htf}
\end{figure}

The estimates agree with the exact linearisation to $2\times10^{-4}$ for $H_0$ and to
$10^{-3}$--$4\%$ for the higher harmonics. The residuals are nonlinear distortion; they grow
quadratically with amplitude. The two families share the resonance at $f=0.304$ but differ
completely in harmonic content (Table~\ref{tab:harm}). With isochrons three harmonics suffice.
With the kinematic phase $H_{\pm2}$ are as large as $H_0$, because the crossing time is a state
on kinematic sections and a perturbation of it shifts the large clock force relative to the
sampled mechanics. Identical poles, entirely different zeros: Corollary~\ref{cor:poles}(ii).

\begin{table}[!htbp]\centering
\caption{Peak gain of $H_m$ relative to the peak gain of $H_0$ (exact linearisation).}
\label{tab:harm}
\begin{tabular}{lcccccc}\toprule
 & $m=-3$ & $m=-2$ & $m=-1$ & $m=1$ & $m=2$ & $m=3$\\\midrule
isochron, $\delta y_M$ & 0.001 & 0.003 & 0.071 & 0.011 & 0.002 & 0.001\\
isochron, $\delta\dot y_M$ & 0.006 & 0.015 & 0.160 & 0.049 & 0.011 & 0.005\\
kinematic, $\delta y_M$ & 0.060 & 0.654 & 0.103 & 0.079 & 0.353 & 0.031\\
kinematic, $\delta\dot y_M$ & 0.192 & 2.095 & 0.370 & 0.379 & 1.114 & 0.084\\\bottomrule
\end{tabular}
\end{table}

\subsection{Orbit from the forced experiments}

\begin{figure}[!htbp]\centering
  \includegraphics[width=0.95\textwidth]{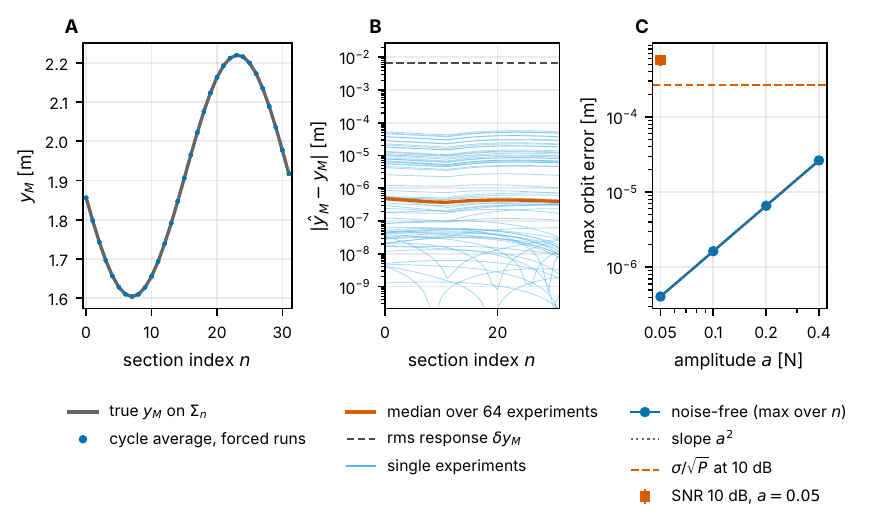}
  \caption{Orbit estimated by cycle averaging the raw forced outputs. (A) True and estimated
  $y_M$ on the sections. (B) Error per section for all $64$ experiments (thin lines) and its median (thick);
  dashed: rms excitation response. (C) Largest error over the sections versus excitation amplitude, and
  with $10$~dB output noise.}
  \label{fig:orbit}
\end{figure}

Cycle averaging \eqref{eq:orbit} recovers the orbit with a median error of $5\times10^{-7}$~m.
This is four orders below the $4.5$~mm rms excitation response (Fig.~\ref{fig:orbit}). The
error scales as $a^2$ and, with noise, as $\sigma/\sqrt P$, as Proposition~\ref{prop:orbit}
predicts.

\subsection{Harmonic lifting}

\begin{figure}[!htbp]\centering
  \includegraphics[width=\textwidth]{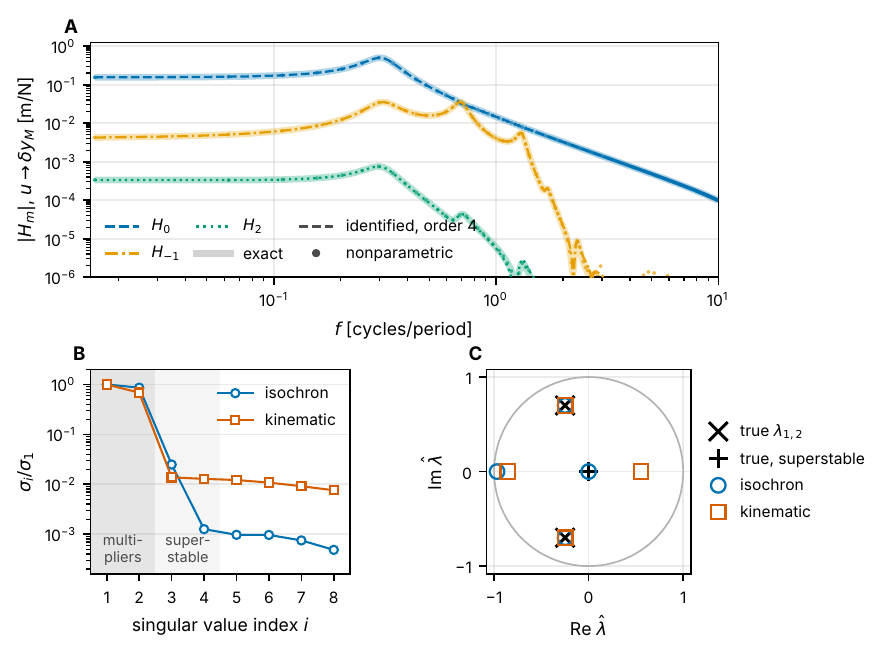}
  \caption{Harmonic lifting. (A) Exact harmonics (thick light lines) and the harmonics reconstructed from the
  identified lifted model of order $4$ (thin broken lines), isochron sections, output $\delta y_M$; dots:
  nonparametric estimates. (B) Singular values of the subspace step for both families. (C)
  Eigenvalues of $\hat\Phi$ for both families, the true multipliers and the zero eigenvalues.}
  \label{fig:ident}
\end{figure}

First the \emph{exact} HTF is used as input. Theorem~\ref{thm:inverse} reproduces $G$ to
$10^{-10}$. The subspace step with $\hat n=4$ returns $\lambda_{1,2}$ to six digits, two zero
eigenvalues and all harmonics to $10^{-10}$. Next the simulated experiments are used
(Fig.~\ref{fig:ident}, Table~\ref{tab:ident}). For the isochrons the singular values are
\[
  1,\quad 0.86,\quad 0.025,\quad 0.0013,
\]
followed by a floor at $10^{-3}$. With $\hat n=4$ the identified model reproduces $H_0$ to
$5\times10^{-5}$ and $H_{\pm1},H_{\pm2}$ to better than $10^{-3}$. The multipliers are recovered
with relative error
\[
  2\times10^{-5}\ \text{(isochron)},\qquad 8\times10^{-4}\ \text{(kinematic)}.
\]
For comparison, a two-pole fit of $H_0$ with
$\lambda=p^N$ is $1$--$2\%$ off when restricted to $f\le1$ and $20\%$ off over the full band.

\begin{table}[!htbp]\centering
\caption{Relative error of $\hat\lambda_1$ from harmonic lifting (noise-free experiments).}
\label{tab:ident}
\begin{tabular}{lcc}\toprule
sections & $\hat n=3$ & $\hat n=4$\\\midrule
isochron & $2.1\times10^{-5}$ & $2.1\times10^{-5}$\\
kinematic & $7.6\times10^{-4}$ & $8.5\times10^{-4}$\\\bottomrule
\end{tabular}
\end{table}

\subsection{Periodic realization}

Apply the periodic Ho--Kalman step to the exact impulse response. The minimal dimension profile
is
\[
  (4,\dots,4,\,3,\,2,2,2,2,2,\,3,3,\,4,\dots,4),
\]
against the physical profile
\[
  (4,\dots,4,\,2,2,2,2,2,\,4,\dots,4).
\]
The realization reproduces the impulse response to $4\times10^{-7}$ and has monodromy
eigenvalues $\lambda_{1,2}$ at every section. From the lifted model identified from the simulated
experiments, the profile at a tolerance of $10^{-3}$ is
\[
  3\ \text{in flight},\qquad 2\ \text{in stance}.
\]
One of the two superstable flight directions is resolved. The other is at the distortion floor;
the corresponding singular values of the subspace step are $0.025$ and $0.0013$.

\subsection{Noise and jitter}

\begin{figure}[!htbp]\centering
  \includegraphics[width=\textwidth]{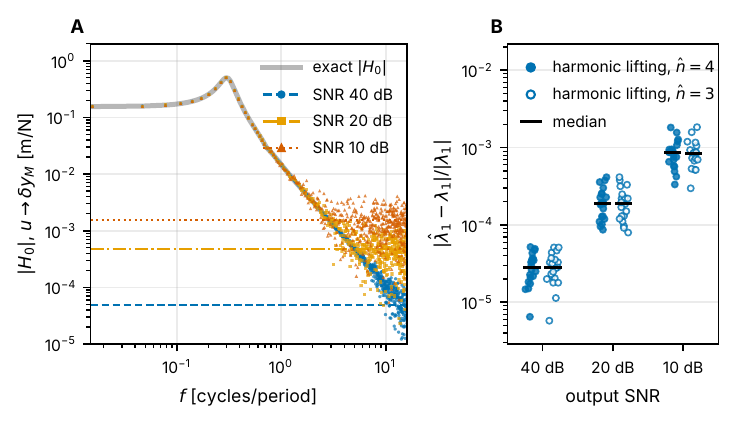}
  \caption{Measurement noise ($20$ Monte-Carlo runs per level). (A) Nonparametric $|H_0|$ at $40$,
  $20$, $10$~dB SNR with the theoretical floors. (B) Relative error of the multiplier estimated by
  harmonic lifting at orders $4$ and $3$; bars: medians.}
  \label{fig:noise}
\end{figure}
\begin{figure}[!htbp]\centering
  \includegraphics[width=\textwidth]{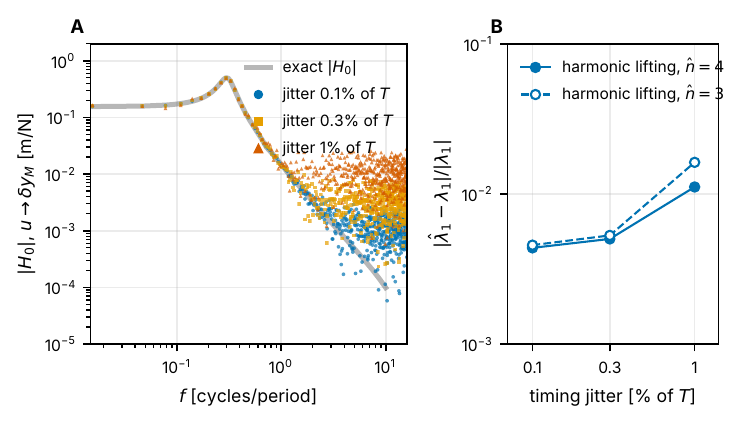}
  \caption{Timing jitter of $0.1\%$, $0.3\%$, $1\%$ of the period. (A) Nonparametric $|H_0|$ with the
  flat jitter floor. (B) Relative error of the multiplier estimated by harmonic lifting versus jitter level.}
  \label{fig:jitter}
\end{figure}

With white output noise (Fig.~\ref{fig:noise}) the nonparametric scatter equals the predicted
floor
\[
  \frac{2\sigma}{a_k\sqrt L}.
\]
The harmonic-lifting multipliers have median relative errors
\[
  3\times10^{-5},\quad 1.9\times10^{-4},\quad 8.6\times10^{-4}
  \qquad\text{at }40,\ 20,\ 10~\text{dB}.
\]
With timing jitter (Fig.~\ref{fig:jitter}) the predicted flat, amplitude-independent floor
appears. The nonparametric $H_0$ is accurate below $f=1$, with median relative errors
\[
  1.1\%,\quad 3.4\%,\quad 12\%,
\]
and useless above $f\approx3$--$5$. Yet the multipliers are recovered to
\[
  0.44\%,\quad 0.50\%,\quad 1.1\%\qquad\text{at }0.1\%,\ 0.3\%,\ 1\%\ \text{jitter}.
\]
The jitter floor raises the trailing singular values, so that $\hat n=n_*$ becomes the natural
order.

\section{Second Case Study: a Rimless Wheel with Compliant Legs}
\label{sec:wheel}

The hopper is a one-legged system with a single contact and a flight phase. The second example is a
legged system with several contacts, so its modes include \emph{double stance}: an interval during
which two legs are on the ground and the state dimension is half of what it is in single stance.
One mechanism, a rimless wheel with three spring--damper legs, is used in two regimes:
\begin{itemize}
\item a \emph{walking gait} driven by an RHex-style Buehler clock and a PD controller (Section~\ref{sec:cwheel}).
  The clock turns the wheel slowly around the leg transfer and quickly in between, so every step has a
  single-stance phase, a double-stance phase and a single-stance phase. Because there is a clock, its
  isochrons are available as sections, exactly as for the hopper, and they can be compared with
  sections on the wheel angle. This is the main example;
\item a \emph{running gait} driven by a constant motor torque (Section~\ref{sec:twheel}). There is
  no clock; the sections are level sets of the wheel angle, the period is set by the dynamics, the
  step contains a flight phase, and the speed is varied with the torque.
\end{itemize}
In both regimes no model matrices are built: the step-map Jacobian of the simulation is used only to
check the identified multipliers, and the criterion for the identified model is prediction on data it
has not seen.

\subsection{Model}

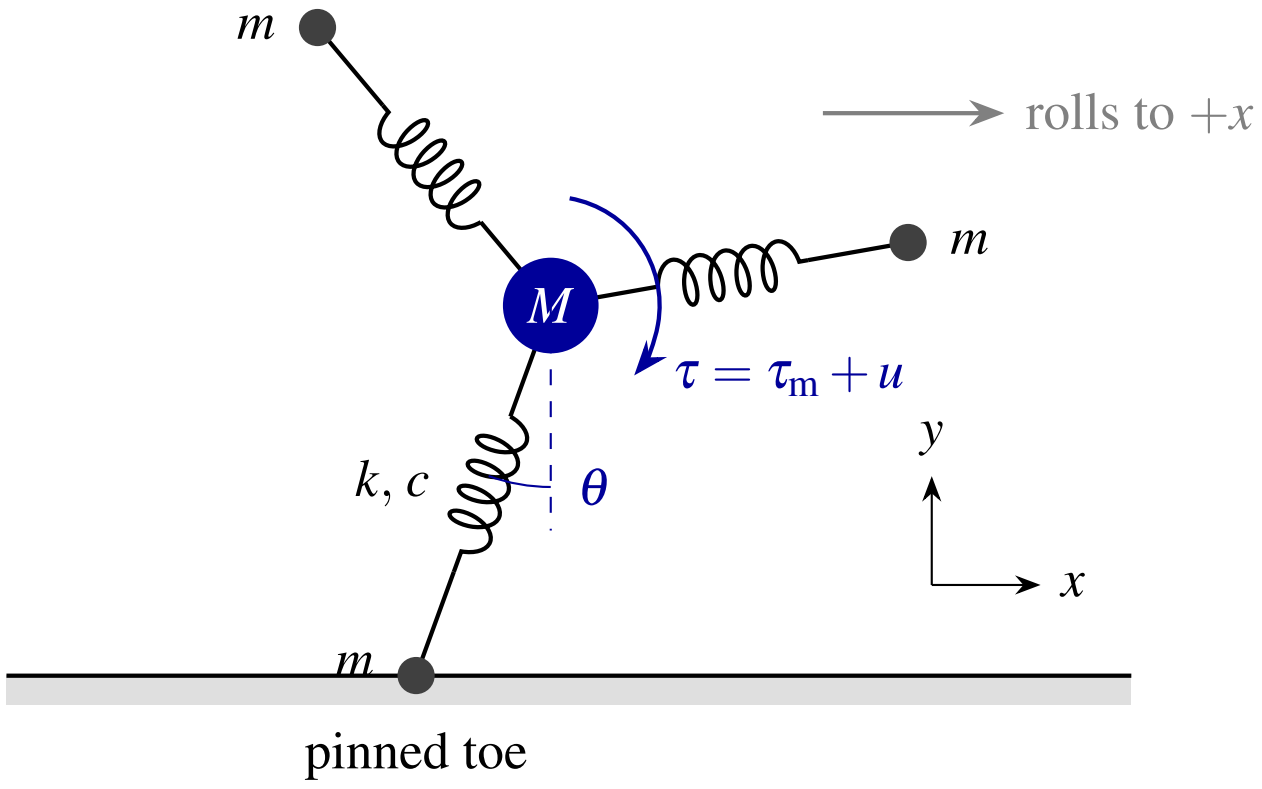
\begin{figure}[!htbp]\centering
\begin{tikzpicture}[x=2.4cm,y=2.4cm,>=Stealth,font=\small]
  \fill[gray!25] (-1.5,-0.08) rectangle (1.6,0); \draw[thick] (-1.5,0) -- (1.6,0);
  \coordinate (H) at (0,1.02);
  \foreach \ang/\len in {250/1.085, 10/1.0, 130/1.0} {
    \pgfmathsetmacro{\ex}{cos(\ang)} \pgfmathsetmacro{\ey}{sin(\ang)}
    \coordinate (T) at ($(H)+(\len*\ex,\len*\ey)$);
    \draw[thick] (H) -- ($(H)+(0.3*\len*\ex,0.3*\len*\ey)$);
    \draw[thick,decorate,decoration={coil,aspect=0.5,segment length=5pt,amplitude=4.5pt}] ($(H)+(0.3*\len*\ex,0.3*\len*\ey)$) -- ($(H)+(0.72*\len*\ex,0.72*\len*\ey)$);
    \draw[thick] ($(H)+(0.72*\len*\ex,0.72*\len*\ey)$) -- (T);
    \fill[black!75] (T) circle (3.5pt);
  }
  \draw[->,thick,blue!60!black] ($(H)+(80:0.3)$) arc (80:-40:0.3);
  \fill[blue!60!black] (H) circle (9pt); \node[white] at (H) {$M$};
  \node[blue!60!black,anchor=west] at ($(H)+(-35:0.34)$) {$\tau=\tau_{\rm m}+u$};
  \node[anchor=east] at ($(H)+(250:1.085)+(-0.06,0.03)$) {$m$};
  \node[anchor=west] at ($(H)+(10:1.0)+(0.06,0.0)$) {$m$};
  \node[anchor=east] at ($(H)+(130:1.0)+(-0.06,0.0)$) {$m$};
  \node[anchor=east] at ($(H)+(250:0.52)+(-0.1,0.0)$) {$k,\,c$};
  \node[anchor=north] at ($(H)+(250:1.085)+(0.0,-0.1)$) {pinned toe};
  \draw[blue!60!black,dashed] (H) -- ($(H)+(270:0.62)$);
  \draw[blue!60!black] ($(H)+(270:0.5)$) arc (270:250:0.5); \node[blue!60!black,anchor=west] at ($(H)+(272:0.5)$) {$\theta$};
  \draw[->] (1.05,0.25) -- (1.35,0.25) node[right]{$x$}; \draw[->] (1.05,0.25) -- (1.05,0.55) node[above]{$y$};
  \draw[->,gray,thick] (0.75,1.55) -- (1.25,1.55) node[right]{rolls to $+x$};
\end{tikzpicture}
\caption{Rimless wheel with three compliant legs. A hub of mass $M$ and inertia $J$ carries three
spokes at $120^\circ$; each spoke is a prismatic spring--damper $(k,c)$ of rest length $l_0$ ending in
a point-mass toe $m$. A motor torque $\tau=\tau_{\rm m}+u$ acts on the wheel about the hub; $u$ is the
identification input and $\tau_{\rm m}$ is the motor law of the gait (a clock-driven PD torque for
walking, a constant torque with back-EMF for running). Toes stick to the ground on contact and
release when the normal force would become tensile.}
\label{fig:wheel}
\end{figure}

The wheel (Fig.~\ref{fig:wheel}) is planar. Its generalised coordinates are
\[
  q=\begin{bmatrix}x\\ y\\ \theta\\ l_1\\ l_2\\ l_3\end{bmatrix}:
  \quad (x,y)\ \text{hub position},\quad \theta\ \text{wheel angle},\quad l_i\ \text{length of leg }i .
\]
Spoke $i$ points along
\[
  e_i=\begin{bmatrix}-\sin\varphi_i\\ -\cos\varphi_i\end{bmatrix},\qquad \varphi_i=\theta+\frac{2\pi i}{3},
\]
so that $\varphi_i=0$ is straight down and increasing $\theta$ rolls the wheel towards $+x$. The toe of
leg $i$ is at $p_i=(x,y)^{\!\top}+l_ie_i$. The Lagrangian is
\[
  \mathcal L=\tfrac12M(\dot x^2+\dot y^2)+\tfrac12J\dot\theta^2+\sum_{i=1}^{3}\tfrac12m\,\|\dot p_i\|^2
  -Mgy-\sum_{i=1}^{3}\Bigl(mg\,p_{i,y}+\tfrac12k(l_i-l_0)^2\Bigr),
\]
where $J$ is the rotational inertia of the hub about its centre ($J=0$ for the point-mass hub of the
walking gait; the toes then provide all the rotational inertia), with Rayleigh dissipation $\tfrac12c\,\dot l_i^{\,2}$ in each leg and the generalised torque
\[
  \tau=\tau_{\rm m}+u
\]
on $\theta$, where $u$ is the exogenous input and $\tau_{\rm m}$ the motor law.

\paragraph{Hybrid structure.}
The modes are the contact sets $\mathcal C\subseteq\{1,2,3\}$ of toes on the ground. A pinned toe
imposes the holonomic constraint $p_i=p_i^{c}$ (two scalar equations). The equations of motion are
solved as an index-one DAE with Lagrange multipliers,
\[
  \begin{bmatrix}\mathbf M(q)&-\mathbf J_{\mathcal C}^{\!\top}\\ \mathbf J_{\mathcal C}&0\end{bmatrix}
  \begin{bmatrix}\ddot q\\ \lambda\end{bmatrix}
  =\begin{bmatrix}Q-h(q,\dot q)\\ -\dot{\mathbf J}_{\mathcal C}\dot q\end{bmatrix}
  \quad(\text{with Baumgarte stabilisation}),
\]
where $\mathbf J_{\mathcal C}=\partial p_{\mathcal C}/\partial q$ and $\lambda$ collects the ground
reaction forces $(\lambda_{i,x},\lambda_{i,y})$ of the pinned toes. The events and resets are:
\begin{itemize}
\item \emph{touchdown} of a free toe $i$, guard $p_{i,y}=0$ with $\dot p_{i,y}<0$. The impact is
  perfectly inelastic. With $\mathcal C^{+}=\mathcal C\cup\{i\}$ the velocities after impact solve
  \[
    \begin{bmatrix}\mathbf M&-\mathbf J_{\mathcal C^{+}}^{\!\top}\\ \mathbf J_{\mathcal C^{+}}&0\end{bmatrix}
    \begin{bmatrix}\dot q^{+}\\ \Lambda\end{bmatrix}=\begin{bmatrix}\mathbf M\dot q^{-}\\ 0\end{bmatrix},
  \]
  so that the toes already on the ground stay on the ground through the impact. If the impulse on a
  previously pinned toe is tensile ($\Lambda_{j,y}<0$), that toe is released and the impact is
  recomputed without it: a hard touchdown of the front leg can lift the rear leg. The impulse along
  the spoke of the landing leg is taken by the toe mass alone (the spring cannot transmit it), the
  impulse across the spoke is transmitted to the hub through the rigid spoke;
\item \emph{liftoff} of a pinned toe $i$ when its vertical reaction $\lambda_{i,y}$ crosses zero from
  above and the toe would move upwards once freed; the velocities are continuous.
\end{itemize}
Sticking contact with two constraints per toe is the usual model of a rimless wheel. It has one
well-known imperfection: there are instants, typically just after an impact, at which the normal
force of a pinned toe is slightly negative while the toe, if freed, would still accelerate
downwards, so that neither keeping nor releasing it is consistent (with finite friction the toe
would slide). The simulation keeps such a toe pinned unless the tensile force exceeds a small
tolerance ($1$~N, four percent of the weight), and a toe that re-touches within a few milliseconds
of its release is held for $30$~ms; without these two rules the integrator chatters at touchdown.
The gaits below trigger neither rule on the unperturbed orbit, and they affect the perturbed
trajectories only at the tolerance level.

The minimal state has dimension $12$ in flight, $8$ in single stance and $4$ in double stance (each
pinned toe removes the two coordinates it fixes and their velocities). On a section the dimension is
reduced further by the section coordinate: for isochrons of a clock nothing is removed, so it is $8$
and $4$; for level sets of the wheel angle it is $7$ and $3$. The translation $x$ is cyclic and is
removed throughout.

\paragraph{Input and outputs.}
The identification input is the additive torque $u$, held between sections. The outputs are the hub
height $y$ and the horizontal velocity $v_x$ of the centre of mass (hub and toes), in both regimes.
The wheel is therefore a single-input, two-output system: every harmonic transfer function
$H_m(z)$ is a $2\times1$ column, the lifted transfer matrix $G(\zeta)$ is $2N\times N$, and the
estimators of Section~\ref{sec:ident} are used exactly as written for $p=2$ outputs and $m=1$ input;
nothing in the method is specific to the number of outputs, and a second output costs no extra
experiments, since both are measured in the same run.

\subsection{Walking gait with an RHex-style clock}
\label{sec:cwheel}

\paragraph{Clock and controller.}
The reference angle $\theta_{\rm ref}(t)$ is the Buehler clock of RHex \cite{saranlirhex2001}, adapted to
a wheel whose legs are $120^\circ$ apart: the clock period is one step, so each leg's cycle is a
rotation by $2\pi/3$ instead of $2\pi$. Four parameters define it:
\begin{itemize}
\item $t_c$, the clock period (one step);
\item $\phi_s$, the \emph{stance sweep}: the range of spoke angles, centred on the offset $\phi_o$
  measured from the vertical, that the loaded leg sweeps slowly;
\item $t_s$, the duration of the stance sweep;
\item the \emph{swing sweep}, the remaining $2\pi/3-\phi_s$, swept quickly in $t_c-t_s$: this is the
  leg transfer.
\end{itemize}
Hence
\[
  \dot\theta_{\rm ref}=\begin{cases}
    \dfrac{\phi_s}{t_s}, & \theta_{\rm ref}\in[\phi_o-\phi_s/2,\ \phi_o+\phi_s/2] \pmod{2\pi/3}
    \quad\text{(stance: slow)},\\[2ex]
    \dfrac{2\pi/3-\phi_s}{t_c-t_s}, & \text{otherwise}\quad\text{(swing: fast)},
  \end{cases}
\]
and the time origin is chosen so that $t=0\pmod{t_c}$ is the instant at which the reference passes the
vertical. A PD controller with actuator saturation tracks the clock,
\[
  \tau_{\rm m}=\operatorname{sat}_{\tau_{\max}}\!\bigl(K_p(\theta_{\rm ref}-\theta)+K_d(\dot\theta_{\rm ref}-\dot\theta)\bigr),
\]
and the exogenous input $u$ is added to it. The hub is a point mass ($J=0$); the rotational inertia
of the wheel is that of the three toes, $3ml_0^2$. The parameters are
\[
  M=2,\quad m=0.2,\quad k=300,\quad c=30,\quad l_0=1,\quad g=9.81,
\]
\[
  t_c=1.4\ \text{s},\quad \phi_s=85^\circ,\quad t_s=1.12\ \text{s},\quad \phi_o=10^\circ,\quad
  K_p=100,\quad K_d=10,\quad \tau_{\max}=40 .
\]
The stance sweep runs at $76^\circ$/s, the swing sweep at $125^\circ$/s. The legs are stiff
($Mg/k=0.07\,l_0$ static compression) and well damped ($\zeta=c/2\sqrt{kM}=0.6$ for the hub on the
stance leg, $1.9$ for the toe mode), so they stay within four percent of their rest length
throughout the step and the swing legs do not ring. A torque of $40$~N\,m against a weight of
$25.5$~N on a leg of length $1$~m means that the sticking-toe model assumes a high friction
coefficient during the transfer (the tangential-to-normal force ratio reaches $1.5$ there), the usual
idealisation in rimless-wheel analyses.

\paragraph{The gait.}
\begin{figure}[!htbp]\centering
  \includegraphics[width=0.85\textwidth]{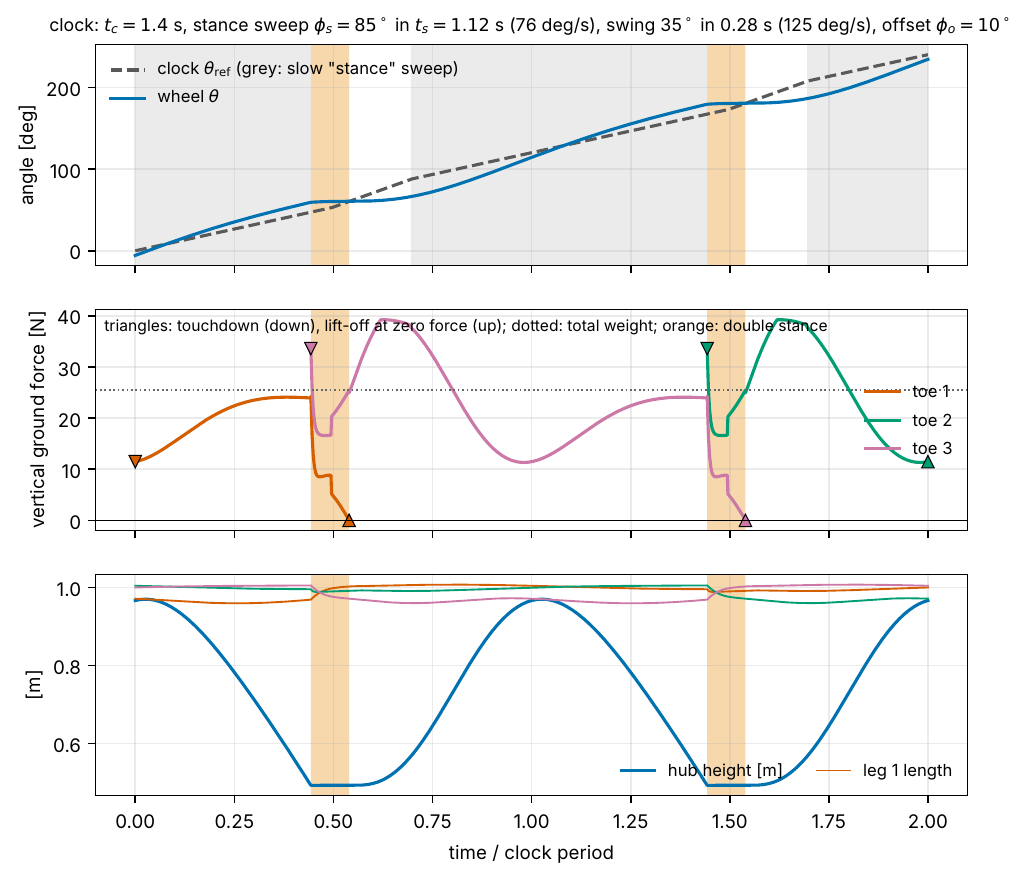}
  \caption{Walking gait of the clock-driven wheel over two steps. Top: clock reference (grey: its
  slow stance sweep) and wheel angle. Middle: vertical ground reaction force of each toe; touchdown
  ($\blacktriangledown$) and lift-off at zero force ($\blacktriangle$); dotted: total weight; orange:
  double stance. Bottom: hub height and leg lengths.}
  \label{fig:cwheeloverview}
\end{figure}
\begin{figure}[!htbp]\centering
  \includegraphics[width=\textwidth]{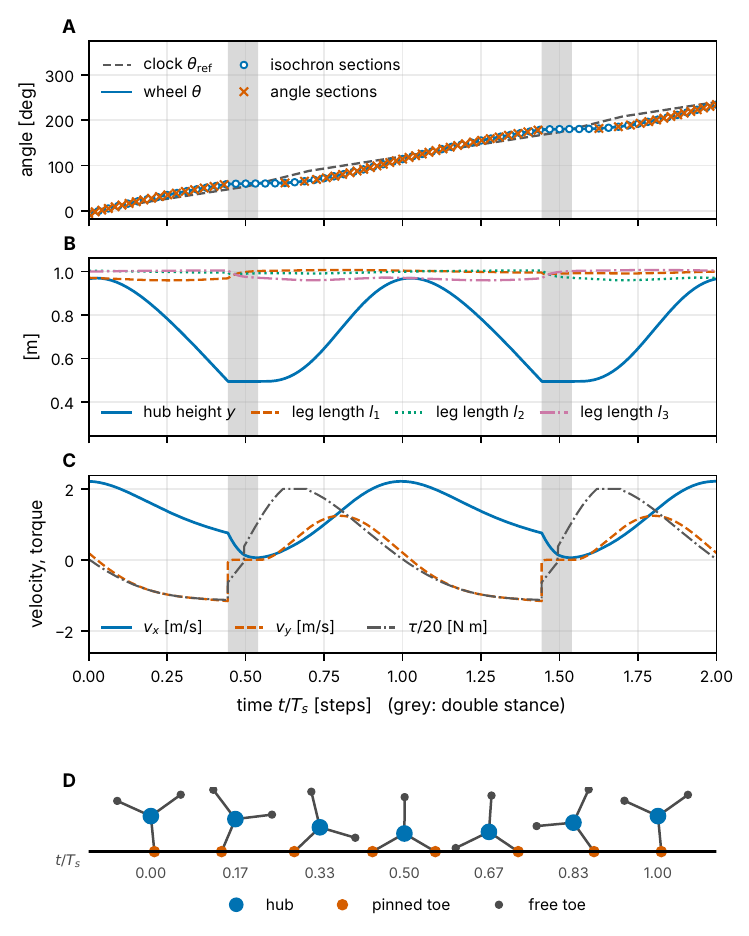}
  \caption{Walking gait over two steps. (A) Wheel angle and clock reference, with the isochron sections
  (circles) and wheel-angle sections (crosses); (B) hub height and leg lengths; (C) centre-of-mass velocity and
  torque. Grey bands: double stance. (D) Snapshots over one step at the times shown; pinned toes in orange.}
  \label{fig:cwheelgait}
\end{figure}
Started from rest on one leg, the wheel is entrained by the clock within a few steps and settles into
the walking gait of Figs.~\ref{fig:cwheeloverview} and \ref{fig:cwheelgait} (an animation is provided as an
ancillary file, \texttt{cwheel\_gait.mp4}). The loaded leg vaults the hub over the vertical while the clock is
slow; the fast swing sweep brings the next leg down, the weight is transferred in $0.14$~s of double
stance (ten percent of the step), and the rear toe lifts off when its vertical reaction reaches zero.
The mean speed is $1.22$~m/s, the hub height varies between $0.49$~m (double stance) and $0.97$~m
(over the vertical leg), the wheel lags the clock by at most $22^\circ$ and the torque saturates
briefly at the transfer. The step period equals the clock period, $t_c=1.4$~s; one step is one period
after cyclic relabelling of the legs. Faster clocks ($t_c\le1.2$~s) make the hub leave the ground
after the vertical ($v^2>gl_0$): the gait becomes a run, the regime of Section~\ref{sec:twheel}.

\paragraph{Sections.}
Two families of sections are used on the same gait.
\begin{itemize}
\item \emph{Isochrons of the clock}: $\Sig_n=\{t=nt_c/N \pmod{t_c}\}$, $N=32$, the input held for
  $t_c/N=44$~ms between sections. The contact pattern of the orbit on these sections is
  \[
    \underbrace{1\cdots1}_{15\ \text{single}}\;\underbrace{2\,2\,2}_{3\ \text{double}}\;\underbrace{1\cdots1}_{14\ \text{single}},
  \]
  so the state dimension is $8$ on $29$ sections and $4$ on $3$ sections;
\item \emph{Level sets of the wheel angle}: $\Sig_n=\{\theta=\theta_0+n\,(2\pi/3)/N\}$, the kinematic
  phase used for the running gait. The wheel turns by less than one section spacing ($3.75^\circ$)
  during the $0.14$~s of double stance, so \emph{no} angle section falls in double stance: on this
  family the orbit looks like a single-stance gait with an impact, and the hold intervals range from
  $29$~ms over the vertical to $0.27$~s around the transfer.
\end{itemize}
Both families are transversal and have the same period; the multipliers do not depend on which is
used. The isochrons see the double-stance mode, the angle sections do not.

\paragraph{Reference values.}
The step map on the isochron $\Sig_0$ in the eight single-stance coordinates
\[
  z=(\theta,\,l_{\rm st},\,\dot l_{\rm st},\,\dot\theta,\,l_{\rm next},\,\dot l_{\rm next},\,l_{\rm prev},\,\dot l_{\rm prev}),
\]
differentiated by central differences, has the eigenvalues
\[
  \lambda_{1,2}=0.0033\pm0.0142\,\im,
\]
and six of modulus below $10^{-3}$. The gait is almost deadbeat: the clock-tracking torque and the
double-stance phase, through which the monodromy matrix factors (rank at most four), erase a
perturbation within one step. The lifted dynamics are therefore nearly a one-step finite impulse
response, and the identification below exercises the within-cycle part of the model, the harmonics
and the dimension profile, rather than the recovery of multipliers, which the running gait and the
hopper cover.

\subsection{Identification of the walking gait}
\label{sec:cwheelid}

\paragraph{Experiments.}
The protocol is that of the hopper, run twice, once per family of sections: $P=32$ steps after $10$
transient steps, full band to the Nyquist frequency $f=16$ cycles per step, groups of $K=10$
frequencies, $49$ experiments per family, torque amplitude $a=0.03$~N\,m per cosine ($0.1\%$ of
$\tau_{\max}$). The amplitude is set by linearity: at $0.3$~N\,m the perturbed trajectories approach
extra contact events and the nonparametric HTF estimates become phase-dependent at the few-percent
level; at $0.03$~N\,m the dependence is below $0.2\%$. The response is $0.16$~mm rms in the hub height and $0.14$~cm/s in $v_x$. No experiment stumbled.

\paragraph{Harmonics.}
\begin{figure}[!htbp]\centering
  \includegraphics[width=\textwidth]{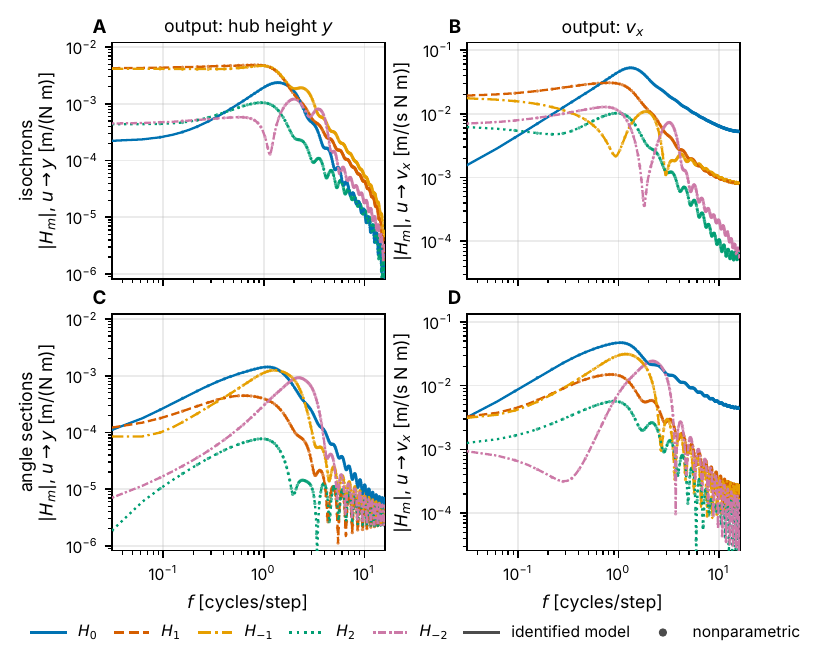}
  \caption{Walking gait: nonparametric harmonics (dots) and the harmonics reconstructed from the
  identified lifted model of order $4$ (lines), on the isochrons of the clock (top) and on the
  wheel-angle sections (bottom), for the two outputs.}
  \label{fig:cwheelhtf}
\end{figure}
Figure~\ref{fig:cwheelhtf} shows the harmonics for both section families. Over $f<2$ the rms gains
relative to $H_0$ are, for $(y,v_x)$,
\begin{center}\small
\begin{tabular}{lcccc}\toprule
 & $\|H_{1}\|/\|H_0\|$ & $\|H_{-1}\|/\|H_0\|$ & $\|H_{2}\|/\|H_0\|$ & $\|H_{-2}\|/\|H_0\|$\\\midrule
isochrons & $2.35,\ 0.64$ & $2.26,\ 0.24$ & $0.44,\ 0.19$ & $0.39,\ 0.23$\\
angle sections & $0.30,\ 0.30$ & $0.86,\ 0.65$ & $0.05,\ 0.11$ & $0.41,\ 0.34$\\\bottomrule
\end{tabular}
\end{center}
The modulation harmonics are of the order of the fundamental and, for the hub height on the
isochrons, more than twice as large: a torque applied while the hub vaults over the loaded leg and
the same torque applied at the transfer move the hub in different directions, so the response
depends on the phase within the step. A time-invariant model of this gait would have no meaning. The harmonics differ between the two
families, as they must, since the families sample the orbit at different phases.

\paragraph{Harmonic lifting.}
\begin{figure}[!htbp]\centering
  \includegraphics[width=\textwidth]{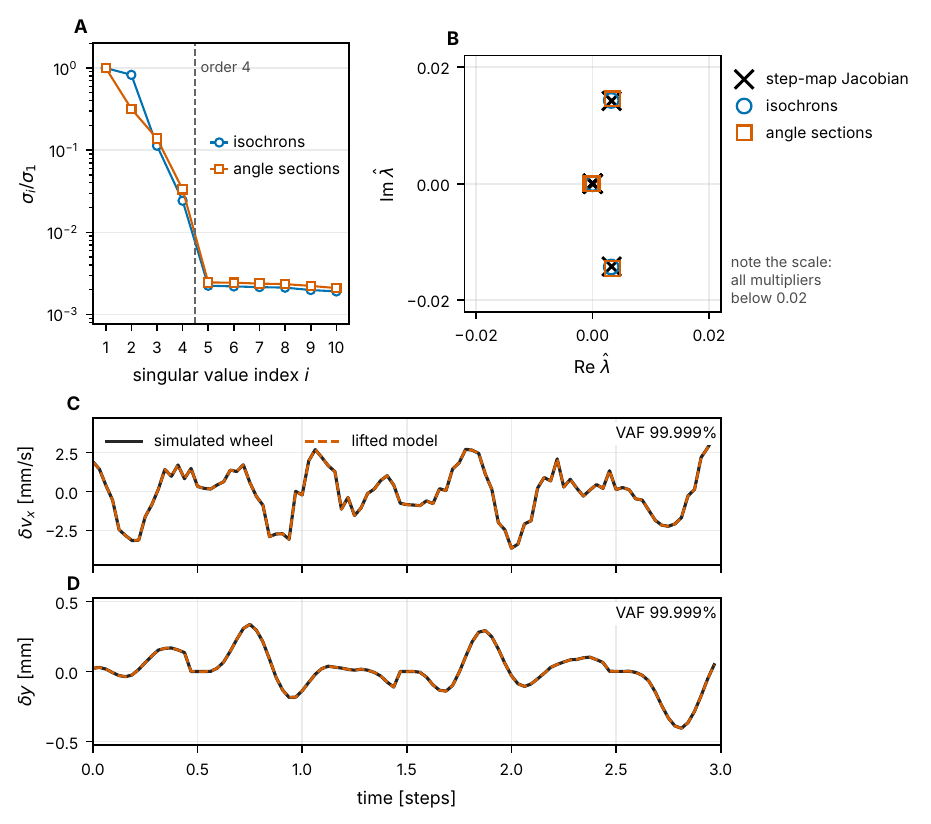}
  \caption{Walking gait. (A) Singular values of the frequency-domain subspace step for the two
  section families: four dominant values, then the floor. (B) Multipliers from the step-map Jacobian
  (crosses) and from harmonic lifting at order $4$ on isochrons (circles) and on angle sections
  (squares); note the scale. (C, D) Validation of the isochron model on a fresh multisine, both outputs.}
  \label{fig:cwheelident}
\end{figure}
The two outputs have different units and very different response levels, so before the subspace step
each is scaled to unit rms over the experiments (the model is converted back afterwards; the HTF
estimates and the validation are unaffected). The singular values of the subspace step
(Fig.~\ref{fig:cwheelident}A) are then
\[
  \begin{aligned}
  &\text{isochrons:} && 1,\ 0.83,\ 0.11,\ 0.024,\ 0.0022,\ 0.0022,\\
  &\text{angle sections:} && 1,\ 0.32,\ 0.14,\ 0.033,\ 0.0025,\ 0.0024 ,
  \end{aligned}
\]
four dominant values and a gap of one decade, as the rank bound on the monodromy matrix
requires. The four non-zero directions are those of the one-step memory of the gait: the first lifted
Markov parameter $\Omega\Gamma$ has norm $59$, against $105$ for the feedthrough $\Lambda$ and
$1.5$ for $\Omega\Phi\Gamma$ (unit-rms outputs). The identified multipliers at order $\hat n=4$ are
\[
  \begin{aligned}
  &\text{isochrons:} && \hat\lambda=0.0032\pm0.0143\,\im,\ 0.0000,\ 0.0000,\\
  &\text{angle sections:} && \hat\lambda=0.0034\pm0.0146\,\im,\ -0.0003,\ 0.0001 ,
  \end{aligned}
\]
against $0.0033\pm0.0142\,\im$, $0.0001$, $0$ from the Jacobian: absolute errors of
$1\times10^{-4}$ (isochrons) and $4\times10^{-4}$ (angle sections). Multipliers of modulus
$0.015$ are thus resolved to about one percent of their value from input--output data, on either
family. Orders $5$ and $7$ keep these values and add eigenvalues that move with the order (a real
one at $-0.29$ at order $5$ on the isochrons, $-0.17$ on the angle sections), the signature of a floor fitted by a pole; the singular values leave no
doubt that the order is four.

The reconstructed harmonics (lines in Fig.~\ref{fig:cwheelhtf}) follow the nonparametric estimates
across all harmonics and both families, and the lifted models reproduce the response to a fresh
multisine with
\[
  \text{VAF}=99.9997\%,\ 99.9999\%\ \ (\text{isochrons}),\qquad 99.999\%,\ 99.999\%\ \ (\text{angle sections})
\]
in $(y,v_x)$ (Fig.~\ref{fig:cwheelident}C, D).

\paragraph{Dimension profile.}
\begin{figure}[!htbp]\centering
  \includegraphics[width=0.6\textwidth]{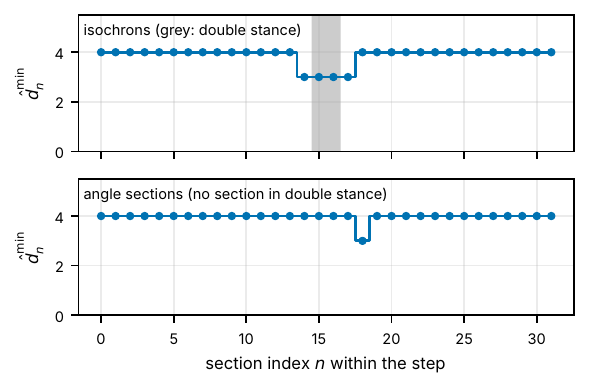}
  \caption{Walking gait: identified minimal dimension profile $\hat d_n^{\min}$ along the step
  (tolerance $10^{-2}$) on the isochrons (top) and on the angle sections (bottom); grey marks the
  double-stance sections of the orbit. The true dimensions are $8$ in single stance and $4$ in double
  stance; the identifiable part is the four-dimensional one-step memory.}
  \label{fig:cwheeldims}
\end{figure}
The periodic Ho--Kalman step (Fig.~\ref{fig:cwheeldims}) returns, at a tolerance of $10^{-2}$,
\[
  \hat d_n^{\min}=4\ \text{on every isochron except}\ \hat d_{14}^{\min}=\dots=\hat d_{17}^{\min}=3 ,
\]
the three double-stance sections and the one before them, and, on the angle sections,
\[
  \hat d_n^{\min}=4\ \text{except}\ \hat d_{18}^{\min}=3 ,
\]
the first section after the transfer: no angle section lies in double stance (the whole
double-stance phase falls inside the $272$~ms hold interval between sections $17$ and $18$), but the
state that arrives at section $18$ has come through the four-dimensional mode and the data see it. The identifiable dimension is the rank of the one-step memory, four, and it drops by one
where the orbit has just passed, or is passing, through two legs. The true dimensions ($8$ and $4$)
are not reached because the superstable directions of this gait, those erased within the step, do
not reach the outputs across a section boundary above the floor; what the data resolve is the part
of the state that survives, and that part is smaller around the transfer. The isochrons place the
drop on the double-stance sections themselves; the kinematic phase, which hardly moves in that mode,
places it on the section after it.

\subsection{Running gait without a clock}
\label{sec:twheel}

\begin{figure}[!htbp]\centering
  \includegraphics[width=\textwidth]{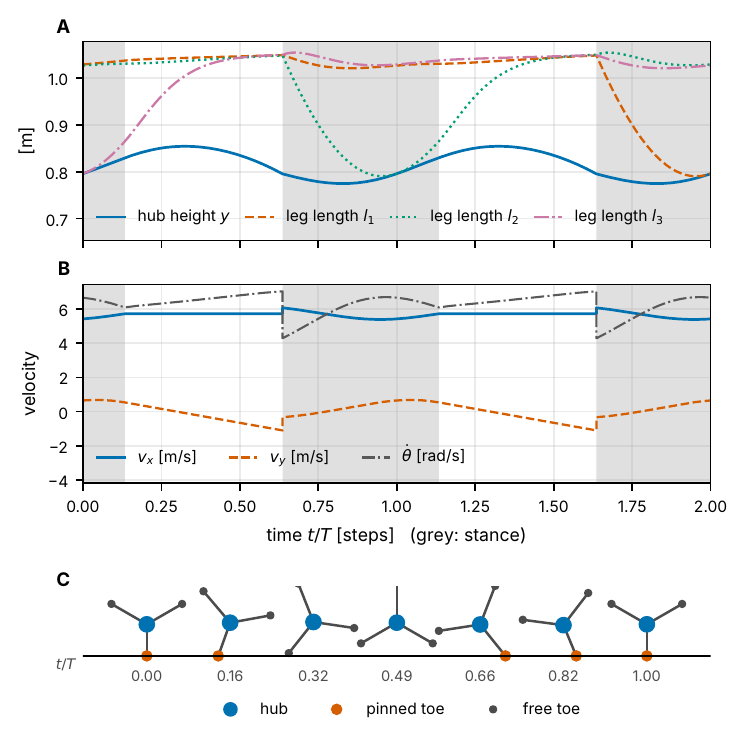}
  \caption{The running gait of the torque-driven wheel over two steps. (A) Hub height and leg lengths;
  (B) centre-of-mass velocity and wheel rate; grey bands are stance, white is flight. (C) Snapshots over
  one step at the times shown; the pinned toe is orange.}
  \label{fig:wheelgait}
\end{figure}

The same wheel, with a stiffer and lighter build and a motor modelled as a constant torque with a
viscous back-EMF term,
\[
  \tau_{\rm m}=\tau_0-b_m\dot\theta,\qquad
  M=1,\quad J=0.05,\quad m=0.1,\quad k=100,\quad c=5,\quad l_0=1,\quad \tau_0=30,\quad b_m=4,
\]
has no clock. A rigid rimless wheel with three spokes cannot roll ($\cos120^\circ<0$: a rigid impact
would send it backwards), and at low constant torque the compliant wheel locks in double stance,
because a torque smaller than $Mgl_0\sin60^\circ\approx8.5$ cannot lift the rear toe. With the
parameters above the wheel settles into a stable \emph{running} gait: single stance, a flight phase
of about half the step, single stance again (Fig.~\ref{fig:wheelgait}; animation in the
ancillary file \texttt{wheel\_gait.mp4}). The step period is $T=0.3325$~s, the mean forward speed $5.65$~m/s,
the hub height oscillates between $0.77$ and $0.85$~m, the stance leg compresses to $0.79\,l_0$.

\paragraph{Sections and reference values.}
The natural phase is the wheel angle, and the sections are
\[
  \Sig_n=\{\theta=\theta_0+n\,\Delta\},\qquad \Delta=\frac{2\pi/3}{N},\qquad N=32 ,
\]
level sets of a state variable; $\dot\theta>0$ throughout the gait, so every section is transversal.
The input is held between sections ($\dot\theta$ varies between $4.3$ and $7.0$~rad/s within the step,
so the hold intervals are not equal in time), and the outputs are again $(y,v_x)$. The step map in
the seven stance coordinates at $\Sig_0$ (the eight above without $\theta$) has the multipliers
\[
  \lambda_{1,2}=-0.4607\pm0.4358\,\im\ \ (|\lambda|=0.634,\ \arg\lambda_1=136.6^\circ),\qquad
  \lambda_3=0.4714,
\]
and four eigenvalues below $10^{-3}$ in modulus: the heavily damped swing legs
($\zeta=c/2\sqrt{km}=0.79$) forget their initial condition within a step. The complex pair predicts a
resonance at $f=136.6^\circ/360^\circ=0.379$ cycles per step with replicas at $0.379+k$.

\paragraph{Experiments and harmonics.}
\begin{figure}[!htbp]\centering
  \includegraphics[width=\textwidth]{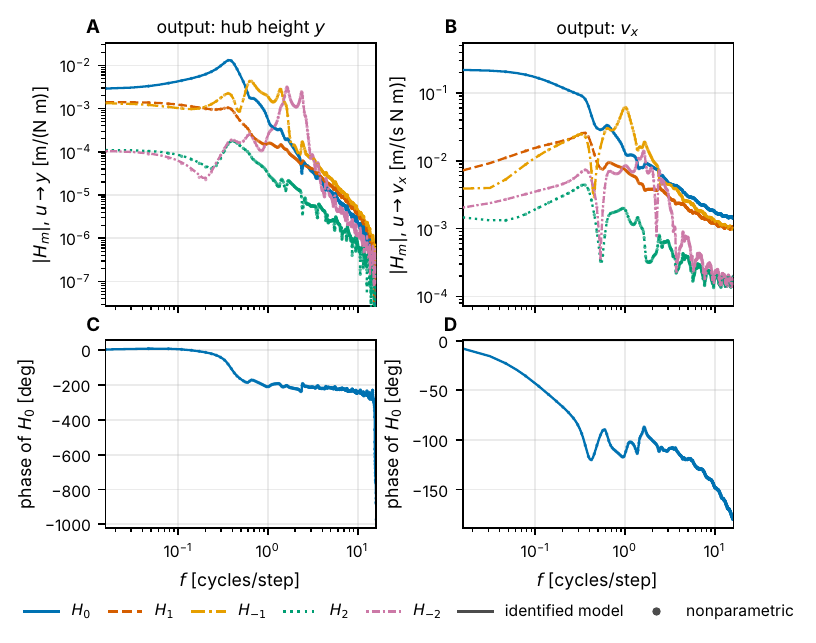}
  \caption{Running gait: nonparametric harmonics (dots) and the harmonics reconstructed from the
  identified lifted model of order $3$ (lines) for the two outputs. Top: gains; bottom: phase of
  $H_0$. The modulation harmonics are of the same order as $H_0$ over a wide band.}
  \label{fig:wheelhtf}
\end{figure}
The protocol is that of the hopper: $P=64$ steps after $20$ transient steps, full band to the Nyquist
frequency $f=16$, groups of $K=10$ frequencies, $100$ experiments. The torque amplitude is
$a=0.1$~N\,m per cosine ($0.3\%$ of $\tau_0$). It gives deviations of $0.4$~mm rms in the hub height
and $0.59$~cm/s in $v_x$ and an orbit-estimation bias of $3\times10^{-5}$~m/s
(Proposition~\ref{prop:orbit}). The amplitude is set by linearity; the gait itself tolerates much more
(below).

Figure~\ref{fig:wheelhtf} shows the harmonics. The modulation harmonics are large: over $f<2$ the rms
gains relative to $H_0$ are
\[
  \frac{\|H_{-1}\|}{\|H_0\|}=0.46,\ 0.42,\qquad \frac{\|H_{1}\|}{\|H_0\|}=0.13,\ 0.17,\qquad
  \frac{\|H_{-2}\|}{\|H_0\|}=0.26,\ 0.12,\qquad \frac{\|H_{2}\|}{\|H_0\|}=0.02,\ 0.03
\]
for $(y,v_x)$. The reason is geometric: a torque applied when the stance leg is behind the hub and
the same torque applied when it is in front have opposite effects on the hub, so the response
depends strongly on the phase within the step. All harmonics show the resonance at
$f\approx0.38$ and its replicas near $1.38$ and $2.38$, and the two outputs share the dips and peaks.

\paragraph{Harmonic lifting and periodic realization.}
\begin{figure}[!htbp]\centering
  \includegraphics[width=\textwidth]{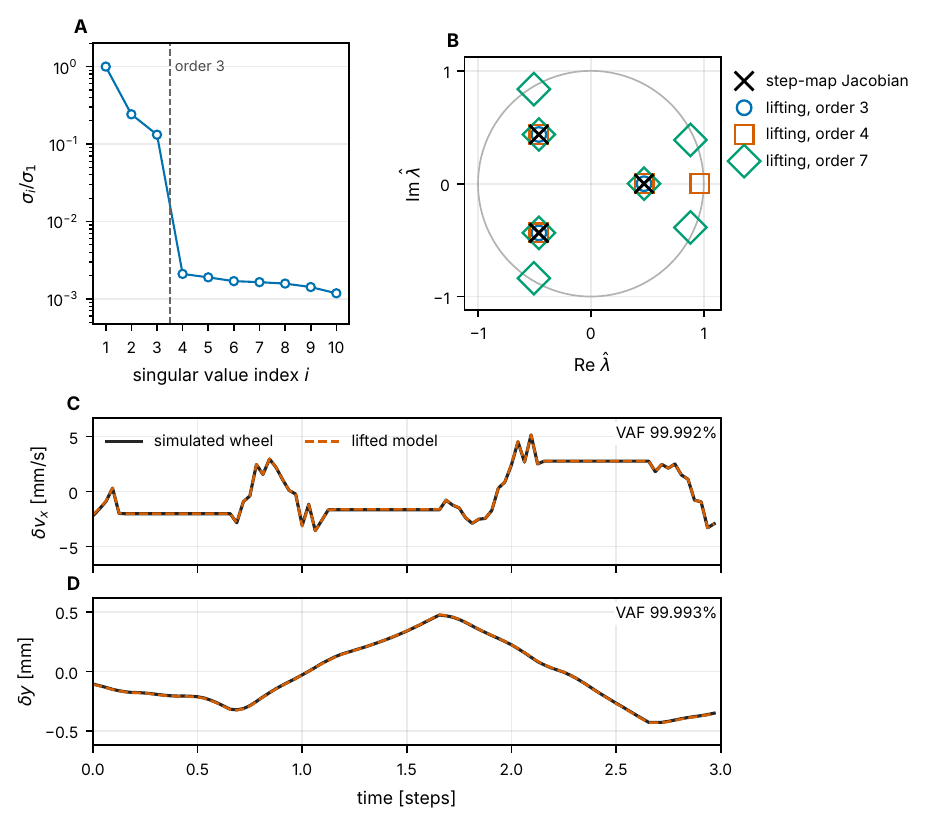}
  \caption{Running gait. (A) Singular values of the frequency-domain subspace step: three dominant
  values, then a gap of $2.5$ decades. (B) Multipliers from the step-map Jacobian (crosses) and from
  harmonic lifting at orders $3$, $4$ and $7$; the three physical multipliers are recovered at every
  order, higher orders add eigenvalues at the floor. (C, D) Validation on a fresh multisine not used for
  identification, both outputs.}
  \label{fig:wheelident}
\end{figure}
The singular values of the subspace step (Fig.~\ref{fig:wheelident}A, outputs scaled to unit rms)
are $1,\ 0.24,\ 0.13$, then $2\times10^{-3}$: the order $\hat n=3$ is unambiguous and equals the number of multipliers above the
distortion floor. The identified multipliers at order $3$ are
\[
  \hat\lambda_{1,2}=-0.4608\pm0.4359\,\im,\qquad \hat\lambda_3=0.4712,
\]
with absolute errors $1.2\times10^{-4}$ and $2.7\times10^{-4}$ ($0.02\%$ and $0.06\%$ relative). Higher
orders leave them unchanged to the same precision and add eigenvalues that move with the order, the
signature of a floor rather than of a mode. The reconstructed harmonics (lines in
Fig.~\ref{fig:wheelhtf}) follow the nonparametric estimates across all harmonics, and the lifted model
reproduces the response to a fresh multisine with $99.99\%$ variance accounted for in both outputs
(Fig.~\ref{fig:wheelident}C, D).

The periodic Ho--Kalman step returns the minimal dimension profile
\[
  d_n^{\min}=(3,3,3,3,3,\ 4,4,4,4,4,4,4,4,4,4,4,4,4,\ 5,5,5,5,5,5,\ 4,4,4,4,4,4,4,4)
\]
at a tolerance of $10^{-3}$. It is $3$ at the reference section, where it equals the lifted order,
and larger inside the step. This is not a contradiction: the lifted order counts the states that cross
the boundary between steps, whereas $d_n^{\min}$ at an interior section also counts the states needed
to carry the effect of inputs applied earlier in the same step to outputs later in it. The profile
rises through flight, where the hub and the three legs move freely, and falls back after touchdown,
where the pinned toe removes two coordinates and the stance leg is heavily damped. The directions that the data
cannot resolve are the four superstable ones of the step map, whose contribution lies below the
distortion floor of the simulation.

\paragraph{Robustness of the gait.}
\label{sec:wheelrobust}
The running gait is the only rhythmic regime of the constant-torque wheel, and its failure mode is
the double-stance lock. How much input it tolerates was tested directly: multisines of $10$ cosines
with amplitude $a$ per cosine (peaks up to $10a$) were applied for $60$ steps, six random phase sets
per amplitude, for three motor settings with the same free speed $\tau_0/b_m=7.5$~rad/s.
\begin{center}\small
\begin{tabular}{lcccccccc}
\toprule
$(\tau_0,b_m)$ & speed [m/s] & $|\lambda|$ & $a=0.3$ & $a=1$ & $a=2$ & $a=3$ & $a=5$~N\,m\\
\midrule
$(30,4)$ & $5.65$ & $0.63,\,0.63,\,0.47$ & $6/6$ & $6/6$ & $6/6$ & $5/6$ & $3/6$\\
$(45,6)$ & $6.03$ & $0.66,\,0.66,\,0.38$ & $6/6$ & $6/6$ & $6/6$ & $6/6$ & $5/6$\\
$(60,8)$ & $6.10$ & $0.37,\,0.09,\,0.01$ & $6/6$ & $6/6$ & $6/6$ & $5/6$ & $3/6$\\
\bottomrule
\end{tabular}
\end{center}
The gait survives peak torques of $20$~N\,m ($67\%$ of $\tau_0$) in every trial and fails only
above that; a single stumble seen in an earlier $100$-experiment run at $a=0.3$ was a rare
event over $8400$ steps. A stiffer motor curve contracts perturbations faster
($|\lambda|_{\max}=0.37$ for $(60,8)$) but does not enlarge the basin: robustness is set by the
geometry of the lock, not by the linear contraction rate. Identification uses $a=0.1$, far inside the
linear regime; the amplitude is limited by linearity ($O(a^2)$ orbit bias,
Proposition~\ref{prop:orbit}), not by the basin.

\paragraph{Different speeds.}
\begin{figure}[!htbp]\centering
  \includegraphics[width=\textwidth]{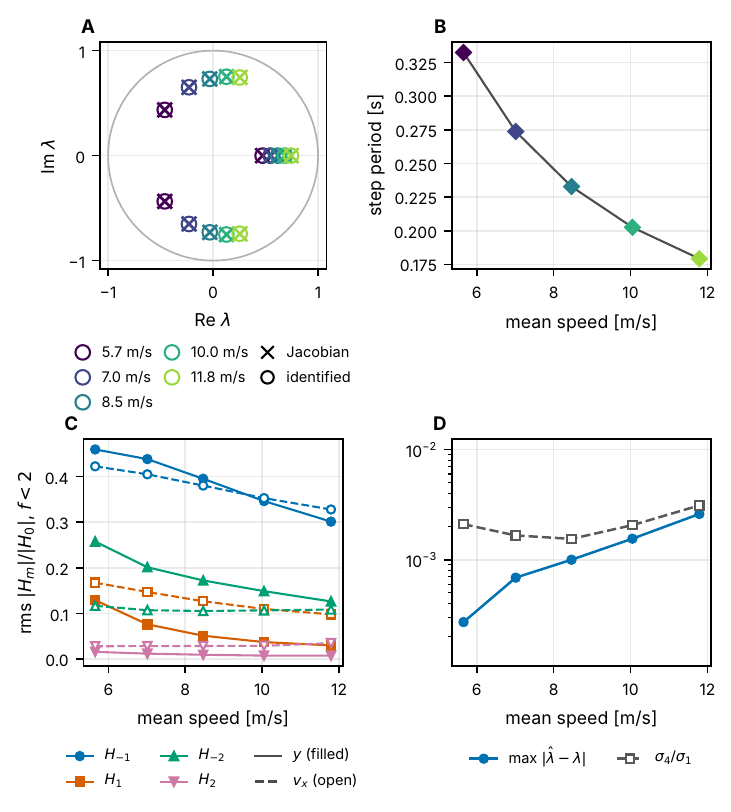}
  \caption{The running gait at five speeds ($\tau_0=30,\dots,54$, $b_m=4$). (A) Multipliers from the
  step-map Jacobian (crosses) and from harmonic lifting at order $3$ (circles), coloured by speed:
  the complex pair rotates towards the positive real axis and grows in modulus as the speed increases.
  (B) Step period. (C) Harmonic content relative to $H_0$ (filled: hub height, open: $v_x$).
  (D) Identification error of the multipliers and fourth normalised singular value. The $\tau_0=30$
  record has $P=64$ steps, the others $P=32$.}
  \label{fig:wheelspeeds}
\end{figure}
Raising the motor torque from $30$ to $54$~N\,m moves the gait from $5.7$ to $11.8$~m/s; the step
period falls from $0.33$ to $0.18$~s and the stance fraction from $15/32$ to $10/32$ of the step.
The experiments were repeated at $\tau_0=36,42,48,54$ with $P=32$ steps per record (half the
nominal), $49$ experiments each. Figure~\ref{fig:wheelspeeds} summarises the outcome.
\begin{itemize}
\item The multipliers move with speed: the complex pair goes from $-0.46\pm0.44\im$ ($|\lambda|=0.63$,
  resonance at $0.38$ cycles per step) to $0.26\pm0.75\im$ ($|\lambda|=0.79$, resonance at $0.20$),
  and the real multiplier from $0.47$ to $0.74$. The faster gait is less damped, as the longer flight
  phase gives the stance leg less time to dissipate.
\item Harmonic lifting tracks them at every speed with errors between $1\times10^{-4}$ and
  $2.6\times10^{-3}$, growing with speed together with the fourth singular value
  ($1.5\times10^{-3}$ to $3\times10^{-3}$): at high speed the shorter stance leaves the superstable
  directions closer to the floor and the shorter record ($P=32$) halves the frequency resolution.
\item The modulation harmonics decrease slowly with speed ($|H_{-1}|/|H_0|$ from $0.46$ to $0.30$
  for the height, $0.42$ to $0.33$ for $v_x$) but remain large.
\item Validation on fresh multisines gives $99.89$--$99.99\%$ variance accounted for at all speeds.
\end{itemize}
Nothing in the procedure changed between speeds: the sections are the same level sets of $\theta$,
the period and the orbit are read from the data, and the model order is read from the singular
values.

\subsection{What the second example adds}

\begin{itemize}
\item \emph{Double stance.} The walking gait has three modes per step with dimensions $8$, $4$, $8$.
  The rank of the monodromy matrix is bounded by the smallest dimension on the orbit; the subspace
  singular values show exactly four directions, and the identified dimension profile drops on the
  double-stance isochrons.
\item \emph{Isochrons versus a kinematic phase on the same orbit.} With a clock, both are available.
  They give the same multipliers (resolved to $10^{-4}$ although they are of modulus $0.015$) and the
  same prediction quality; they differ in how they sample the double-stance phase ($3$ against $0$ of
  $32$ sections), in where the dimension profile drops and in the harmonic content of the HTF.
\item \emph{No clock.} For the running gait the sections are level sets of a state variable; the
  method needs nothing else. The period and the orbit are outputs of the identification, not inputs
  to it.
\item \emph{Large harmonics.} With modulation harmonics of $30$--$50\%$ of $H_0$ in the running gait
  and larger than $H_0$ in the walking gait, a time-invariant
  model of the wheel would be badly wrong, and the harmonic-lifting step, which uses all $N$ harmonics,
  is doing real work. The multipliers are nevertheless recovered to $10^{-3}$.
\item \emph{Speed as a parameter.} The same procedure, with nothing re-tuned, follows the multipliers
  as they move with the speed of the running gait, which is what one wants from a tool for physical
  systems.
\item \emph{No model matrices needed.} Everything above was obtained from input--output records
  alone; the Jacobian of the simulated step map served only as a check.
\end{itemize}

\section{Summary}
\label{sec:summary}

Sampling a rhythmic hybrid system on $N$ Poincar\'e sections produces a linear discrete-time
periodic system whose state dimension may change along the cycle. Its lifted (cycle-to-cycle)
form always exists and is LTI; the harmonic transfer functions are explicit combinations of the
lifted transfer matrix at $z^N$ (Theorem~\ref{thm:lift}), and conversely the lifted transfer
matrix is a two-dimensional DFT of the harmonic array (Theorem~\ref{thm:inverse}). Hence the
poles of all harmonics satisfy $z^N\in\spec\Phi\setminus\{0\}$ and are invariant to the choice
of sections (Theorem~\ref{thm:invariance}, Corollary~\ref{cor:poles}), while the zeros encode
where in the cycle inputs act. Excitation frequencies that avoid the pumping harmonics make the
nonparametric estimator exact (Proposition~\ref{prop:alias}) and separate the orbit from the
dynamics around it (Proposition~\ref{prop:orbit}). Harmonic lifting identifies the lifted model
without fitting individual harmonics, returning the Floquet multipliers, the superstable
directions and every harmonic. State-dependent phase definitions are coordinate changes, not
errors (Proposition~\ref{prop:statephase}); state-independent timing error is a flat,
amplitude-independent noise floor (Proposition~\ref{prop:jitter}). All statements were
verified on a dimension-changing hopping model and on a rimless wheel with compliant legs, in a
clock-driven walking gait with a double-stance phase (identified on isochrons and on wheel-angle
sections, which agree on the multipliers and differ in how they resolve the dimension drop) and in an
autonomous running gait with no clock, a flight phase and harmonics as large as the fundamental.

\bibliographystyle{IEEEtran}
\bibliography{refs}

\begin{thebibliography}{10}
\providecommand{\url}[1]{#1}
\csname url@samestyle\endcsname
\providecommand{\newblock}{\relax}
\providecommand{\bibinfo}[2]{#2}
\providecommand{\BIBentrySTDinterwordspacing}{\spaceskip=0pt\relax}
\providecommand{\BIBentryALTinterwordstretchfactor}{4}
\providecommand{\BIBentryALTinterwordspacing}{\spaceskip=\fontdimen2\font plus
\BIBentryALTinterwordstretchfactor\fontdimen3\font minus
  \fontdimen4\font\relax}
\providecommand{\BIBforeignlanguage}[2]{{%
\expandafter\ifx\csname l@#1\endcsname\relax
\typeout{** WARNING: IEEEtran.bst: No hyphenation pattern has been}%
\typeout{** loaded for the language `#1'. Using the pattern for}%
\typeout{** the default language instead.}%
\else
\language=\csname l@#1\endcsname
\fi
#2}}
\providecommand{\BIBdecl}{\relax}
\BIBdecl

\bibitem{blickhansimilarity1993}
R.~Blickhan and R.~J. Full, ``Similarity in multilegged locomotion: Bouncing
  like a monopode,'' \emph{J. Comp. Physiol. A}, vol. 173, no.~5, pp. 509--517,
  1993.

\bibitem{saranlirhex2001}
U.~Saranl{\i}, M.~Buehler, and D.~E. Koditschek, ``{RHex}: A simple and highly
  mobile hexapod robot,'' \emph{Int. J. Robot. Res.}, vol.~20, no.~7, pp.
  616--631, 2001.

\bibitem{buehlerplanning1994}
M.~Buehler, D.~E. Koditschek, and P.~J. Kindlmann, ``Planning and control of
  robotic juggling and catching tasks,'' \emph{Int. J. Robot. Res.}, vol.~13,
  no.~2, pp. 101--118, 1994.

\bibitem{ankaralihaptic2014}
M.~M. Ankarali, H.~T. Sen, A.~De, A.~M. Okamura, and N.~J. Cowan, ``Haptic
  feedback enhances rhythmic motor control by reducing variability, not
  improving convergence rate,'' \emph{J. Neurophysiol.}, vol. 111, no.~6, pp.
  1286--1299, 2014.

\bibitem{holmesdynamics2006}
P.~Holmes, R.~J. Full, D.~E. Koditschek, and J.~Guckenheimer, ``The dynamics of
  legged locomotion: Models, analyses, and challenges,'' \emph{SIAM Rev.},
  vol.~48, no.~2, pp. 207--304, 2006.

\bibitem{amesgeometric2007}
A.~D. Ames, R.~D. Gregg, E.~D.~B. Wendel, and S.~Sastry, ``On the geometric
  reduction of controlled three-dimensional bipedal robotic walkers,'' in
  \emph{Lagrangian and Hamiltonian Methods for Nonlinear Control 2006}.\hskip
  1em plus 0.5em minus 0.4em\relax Springer, 2007, pp. 183--196.

\bibitem{cowanfeedback2014}
N.~J. Cowan, M.~M. Ankarali, J.~P. Dyhr, M.~S. Madhav, E.~Roth, S.~Sefati,
  S.~Sponberg, S.~A. Stamper, E.~S. Fortune, and T.~L. Daniel, ``Feedback
  control as a framework for understanding tradeoffs in biology,''
  \emph{Integr. Comp. Biol.}, vol.~54, no.~2, pp. 223--237, 2014.

\bibitem{tytellspikes2011}
E.~D. Tytell, P.~Holmes, and A.~H. Cohen, ``Spikes alone do not behavior make:
  why neuroscience needs biomechanics,'' \emph{Curr. Opin. Neurobiol.},
  vol.~21, no.~5, pp. 816--822, 2011.

\bibitem{soderstromsystem1989}
T.~S{\"o}derstr{\"o}m and P.~Stoica, \emph{System Identification}.\hskip 1em
  plus 0.5em minus 0.4em\relax Prentice Hall, 1989.

\bibitem{koditschekmechanical2004}
D.~E. Koditschek, R.~J. Full, and M.~Buehler, ``Mechanical aspects of legged
  locomotion control,'' \emph{Arthropod Struct. Dev.}, vol.~33, no.~3, pp.
  251--272, 2004.

\bibitem{revzenneuromechanical2009}
S.~Revzen, ``Neuromechanical control architectures of arthropod locomotion,''
  Ph.D. dissertation, University of California, Berkeley, 2009.

\bibitem{kiemelusing2013}
T.~Kiemel, D.~Logan, Y.~Ivanenko, and J.~J. Jeka, ``Using harmonic transfer
  functions to identify the dynamics of human walking,'' Dynamic Walking
  Conference, Pittsburgh, PA, 2013.

\bibitem{wereleyanalysis1990}
N.~M. Wereley, ``Analysis and control of linear periodically time varying
  systems,'' Ph.D. dissertation, Massachusetts Institute of Technology, 1990.

\bibitem{mollerstedtdynamic2000}
E.~M{\"o}llerstedt, ``Dynamic analysis of harmonics in electrical systems,''
  Ph.D. dissertation, Lund Institute of Technology, 2000.

\bibitem{floquet1883}
G.~Floquet, ``Sur les {\'e}quations diff{\'e}rentielles lin{\'e}aires {\`a}
  coefficients p{\'e}riodiques,'' \emph{Ann. Sci. {\'E}c. Norm. Sup{\'e}r.},
  vol.~12, pp. 47--88, 1883.

\bibitem{vandooren1994}
P.~Van~Dooren and J.~Sreedhar, ``When is a periodic discrete-time system
  equivalent to a time-invariant one?'' \emph{Linear Algebra Appl.}, vol.
  212--213, pp. 131--151, 1994.

\bibitem{wendel2012}
E.~D.~B. Wendel and A.~D. Ames, ``Rank deficiency and superstability of hybrid
  systems,'' \emph{Nonlinear Anal. Hybrid Syst.}, vol.~6, no.~2, pp. 787--805,
  2012.

\bibitem{burden2015}
S.~A. Burden, S.~Revzen, and S.~S. Sastry, ``Model reduction near periodic
  orbits of hybrid dynamical systems,'' \emph{IEEE Trans. Autom. Control},
  vol.~60, no.~10, pp. 2626--2639, 2015.

\bibitem{hayakawafloquet2008}
Y.~Hayakawa and T.~Jimbo, ``Floquet transformations for discrete-time systems:
  Equivalence between periodic systems and time-invariant ones,'' in
  \emph{Decision and Control, 2008. CDC 2008. 47th IEEE Conference on}.\hskip
  1em plus 0.5em minus 0.4em\relax IEEE, 2008, pp. 5140--5145.

\bibitem{hayakawasimilarity2009}
------, ``On similarity classes of discrete-time floquet transformations,'' in
  \emph{American Control Conference, 2009. ACC'09.}\hskip 1em plus 0.5em minus
  0.4em\relax IEEE, 2009, pp. 3757--3763.

\bibitem{johnson2016}
A.~M. Johnson, S.~A. Burden, and D.~E. Koditschek, ``A hybrid systems model for
  simple manipulation and self-manipulation systems,'' \emph{Int. J. Robot.
  Res.}, vol.~35, no.~11, pp. 1354--1392, 2016.

\bibitem{aizerman1958}
M.~A. Aizerman and F.~R. Gantmacher, ``On the stability of periodic motions,''
  \emph{J. Appl. Math. Mech.}, vol.~22, no.~6, pp. 1065--1078, 1958.

\bibitem{leine2004}
R.~I. Leine and H.~Nijmeijer, \emph{Dynamics and Bifurcations of Non-Smooth
  Mechanical Systems}.\hskip 1em plus 0.5em minus 0.4em\relax Springer, 2004.

\bibitem{wereley1990}
N.~M. Wereley, ``Analysis and control of linear periodically time varying
  systems,'' Ph.D. dissertation, Massachusetts Institute of Technology, 1990.

\bibitem{mollerstedt2000}
E.~M{\"o}llerstedt, ``Dynamic analysis of harmonics in electrical systems,''
  Ph.D. dissertation, Lund Institute of Technology, 2000.

\bibitem{sandberg2005}
H.~Sandberg, E.~M{\"o}llerstedt, and B.~Bernhardsson, ``Frequency-domain
  analysis of linear time-periodic systems,'' \emph{IEEE Trans. Autom.
  Control}, vol.~50, no.~12, pp. 1971--1983, 2005.

\bibitem{ankaralicdc2014}
M.~M. Ankarali and N.~J. Cowan, ``System identification of rhythmic hybrid
  dynamical systems via discrete time harmonic transfer functions,'' in
  \emph{Proc. 53rd IEEE Conf. Decision and Control (CDC)}, Los Angeles, CA,
  2014, pp. 1017--1022.

\bibitem{guckenheimer1975}
J.~Guckenheimer, ``Isochrons and phaseless sets,'' \emph{J. Math. Biol.},
  vol.~1, no.~3, pp. 259--273, 1975.

\bibitem{revzen2008}
S.~Revzen and J.~M. Guckenheimer, ``Estimating the phase of synchronized
  oscillators,'' \emph{Phys. Rev. E}, vol.~78, no.~5, p. 051907, 2008.

\bibitem{meyer1975}
R.~A. Meyer and C.~S. Burrus, ``A unified analysis of multirate and
  periodically time-varying digital filters,'' \emph{IEEE Trans. Circuits
  Syst.}, vol.~22, no.~3, pp. 162--168, 1975.

\bibitem{khargonekar1985}
P.~P. Khargonekar, K.~Poolla, and A.~Tannenbaum, ``Robust control of linear
  time-invariant plants using periodic compensation,'' \emph{IEEE Trans. Autom.
  Control}, vol.~30, no.~11, pp. 1088--1096, 1985.

\bibitem{bittanti2009}
S.~Bittanti and P.~Colaneri, \emph{Periodic Systems: Filtering and
  Control}.\hskip 1em plus 0.5em minus 0.4em\relax Springer, 2009.

\bibitem{hwangfrequency1997}
S.~Hwang, ``Frequency domain system identification of helicopter rotor dynamics
  incorporating models with time periodic coefficients,'' Ph.D. dissertation,
  University of Maryland, College Park, 1997.

\bibitem{pintelon2012}
R.~Pintelon and J.~Schoukens, \emph{System Identification: A Frequency Domain
  Approach}, 2nd~ed.\hskip 1em plus 0.5em minus 0.4em\relax Wiley-IEEE Press,
  2012.

\bibitem{mckelvey1996}
T.~McKelvey, H.~Ak{\c c}ay, and L.~Ljung, ``Subspace-based multivariable system
  identification from frequency response data,'' \emph{IEEE Trans. Autom.
  Control}, vol.~41, no.~7, pp. 960--979, 1996.

\bibitem{uyaniksubspace2019}
{\.I}.~Uyan{\i}k, U.~Saranl{\i}, M.~M. Ankarali, N.~J. Cowan, and
  {\"O}.~Morg{\"u}l, ``Frequency-domain subspace identification of linear
  time-periodic ({LTP}) systems,'' \emph{IEEE Trans. Autom. Control}, vol.~64,
  no.~6, pp. 2529--2536, 2019.

\bibitem{uyanikhopping2016}
{\.I}.~Uyan{\i}k, M.~M. Ankarali, N.~J. Cowan, U.~Saranl{\i}, and
  {\"O}.~Morg{\"u}l, ``Identification of a vertical hopping robot model via
  harmonic transfer functions,'' \emph{Trans. Inst. Meas. Control}, vol.~38,
  no.~5, pp. 501--511, 2016.

\bibitem{ho1966}
B.~L. Ho and R.~E. Kalman, ``Effective construction of linear state-variable
  models from input/output functions,'' \emph{Regelungstechnik}, vol.~14,
  no.~12, pp. 545--548, 1966.

\bibitem{colaneri1995}
P.~Colaneri and S.~Longhi, ``The realization problem for linear periodic
  systems,'' \emph{Automatica}, vol.~31, no.~5, pp. 775--779, 1995.

\bibitem{burdendimension2011}
S.~A. Burden, S.~Revzen, and S.~S. Sastry, ``Dimension reduction near periodic
  orbits of hybrid systems,'' in \emph{Proc. 50th IEEE Conf. Decision and
  Control and European Control Conf. (CDC-ECC)}, 2011, pp. 6116--6121.

\bibitem{flanders1951}
H.~Flanders, ``Elementary divisors of {$AB$} and {$BA$},'' \emph{Proc. Amer.
  Math. Soc.}, vol.~2, no.~6, pp. 871--874, 1951.

\end{thebibliography}

\clearpage
\appendix
\section{Linear-algebra facts}
\label{app:linalg}

\begin{lemma}[Nonzero spectra of $XY$ and $YX$]
\label{lem:abba}
Let $X\in\C^{m\times n}$ and $Y\in\C^{n\times m}$. Then $XY$ and $YX$ have the same nonzero
eigenvalues with the same algebraic multiplicities. More precisely,
\[
  \zeta^{n}\det(\zeta I_m-XY)=\zeta^{m}\det(\zeta I_n-YX).
\]
The Jordan blocks for nonzero eigenvalues also coincide \cite{flanders1951}.
\end{lemma}
\begin{proof}
Consider the block identity
\[
  \begin{bmatrix}I_m&X\\0&I_n\end{bmatrix}\begin{bmatrix}XY&0\\Y&0\end{bmatrix}
  =\begin{bmatrix}0&0\\Y&YX\end{bmatrix}\begin{bmatrix}I_m&X\\0&I_n\end{bmatrix}.
\]
It shows that the two block matrices
\[
  \begin{bmatrix}XY&0\\Y&0\end{bmatrix},\qquad \begin{bmatrix}0&0\\Y&YX\end{bmatrix}
\]
are similar. Their characteristic polynomials are
\[
  \zeta^n\det(\zeta I-XY)\qquad\text{and}\qquad \zeta^m\det(\zeta I-YX),
\]
which proves the determinant identity. Now let $\lambda$ be a nonzero eigenvalue. The map
$v\mapsto Yv$ sends the generalised eigenspace of $XY$ into that of $YX$, because
\[
  (XY-\lambda)^kv=0\quad\Longrightarrow\quad (YX-\lambda)^kYv=Y(XY-\lambda)^kv=0 .
\]
The map is injective, because $Yv=0$ would force
\[
  \lambda v=XYv=0 .
\]
The symmetric argument with $v\mapsto Xv$ gives the Jordan statement.
\end{proof}

\begin{lemma}[Resolvent of a nilpotent matrix]
If $\mathrm N^\nu=0$, then
\[
  (\zeta I-\mathrm N)^{-1}=\sum_{j=1}^{\nu}\mathrm N^{j-1}\zeta^{-j},
\]
a polynomial in $\zeta^{-1}$ with no finite nonzero poles.
\end{lemma}
\begin{proof}
Multiply the right-hand side by $(\zeta I-\mathrm N)$ and telescope.
\end{proof}

\clearpage
\section{The state-space HTF formula}
\label{app:statespace}

This appendix derives \eqref{eq:htffloquet} for a system in Floquet form,
\[
  x[n+1]=\bar A\,x[n]+\bar B[n]\,u[n],\qquad y[n]=\bar C[n]\,x[n]+\bar D[n]\,u[n],
\]
with $\bar B,\bar C,\bar D$ $N$-periodic and $\bar A$ constant. Expand the periodic matrices in
discrete Fourier series,
\[
  \bar B[n]=\sum_{k\in\Z_N}B_k\,\e^{\im\frac{2\pi k}{N}n},\qquad
  \bar C[n]=\sum_{l\in\Z_N}C_l\,\e^{\im\frac{2\pi l}{N}n},\qquad
  \bar D[n]=\sum_{l\in\Z_N}D_l\,\e^{\im\frac{2\pi l}{N}n}.
\]

\paragraph{The part through the state.}
Take $\bar D\equiv0$ first. With zero initial condition and a causal input,
\[
  x[n]=\sum_{m=0}^{n-1}\bar A^{\,n-m-1}\bar B[m]\,u[m]
      =\sum_{k\in\Z_N}\sum_{m=0}^{n-1}\bar A^{\,n-m-1}B_k\,\e^{\im\frac{2\pi k}{N}m}u[m].
\]
Multiply by $\bar C[n]$ and insert the Fourier series of $\bar C$:
\[
  y[n]=\sum_{l\in\Z_N}\sum_{k\in\Z_N}C_l\sum_{p=1}^{n}
       \e^{\im\frac{2\pi l}{N}n}\,\bar A^{\,n-p}B_k\,\e^{\im\frac{2\pi k}{N}(p-1)}u[p-1].
\]
Write $\e^{\im\frac{2\pi l}{N}n}=\e^{\im\frac{2\pi l}{N}(n-p)}\e^{\im\frac{2\pi l}{N}p}$. The
inner sum becomes a convolution of two sequences:
\[
  y[n]=\sum_{l,k\in\Z_N}C_l\Bigl(\bigl[\e^{\im\frac{2\pi l}{N}n}\bar A^{\,n}\bigr]
       *\bigl[B_k\,\e^{\im\frac{2\pi l}{N}n}\e^{\im\frac{2\pi k}{N}(n-1)}u[n-1]\bigr]\Bigr)[n].
\]
The two $z$-transforms are, by the modulation and delay rules of Section~\ref{sec:fdbg},
\[
  \mathcal Z\bigl\{\e^{\im\frac{2\pi l}{N}n}\bar A^{\,n}\bigr\}
    =\bigl(z\e^{-\im\frac{2\pi l}{N}}\bigr)\bigl(z\e^{-\im\frac{2\pi l}{N}}I-\bar A\bigr)^{-1},
\]
\[
  \mathcal Z\bigl\{B_k\,\e^{\im\frac{2\pi l}{N}n}\e^{\im\frac{2\pi k}{N}(n-1)}u[n-1]\bigr\}
    =B_k\,U\bigl(z\e^{-\im\frac{2\pi(l+k)}{N}}\bigr)\bigl(z\e^{-\im\frac{2\pi l}{N}}\bigr)^{-1}.
\]
Their product gives
\[
  Y(z)=\sum_{l,k\in\Z_N}C_l\bigl(z\e^{-\im\frac{2\pi l}{N}}I-\bar A\bigr)^{-1}B_k\,
       U\bigl(z\e^{-\im\frac{2\pi(l+k)}{N}}\bigr).
\]
Change the summation variable to $m=l+k$ (modulo $N$):
\[
  Y(z)=\sum_{m\in\Z_N}\Bigl[\sum_{k\in\Z_N}C_{m-k}\bigl(z\e^{-\im\frac{2\pi(m-k)}{N}}I-\bar A\bigr)^{-1}B_k\Bigr]
       U\bigl(z\e^{-\im\frac{2\pi m}{N}}\bigr).
\]
Comparing with \eqref{eq:htf}, the bracket is $H_m$ evaluated at $z\e^{-\im2\pi m/N}$. Replacing
$z\e^{-\im2\pi m/N}$ by $z$,
\[
  H_m(z)=\sum_{k\in\Z_N}C_{m-k}\bigl(z\e^{\im\frac{2\pi k}{N}}I-\bar A\bigr)^{-1}B_k .
\]

\paragraph{The direct feed-through.}
The term $y[n]=\bar D[n]u[n]=\sum_m D_m\e^{\im\frac{2\pi m}{N}n}u[n]$ has transform
\[
  Y(z)=\sum_{m\in\Z_N}D_m\,U\bigl(z\e^{-\im\frac{2\pi m}{N}}\bigr),
\]
so it contributes the constant $D_m$ to $H_m$. Superposition of the two parts gives
\eqref{eq:htffloquet}.

\paragraph{Reading.}
Each harmonic is a sum over the input harmonics $k$: the $k$th Fourier component of $\bar B$
modulates the input by $k$ pumping frequencies, the LTI core $\bar A$ then acts at the shifted
frequency $z\e^{\im2\pi k/N}$, and the $(m-k)$th component of $\bar C$ supplies the remaining
shift. The poles of every harmonic are therefore the eigenvalues of $\bar A$ rotated by all
$N$ roots of unity, and the formula is the Floquet-form special case of the lifted
correspondence of Section~\ref{sec:lift}, where no $\bar A$ is needed.

\clearpage
\section{Relation to the conference simulation code}
\label{app:cdccode}

The conference results \cite{ankaralicdc2014} were produced with a MATLAB implementation on top of the
hybrid dynamical simulation toolkit HDSS. The Python code of this report was written independently from
the published description. The two were compared file by file;
the table summarises the correspondence.

\begin{center}\small
\begin{tabular}{p{3.6cm}p{5.6cm}p{5.6cm}}
\toprule
 & conference code (MATLAB/HDSS) & this report (Python/SciPy)\\
\midrule
model and parameters & \texttt{hopper\_vf}: $F=-k(y_M-y_m-l_0)+A\sin\omega_0 t$; flight
  $\ddot y_m=(-F-b\dot y_m)/m-g$; stance $\ddot y_m=0$; $M=2,m=1,k=10,l_0=2,g=2,b=5,A=20$ & identical\\
events and resets & touchdown $y_m=0$ ($\downarrow$), reset $y_m=\dot y_m=0$; liftoff when the
  free foot acceleration turns positive & identical\\
input & acceleration \texttt{un} added to $\ddot y_M$, updated at the sampling events (hold);
  amplitude $0.025$ per cosine & force on $M$ held between sections; amplitude $0.05$~N
  $=0.025\times M$: identical\\
sections & isochrons: time events every $T_s=1/32$ ($N=32$); kinematic phase:
  \texttt{computePhase} with offsets $(1.95,0)$, scales $(0.3,1.9)$, phase events every $1/32$ turn &
  identical families and constants (plus the variational linearisation at each)\\
record & $20$~s transient, $64$ cycles analysed & identical\\
frequency design & bins $1..639$ of a $2048$-point record ($f\le10$), multiples of $32$ removed,
  greedy groups of $10$ with $(b_i\pm b_j)\bmod 64\ne0$, random phases & identical rule (Algorithm~1);
  full-band design to $f=16$ added for harmonic lifting\\
integrator & \texttt{ode45}, RelTol $10^{-5}$, AbsTol $10^{-9}$, MaxStep $10^{-2}$ & DOP853,
  rtol $10^{-10}$, atol $10^{-12}$; event location to machine precision\\
orbit removal & samples of a separate unforced run (\texttt{yl\_is}) subtracted & same in the case
  study; the cycle average of the forced record (Proposition~\ref{prop:orbit}) is evaluated as well\\
nonparametric estimate & $|Y(b)|/\max|U|$ at the bins $b_k+lP$, $l=0,\pm1,\pm2$; phase from
  $\angle Y-\angle U$ & complex ratio $Y(b_k+lP)/U(b_k)$ for all $l\in\Z_N$, with the noise-floor
  model of Section~\ref{sec:ident}\\
parametric step & second-order discrete-time fit of $|H_0|$ (\texttt{fminsearch}, $T_s=1/32$), then
  $\hat\lambda=\hat p^{32}$ & harmonic lifting (Section~\ref{sec:hl}); the fit is kept only as a
  baseline in Section~\ref{sec:hopper}\\
other experiments & filtered white-noise input (\texttt{hopper\_run\_noise}); an event-based
  ``hybrid phase'' interpolated between touchdown and liftoff (\texttt{hopper/htf\_hybrid}) & not
  reproduced; both are natural extensions (random-phase multisines versus noise; event phase as a
  third causal section family)\\
\bottomrule
\end{tabular}
\end{center}

Two consequences follow. First, the nonparametric estimates of the two implementations are
comparable one to one (Fig.~\ref{fig:cdchtf} against Fig.~\ref{fig:htf}); the differences in the
raw curves are at the level of the distortion floor, which the tighter integrator tolerances lower
from about $10^{-4}$ to $10^{-7}$ relative. Second, everything that is new in this report---the
exact linearisation, the harmonics beyond $\pm2$, the full-band design, harmonic lifting and the
periodic realization---operates on the same experimental protocol, so the conference data set could
be re-analysed with the new estimators without new simulations. The simulated records of the
conference study were not archived (only the scripts), which is why they were regenerated here.

\clearpage
\section{Glossary}
\label{app:glossary}
\begin{description}[leftmargin=1.6em,style=nextline]
\item[Periodic orbit $\gamma$] Isolated closed trajectory; here exponentially stable.
\item[Poincar\'e section $\Sig$, fixed point $\epsilon$] Codimension-one surface crossed transversally by $\gamma$ once per period, at $\epsilon$.
\item[Return map $P_{\Sig\to\Sig}$, monodromy $DP$, $\Phi$] First-return map on a section and its Jacobian at the fixed point.
\item[Floquet multiplier $\lambda$] Nonzero eigenvalue of the monodromy; per-cycle growth factor of a perturbation; section independent.
\item[Superstable direction] Direction with multiplier $0$; annihilated in finitely many cycles; appears as a finite impulse response in the lifted system and as a zero eigenvalue of $\hat\Phi$.
\item[Saltation matrix $S$] Jacobian of the map across a hybrid event; rectangular when dimensions change.
\item[LDTP system] Linear discrete-time periodic system; here the linearisation of the section-to-section maps, with possibly rectangular $A[n]$.
\item[Pumping frequency $\omega_p=2\pi/N$] One cycle per period; input spectra are shifted by its multiples.
\item[Harmonic $H_m$] Gain from input at $\bar\omega$ to output at $\bar\omega+m\omega_p$; $N$ harmonics in discrete time.
\item[Lifting] Stacking the $N$ inputs and outputs of a cycle; yields an LTI system with the cycle as time step.
\item[Lifted transfer matrix $G(\zeta)$] $\Omega(\zeta I-\Phi)^{-1}\Gamma+\Lambda$, $\zeta=z^N$; block $(p,q)$ maps input at section $q$ to output at section $p$.
\item[Non-aliasing conditions] $2\bar\omega_k\notin\omega_p\Z$, $\bar\omega_j\pm\bar\omega_k\notin\omega_p\Z$.
\item[Harmonic lifting] Nonparametric HTF over the full band $\to$ 2-D inverse DFT to $G(\zeta)$ $\to$ frequency-domain subspace identification.
\item[Periodic similarity] Section-wise change of coordinates $T[n]$; leaves all input--output quantities invariant; the per-section matrices are identifiable only modulo it.
\item[Minimal dimension $d_n^{\min}$] Rank of the periodic Hankel matrix $\mathcal H_n$; smallest number of states any realization needs at section $n$; may be smaller than the physical dimension.
\item[Isochron, kinematic phase] Level set of the asymptotic (clock) phase; phase defined from measured kinematics.
\end{description}

\section{Notation}
\label{app:notation}
\begin{tabular}{ll}\toprule
$N$, $P$, $L=NP$ & sections per cycle, cycles per record, samples per record\\
$\Z_N$ & $N$ consecutive integers, $\{-N/2,\dots,N/2-1\}$\\
$\omega_p=2\pi/N$, $f=\omega/\omega_p$ & pumping frequency; frequency in cycles per period\\
$\bar\omega_k$, $a_k$, $\phi_k$ & excitation frequencies, amplitudes, phases\\
$D_\alpha,F_\alpha,G_\alpha^\beta,R_\alpha^\beta$ & domains, vector fields, guards, resets\\
$\Sig_i$, $\epsilon_i$, $d_i$ & sections, fixed points, section dimensions\\
$P_{i\to j}$, $\Phi_i=DP_{i\to i}$ & section-to-section maps, monodromy at $\Sig_i$\\
$A[n],B[n],C[n],D[n]$ & variational LDTP system\\
$H[n,k]$, $H_m[r]$, $H_m(z)$ & impulse response, its Fourier coefficients, harmonics\\
$\lift x,\lift u,\lift y$; $\Phi,\Gamma,\Omega,\Lambda$; $G(\zeta)$ & lifted signals, lifted system, lifted transfer matrix\\
$n_*$, $\nu$ & number of nonzero multipliers; nilpotency index\\
$y_\gamma[n]$ & output along the orbit at section $n$\\
\bottomrule
\end{tabular}

\end{document}